\documentclass[aoas]{imsartarchive}
\RequirePackage{amsthm,amsmath,amsfonts,amssymb}
\RequirePackage[authoryear]{natbib}
\RequirePackage{graphicx}
\usepackage{mathtools}
\usepackage{algorithm}
\usepackage{algpseudocode}
\usepackage[colorlinks=true, allcolors=blue]{hyperref}
\usepackage{capt-of}
\usepackage{multirow}
\usepackage{makecell} 
\usepackage{adjustbox}
\usepackage{subcaption}
\usepackage{cleveref}
\usepackage{amsfonts}
\usepackage{dsfont}
\usepackage{bbm}
\usepackage{bbold}
\usepackage{array}
\usepackage[inline]{enumitem} 
\usepackage{arydshln}
\usepackage{import}

\def\Var{\mathbb Var}

\def\I{\mathbf I}
\def\u{\mathbf u}
\def\U{\mathbf U}
\def\0{\mathbf 0}
\def\s{\mathbf s}

\def\H{\mathbf H}
\def\L{\mathbf L}
\def\diag{diag}
\def\R{\mathbb R}
\def\y{\mathbf y}
\def\Y{\mathbf Y}
\def\x{\mathbf x}
\def\E{\mathbb E}

\DeclareMathOperator*{\argmax}{arg\,max}
\DeclarePairedDelimiter\abs{\lvert}{\rvert}

\startlocaldefs
\endlocaldefs

\renewcommand{\arraystretch}{1.7}

\begin{document}

\begin{frontmatter}
\title{Spatial Dirichlet-Multinomial Mixed Model for Compositional Count Data}
\begin{aug}
\author[A]{\fnms{Fekadu L.}~\snm{Bayisa}\ead[label=e1]{fbayisa@uoguelph.ca}},
\author[A]{\fnms{Zeny}~\snm{Feng}\ead[label=e2]{zfeng@uoguelph.ca}\thanks{Corresponding author}}
\and
\author[A]{\fnms{Ayesha}~\snm{Ali}\ead[label=e3]{aali@uoguelph.ca}}
\address[A]{Department of Mathematics and  Statistics, University of  Guelph, 50 Stone Road East, Guelph, ON, N1G 2W1, Canada\printead[presep={,\ }]{e1,e2,e3}}
\end{aug}

\begin{abstract}
The honeybee gut microbiome has been implicated in the decline of honeybee populations through its effect on their health, nutrition, and resilience. Recent studies seek to better understand how environmental factors impact the composition of gut microbial abundances, derived from their multivariate bacterial counts.  Dirichlet-multinomial regression is widely used for modelling such overdispersed multivariate count data; however, when observations are sampled from different geographic regions, the model needs to account for any inherent spatial dependence among nearby observations. Here, we introduce a Spatial Dirichlet-Multinomial (SDM) mixed-effects model to analyze honeybee gut microbiome data observed across spatial locations, where random effects account for spatial dependence among samples. Unfortunately, the associated likelihood function is non-concave and complex, especially when a structured spatial precision matrix is used for the random effects, so finding the maximum likelihood estimates of parameters becomes challenging. We present a novel parameter estimation method that nests Integrated Nested Laplace Approximation (INLA) within a Minorization-Maximization (MM) framework. The MM algorithm constructs a sequence of concave surrogate functions for the non-concave objective to be maximized, while INLA efficiently optimizes each surrogate function. Through simulation, we show that our proposed method  estimates parameters with lower bias and narrower confidence intervals compared to the standard Dirichlet-multinomial regression. Finally, we apply the SDM mixed-effects model to estimate taxon and land-cover associations from honeybee gut microbiome data, sampled from apiaries across North West England. 
\end{abstract}

\end{frontmatter}

\section{Introduction}\label{Introduction}
Honeybees are important pollinators that support a large share of global food crop production. However, they are experiencing a decline in population due to several environmental factors \citep{potts2010global, hanberry2025potential}. Inside and on bees’ bodies, there are diverse communities of microorganisms that support their overall health and potentially reduce their susceptibility to harmful bacteria and toxins. Microbes in the gut living in a commensal environment play fundamental roles in the health, nutrition, and resilience of honeybees by aiding the digestion of pollen and nectar, strengthening immune defenses against pathogens, and supporting key metabolic processes \citep{kwong2016gut, zheng2018honey}. Given the critical global role of honeybees as pollinators, along with rising concerns over colony collapse disorder, knowing the factors affecting the composition and dynamics of the bee gut microbiome not only provides insights into host-microbe interactions but also can inform strategies for improving bee health, enhancing colony stability and developing apiculture practices that support long-term sustainability \citep{osterman2021global, breda2022deeper, zheng2018honey, hai2026honeybee}. Ultimately, understanding the complex interactions between the environment and the microbiota is crucial for achieving more precise and effective management of honeybee colony health \citep{hai2026honeybee}.\\

Compositional variations of the bacteria community in honeybee gut can lead to functional differences in traits such as pollen and saccharide breakdown \citep{engel2012functional, lee2015saccharide}, resilience to parasites and pesticides \citep{hehemann2012bacteria, koch2012gut, zilber2008role}, and resistance to disease \citep{koch2012gut}.  Existing studies investigating the spatial variation in honeybee gut microbiota composition have primarily focused on differences between regions and continents. However, little is understood about variation within regions comprised of multiple apiaries distributed across a landscape  \citep{bridson2022genetic}. \\

Some researchers have found that honeybee gut bacterial community shows spatial variation in its composition \citep{donkersley2018bacterial, lazarova2023composition}. For example, land-use change is thought to be one of the major factors in honeybee decline \citep{potts2010global}, and exploratory studies  suggest an association between land-use and honeybee gut microbial community composition \citep{donkersley2018bacterial}.  However, these previous studies relied on diversity measures to summarize honeybee gut microbiome composition for subsequent analyses, which may provide an incomplete picture of the results and do not allow the identification of individual taxon-environment associations.\\

Multinomial regression is a natural choice for modelling honeybee gut bacterial count compositions and their associations with environmental factors because the counts represent relative abundances of taxa at a given taxonomic rank, conditional on the total count. However, the multinomial distribution imposes strong constraints on the variance-covariance structure of the multivariate counts, often leading to multinomial overdispersion \citep{zhang2017regression}, in which the observed variability in the respective taxa counts in bacterial microbiota data exceed what can be explained by the multinomial distribution. To accommodate such overdispersion, the Dirichlet-multinomial (DM) distribution \citep{mosimann1962compound}, or DM regression are often used to model compositional count data \citep{zhang2017regression}.\\ 

The main goal of the present study is to develop a model for the associations between honeybee gut bacterial count composition and environmental factors across a large spatial domain.  The bees among a set of apiaries within a region are considered a host population harboring diverse microbiome communities, with genetic material potentially being transferred among them, and the apiaries themselves being subject to similar environmental conditions.  To identify the key factors that influence honeybee gut bacterial compositional profile, we study multiple colonies across different geographic regions and leverage land-use and land-cover types.  These land features not only reflect floral composition \citep{kleijn2006interacting}, but are also indicative of other environmental factors, such as pesticides and exposure to pollutants \citep{botias2017quantifying}, that may ultimately influence honeybee gut microbial communities \citep{engel2016bee}. Unfortunately, current DM regression models are not designed to account for spatial dependence arising from unobserved environmental variables and latent environmental processes shared among honeybees sampled at nearby locations. Using standard DM regression may lead to biased and less precise estimates of the taxon-environmental associations. \\

Non-Gaussian spatially correlated data are often fit within the spatial Generalized Linear Mixed Models (GLMMs) framework \citep{breslow1993approximate, diggle1998model, zhang2002estimation, christensen2002bayesian, christensen2004monte, baghishani2011data, torabi2015likelihood}. These spatial GLMMs relate the mean response to covariates through a link function and fixed effects, while the spatial dependence is accommodated by random effects arising from a zero mean Gaussian random field.  Many inference algorithms for GLMMs have been proposed, including both penalized and marginal quasi-likelihood methods \citep{breslow1993approximate}, a Bayesian MCMC algorithm \citep{diggle1998model}, maximum likelihood estimation via a Monte Carlo EM algorithm \citep{zhang2002estimation} and a Langevin–Hastings MCMC algorithm \citep{christensen2002bayesian}. More recently, focus has shifted to exploring non-parametric methods for the latent spatial process to make it more computationally feasible \citep{heaton2019case, liu2020gaussian, hazra2025exploring, bakka2018spatial,cressie2022basis, wood2017generalized, lindgren2011explicit}. \\

Here, we propose a Spatial Dirichlet-Multinomial (SDM) regression to model multivariate counts over a spatial domain such as honeybee gut bacterial counts having spatial dependence among nearby colonies. Our novel SDM mixed-effects model captures underlying spatial dependence through random effects while simultaneously incorporating fixed effects associated with covariates to explain variation in honeybee gut microbiome composition.  Our SDM mixed-effects regression model differs from existing spatial models \citep{diggle1998model, zhang2002estimation, christensen2002bayesian, baghishani2011data, torabi2015likelihood} in that it is specifically designed for multivariate count data, although fitting the model is challenging as the DM distribution is not a member of the exponential family and has a non-concave log-likelihood function. \\

When fitting a model with random effects, finding the maximum likelihood estimation  of parameters often  requires solving an intractable integral using numerical integration for high dimensions, including adaptive Gauss–Hermite quadratures \citep{pinheiro1995approximations, lesaffre2001effect}, Monte Carlo EM, Monte Carlo Newton–Raphson \citep{mcculloch1997maximum, booth1999maximizing}, and simulated maximum likelihood \citep{geyer1992constrained,mcculloch1997maximum, christensen2004monte}. These classical methods are often computationally demanding and impractical in settings involving high-dimensional latent variables such as spatial random effects.  Consequently, we develop a novel optimization algorithm that nests the Integrated Nested Laplace Approximations \citep{rue2009approximate} within the Minorization-Maximization algorithm \citep{lange2000optimization} for parameter estimation.  To our knowledge, this article is the first to \begin{enumerate*}[label={(\alph*)}] \item  introduce a Dirichlet-Multinomial mixed effects model for microbiome compositional data that accounts for spatial dependence among observations through random effects; and \item develop a corresponding optimization algorithm for parameter estimation.\end{enumerate*} \\

Section \ref{DRM} presents our SDM mixed-effects model while Section \ref{StatisticalEstimationmain} lays out  the optimization algorithm we developed for parameter estimation. Section \ref{SimulationStudy} presents a comprehensive simulation study to evaluate the performance of the SDM mixed-effects model and compare it with the standard DM regression model. Section \ref{ApplicationToRealData} applies the proposed method to real world honeybee gut microbiome data from \cite{bridson2022genetic}. Finally, Section \ref{DiscussConc} discusses our findings and their implications, while also suggesting directions for future research.\\

\section{Spatial Dirichlet-multinomial mixed model}\label{DRM}
In order to set notation, we first review the Dirichlet-multinomial distribution within the context of modelling honeybee gut microbiome compositional data.

\subsection{Dirichlet-multinomial regression for honeybee gut microbiome composition}
Let $\mathbf{S}$ be a region of interest in $\mathbb{R}^{2}$, and  let $\mathbf{s}_{i} = (s_{i1}, s_{i2})  \in \mathbf{S}$ represent the spatial location at which observation (bee) $i$ is sampled, where $s_{i1}$ and $s_{i2}$ denote the longitude and latitude coordinates, respectively. As bacterial microbiota data are commonly organized into taxonomic counts, providing a biologically meaningful way to describe and compare microbial communities, we let $\Y(\s_{i}) = (Y_{1}(\s_{i}), Y_{2}(\s_{i}), \cdots, Y_{J}(\s_{i}))^{T}$ be the $J$-dimensional random vector of counts, which serves as the response variable, where $Y_{j}(\mathbf{s}_{i})$ denotes the bacterial counts of taxon $j$, $j = 1, 2, \cdots, J$, from the gut of a honeybee sampled from a colony at location $\s_{i}$.  \\

Using the multinomial distribution to model $\Y\!(\s_{i})$ given the proportion parameter vector $\mathbf{p}\!\left(\mathbf{s}_{i}\right)$ and total count $m\!\left(\mathbf{s}_{i}\right)$, the probability mass function of $\Y\!(\s_{i})$ is given by
\begin{align*}
P\left(\mathbf{y}\!\left(\mathbf{s}_{i}\right); m\!\left(\mathbf{s}_{i}\right), \, \mathbf{p}\!\left(\mathbf{s}_{i}\right)\right)  = \binom{m\!\left(\s_{i}\right)}{\y\!\left(\s_{i}\right)}\prod_{j=1}^{J} p_{j}\!\left(\mathbf{s}_{i}\right)^{y_{j}\!\left(\mathbf{s}_{i}\right)},
\end{align*}
where $\mathbf{y}(\s_{i})$ is the observed value of  $\Y(\s_{i})$, 
\begin{align*}
\mathbf{y}\!\left(\mathbf{s}_{i}\right)^{\top}&= \left(y_{1}\!\left(\mathbf{s}_{i}\right),\, y_{2}\!\left(\mathbf{s}_{i}\right), \, \cdots,\,  y_{J}\!\left(\mathbf{s}_{i}\right) \right), \;\;
\mathbf{p}\!\left(\mathbf{s}_{i}\right)^{\top}= \left(p_{1}\!\left(\mathbf{s}_{i}\right), \, p_{2}\!\left(\mathbf{s}_{i}\right), \, \cdots, \, p_{J}\!\left(\mathbf{s}_{i}\right)\right),\\
p_{j}&\!\left(\mathbf{s}_{i}\right) \ge 0,\;\; \sum_{j = 1}^{J}p_{j}\!\left(\mathbf{s}_{i}\right) = 1,\;\; m\!\left(\mathbf{s}_{i}\right) = \sum_{j = 1}^{J}y_{j}\!\left(\mathbf{s}_{i}\right)>0,\;\;
\binom{m\!\left(\s_{i}\right)}{\y\!\left(\s_{i}\right)} = \frac{m\!\left(\s_{i} \right)!}{\displaystyle\prod_{j = 1}^{J}\y_{j}\!\left(\s_{i}\right)!}.
\end{align*}

However, since the multivariate taxa counts in bacterial microbiota data are often overdispersed, we assume that $\mathbf{p}\!\left(\mathbf{s}_{i}\right)$ is a random vector following a Dirichlet distribution with parameter vector $\boldsymbol\alpha\!(\mathbf{s}_{i})$, and whose probability density function is given by
\begin{align*} 
P\left(\mathbf{p}\!\left(\mathbf{s}_{i}\right);  \boldsymbol\alpha\!\left(\mathbf{s}_{i}\right)\right) = \displaystyle\frac{\Gamma\left(\alpha_{+}\!\left(\mathbf{s}_{i}\right)\right)} {\displaystyle\prod_{j=1}^{J} \Gamma\left(\alpha_{j}\!\left(\mathbf{s}_{i}\right)\right)}\; \prod_{j=1}^{J} p_{j}\!\left(\mathbf{s}_{i}\right)^{\alpha_{j}\!\left(\mathbf{s}_{i}\right) -1}, 
\end{align*}
where $\boldsymbol\alpha\!\left(\mathbf{s}_{i}\right)^{\top} = \left(\alpha_{1}\!\left(\mathbf{s}_{i}\right),  \alpha_{2}\!\left(\mathbf{s}_{i}\right), \cdots,  \alpha_{J}\!\left(\mathbf{s}_{i}\right)\right)$, with $\alpha_{j}\!\left(\mathbf{s}_{i}\right) > 0 \; \forall j$, and $\alpha_{+}\!\left(\mathbf{s}_{i}\right) = \displaystyle\sum_{j=1}^{J} \alpha_{j}\!\left(\mathbf{s}_{i}\right)$.\\

By integrating out $\mathbf{p}\!\left(\mathbf{s}_{i}\right)$ from the joint distribution of $\mathbf{Y}\!\left(\mathbf{s}_{i}\right)$ and $\mathbf{p}\!\left(\mathbf{s}_{i}\right)$, the marginal distribution of $\mathbf{Y}\!\left(\mathbf{s}_{i}\right)$ given the total count $m\!\left(\s_{i} \right)$ follows a DM distribution with parameter vector $\boldsymbol\alpha\!\left(\mathbf{s}_{i}\right)$. Following \cite{subedi2020cluster}, the DM probability mass function can be expressed as
\begin{align}\label{HaldaneRep}
P\left(\y\left(\s_{i} \right);  \boldsymbol\alpha\left(\s_{i} \right),\; m\left(\s_{i} \right)\right)  =  \binom{m\left(\s_{i}\right)}{\y\left(\s_{i}\right)} \frac{\displaystyle\prod_{j = 1}^{J}\left[\displaystyle\prod_{t= 0}^{y_{j}\left(\s_{i}\right) - 1} \left(\alpha_{j}\left(\s_{i} \right) + t\right)\right]^{c_{j}\left(\s_{i}\right)}}{\displaystyle\prod_{t= 0}^{m\left(\s_{i} \right) - 1} \left( \displaystyle \sum_{j = 1}^{J}\alpha_{j}\left(\s_{i} \right) +	t\right)},
\end{align} 
where  $c_{j}(\mathbf{s}_{i}) = 1$ if $y_{j}(\mathbf{s}_{i}) \ge 1$; otherwise, $c_{j}(\mathbf{s}_{i}) = 0$.  To link the covariate effects to the mean response of $m\left(\s_{i} \right)\frac{\boldsymbol\alpha\left(\s_{i} \right)}{\alpha_{+}\left(\s_{i}\right)}$, a log-link function $\ln(\alpha_{j}(\s_{i})) = \x\left(\s_{i}\right)^{T} \boldsymbol\beta_{j}$ for each taxon $j=1, 2, \cdots, J$ is used.  \\

Let  $\pmb{\boldsymbol\beta}= \left[\boldsymbol\beta_{1}, \, \boldsymbol\beta_{2}, \, \cdots,\,  \boldsymbol\beta_{J}\right]$ with $\boldsymbol\beta^{T}_{j} = (\beta_{j0}, \, \beta_{j1},\, \cdots, \beta_{jq})$ for all $j$. Given $\pmb{\boldsymbol\beta}$ and $m\left(\s_{i}\right)$, the mean vector of $\Y\left(\s_{i}\right)$ is expressed as
\begin{align*}
\E\left[\Y\left(\s_{i} \right)\mid\pmb{\boldsymbol\beta}, \, m\left(\s_{i}\right)\right] = m\left(\s_{i} \right)\frac{\boldsymbol\alpha\!\left(\s_{i} \right)}{\alpha_{+}\left(\s_{i}\right)}
\end{align*} 
\noindent and the variance-covariance matrix of $\Y\left(\s_{i}\right)$ is given by
\begin{align*}
\Var(\Y(\s_{i})\mid \pmb{\boldsymbol\beta}, \, m(\s_{i}))   =  m(\s_{i})( 1 + \phi(\s_{i})(m(\s_{i}) - 1))\left(\diag\left(\frac{\boldsymbol\alpha(\s_{i})}{\alpha_{+}(\s_{i})}\right) - \frac{\boldsymbol\alpha(\s_{i})\boldsymbol\alpha(\s_{i})^{T}}{\alpha^{2}_{+}(\s_{i})}\right),
\end{align*} 
where $ \phi\left(\s_{i}\right) = \displaystyle\frac{1}{1 + \alpha_{+}\!\left(\s_{i}\right)}$ is  a location-specific overdispersion parameter, with $\phi\left(\s_{i}\right) \in\left(0, 1\right)$.

\subsection{Incorporating spatial mixed-effects} To  account for both environmental covariates and unobserved latent factors that influence the abundance of bacterial communities in the honeybee gut, we propose a mixed-effects model that includes both the fixed effects and random effects. The fixed effects capture the effects of the observed environmental covariates, while the random effects represent effects of unobserved sources at each location. Within this framework, we model the DM pseudocount parameter $\boldsymbol\alpha\!\left(\mathbf{s}_{i}\right)$ as a function of fixed effects of observed covariates and spatially structured random effects.  Let $\x(\s_{i}) = (1, x_{1}(\s_{i}), x_{2}(\s_{i}), \cdots, x_{q}(\s_{i}))^{T}$ be the $(q+1)$-dimensional design vector, with 1 for the intercept and $q$ covariates observed at location $\s_{i}$, and  let $\U\!\left(\s_{i}\right)^{\top} = \left(U_{1}\!\left(\s_{i}\right), U_{2}\!\left(\s_{i}\right), \cdots, U_{J}\!\left(\s_{i}\right)\right)$ be a vector of random effects across the $J$ taxa at location $\s_{i}$. Then, $U_{j}\!\left(\s_{i}\right)$ is a taxon-location-specific spatial random effect. Given a realized value $\mathbf{u}\!\left(\mathbf{s}_{i}\right)$ of the spatial random effect $\mathbf{U}\!\left(\mathbf{s}_{i}\right)$, the response variable $\mathbf{Y}\!\left( \mathbf{s}_{i}\right)$ is assumed to  follow a DM$(\boldsymbol\alpha(\s_{i}), m(\s_{i}))$ distribution, where a log-link function $\ln(\alpha_{j}(\s_{i})) = \x\!\left(\s_{i}\right)^{T} \boldsymbol\beta_{j} + u_{j}(\s_{i})$ is used to link the pseudocount to the linear predictor, $\boldsymbol\beta_{j}$ is a $\left(q+1\right)$-vector of regression parameters and $u_{j}(\s_{i})$ is a spatial random effect specific to taxon $j$ at location $\s_{i}$. \\

Suppose a honeybee apiary occupies a distinct geographical region $\mathbf{S}$, where each sample taken from a colony within the apiary is associated with a specific spatial location $\mathbf{s}_{i} \in \mathbf{S}$. Let $i, i' \in \{1, 2, \ldots, n\}$ denote the indices of the $i$th and $i'$th spatial observation locations, respectively.  A problem-specific definition of closeness determines the proximity between two spatial locations $\s_{i}$ and $\s_{i'}$. We consider $\s_{i}$ and $\s_{i'}$ as  spatial neighbors if the Manhattan distance $d\left(\s_{i},\, \s_{i'}\right) = \abs{s_{i1} - s_{i'1}} +  \abs{s_{i2} - s_{i'2}}$ between the two points is less than or equal to a threshold $d_{0}$  of influence. We define the spatial neighborhood structure among the $n$ spatial locations using an $n \times n$ matrix $\mathbf{R}$, where the $(i,i')$th entry can be defined as 
\begin{align}\label{MainNeighborhoodH}
R_{ii'} =
\begin{cases}
-1, & \text{if } d\!\left(\mathbf{s}_{i},\, \mathbf{s}_{i'}\right)  \le d_{0}, \quad i \neq i', \\
0,  & \text{if } d\!\left(\mathbf{s}_{i},\, \mathbf{s}_{i'}\right)  > d_{0},  \quad i \neq i', \\
r_{i}, & \text{if } i = i'.
\end{cases}
\end{align}
Here, $r_{i}$ denotes the number of neighbours of the spatial location $\mathbf{s}_{i}$, see  \cite{ugarte2014fitting} for details.  Based on Equation \eqref{MainNeighborhoodH},  we define the neighborhood of location  $\s_{i}$ as $N(\s_{i}) =\left\lbrace \s_{i'} : d\left(\s_{i}, \,\s_{i'}\right) \le d_{0}, \,i' \neq i, \,  i' = 1, 2, \cdots, n \right\rbrace$. \\

Let $\s.$  be the collection of the $n$ sampled honeybee locations in the study region $\mathbf{S}$ and  $\U_{j}\!\left(\s. \right)^{\top} \nobreak= \nobreak \left(U_{j}\!\left(\s_{1} \right), \, U_{j}\!\left(\s_{2} \right), \, \cdots, \, U_{j}\!\left(\s_{n} \right)\right)$ be the $n$-dimensional vector of random effects at the sampled locations for the $j$th taxon. Let $\rho_{j}\in\left(0, 1 \right)$ and $\sigma_{j}^{2}$ be the taxon-specific spatial dependence parameter and variance, respectively, and $\H = \I_{n} - \mathbf{R}$. As suggested in \cite{ugarte2014fitting} and  \cite{cressie2015statistics}, we use a multivariate Gaussian distribution to model the spatial random effects specific to taxon $j$, expressed as
\begin{align}\label{MainRandomEffect}
\U_{j}\!\left(\s. \right)  \sim \mathcal{N}\left(\0, \, \sigma_{j}^{2}\left(\I_{n}  -   \rho_{j}\H \right)^{-1}\right).
\end{align}

Incorporating the log-link function with mixed effects into Equation \ref{HaldaneRep}, the probability mass function of $\Y(\s_{i})$, given the realized value $\mathbf{u}\!\left(\s_{i}\right)$ of $\mathbf{U}(\s_{i})$ and the total count $m\!\left(\s_{i}\right)$,  is a spatial DM mixed-effects model given by

\small \begin{align}\label{Loggbfmain}
 P\left(\y\!\left(\s_{i}\right)\mid \pmb{\boldsymbol\beta},\, \mathbf{u}\left(\s_{i}\right),\, m\left(\s_{i}\right)\right)  
=\binom{m\left(\s_{i}\right)}{\y\left(\s_{i}\right)} \frac{\displaystyle\prod_{j = 1}^{J} \left[ \displaystyle\prod_{t= 0}^{y_{j}(\s_{i}) - 1} \left(\exp\left\lbrace \x\!\left(\s_{i}\right)^{T} \boldsymbol\beta_{j} + u_{j}(\s_{i}) \right\rbrace  + t\right)\right] ^{c_{j}\!\left(\s_{i}\right)}}{\displaystyle\prod_{t= 0}^{m\left(\s_{i}\right) - 1} \left( \displaystyle \sum_{j = 1}^{J}\exp\left\lbrace \x\!\left(\s_{i} \right)^{T} \boldsymbol\beta_{j} + u_{j}(\s_{i})\right\rbrace  +	t\right)}.
\end{align}

Let $\mathbf{Y}(\s.)$ and $\mathbf{U}(\s.)$ denote $n\times J$ matrices with $\left(i,\, j\right)$th entries  $\left[\mathbf{Y}\left(\s.\right) \right]_{ij} =Y_{j}\left(\s_{i}\right)$ and $\left[\mathbf{U}\!\left(\s.\right) \right]_{ij} = U_{j}\!\left(\s_{i}\right)$, respectively, and let  $\x(\s.)$ be an $n\times (q+1)$  design matrix with $i$th row $\x(\s_{i})$. For taxon $j$, we denote the corresponding parameter vector by $\boldsymbol\theta^{\top}_{j} = (\boldsymbol\beta_{j}^{T}, \sigma_{j}^{2}, \rho_{j})$ and represent the collection of parameter vectors across the $J$ taxa by $\pmb{\boldsymbol\theta}=[\boldsymbol\theta_{1}, \boldsymbol\theta_{2}, \cdots, \boldsymbol\theta_{J}]$. The log-likelihood function  of $\pmb{\boldsymbol\theta}$ given the observed value $ \mathbf{y}\left(\mathbf{s}.\right)$  of $\mathbf{Y}\left(\mathbf{s}.\right)$ and the realized value $\mathbf{u}\left(\mathbf{s}.\right)$ of $\mathbf{U}\left(\mathbf{s}.\right)$ can be written as
\begin{align}\label{Likelihoodmain}
\begin{aligned}
\ell\left(\pmb{\boldsymbol\theta}; \, \mathbf{y}\left(\s.\right), \mathbf{u}\left(\s.\right), \x(\s.) \right) 
=  &
\sum_{i = 1}^{n}\displaystyle\sum_{j = 1}^{J}\displaystyle\sum_{t= 0}^{y_{j}\left(\s_{i}\right) - 1} c_{j}\left( \s_{i}\right) \ln\left(\exp\left\lbrace \x\left(\s_{i} \right)^{T} \boldsymbol\beta_{j} + u_{j}\left(\s_{i} \right) \right\rbrace + t\right) - \\
&  \sum_{i = 1}^{n}\displaystyle\sum_{t= 0}^{m\left(\s_{i}\right) - 1} \ln\left( \displaystyle \sum_{j = 1}^{J}\exp\left\lbrace \x\left(\s_{i} \right)^{T} \boldsymbol\beta_{j} + u_{j}\left(\s_{i} \right) \right\rbrace +	t\right) +  \\ 
& \sum_{j = 1}^{J}\ln\mathcal{N}\left(\mathbf{u}_{j}(\s.)\mid\0, \, \sigma_{j}^{2}\left(\I_{n}  -   \rho_{j}\H \right)^{-1}\right) + \sum_{i=1}^{n}\ln\binom{m\left(\s_{i}\right)}{\y\left(\s_{i}\right)}
\end{aligned}
\end{align} 
where $\mathcal{N}(\cdot)$ represents the multivariate Gaussian density function. Maximization of this log-likelihood function is non-trivial due to its non-concave nature and the complexity arising from the inclusion of spatially structured dependence among random effects.  In what follows, we develop our parameter estimation procedure for the SDM mixed-effects model.
\section{Parameter estimation}\label{StatisticalEstimationmain}
Our parameter estimation procedure employs the Minorization-Maximization (MM) algorithm, which consists of two steps.  The minorization step constructs a surrogate function that minorizes the objective function, and the maximization step employs the Integrated Nested Laplace Approximation (INLA) to maximize the surrogate function. We briefly review the MM algorithm before deriving a suitable surrogate function for the minorization step. See \cite{zhou2010mm} for further details on the MM algorithm.

\subsection{MM algorithm}
Suppose we wish to find an estimate of $\pmb{\boldsymbol\theta}$ that maximizes the target objective function  $f\left(\pmb{\boldsymbol\theta}\right)$. Let $k \ge 1$ denote the iteration number of the optimization procedure. Instead of finding the maximizer of $f\left(\pmb{\boldsymbol\theta}\right)$ directly, we iteratively maximize a sequence of surrogate functions $g\left(\pmb{\boldsymbol\theta}\mid\pmb{\boldsymbol\theta}^{(k)}\right)$ that minorize the objective function $f\left(\pmb{\boldsymbol\theta}\right)$.  The MM algorithm is an optimization procedure that consists of two steps.
\begin{itemize}
\item[1.] {\it Minorization step}: We find $g\left(\pmb{\boldsymbol\theta}\mid\pmb{\boldsymbol\theta}^{(k)}\right)$ such that,
\begin{align*}
f\left(\pmb{\boldsymbol\theta}\right)  \geq  g\left(\pmb{\boldsymbol\theta}\mid\pmb{\boldsymbol\theta}^{(k)}\right)\;\; \text{for all}\;\; \pmb{\boldsymbol\theta}\;\; \text{and}\;\; f\left(\pmb{\boldsymbol\theta}^{(k)}\right)  =  g\left(\pmb{\boldsymbol\theta}^{(k)}\mid\pmb{\boldsymbol\theta}^{(k)}\right).
\end{align*}
In other words, $g\left(\pmb{\boldsymbol\theta}\mid\pmb{\boldsymbol\theta}^{(k)}\right)$ lies below $f\left(\pmb{\boldsymbol\theta}\right)$ and is tangent to the surface (or curve) of $f\left(\pmb{\boldsymbol\theta}\right)$  at the point $\pmb{\boldsymbol\theta}  = \pmb{\boldsymbol\theta}^{(k)}$. 
\item[2.] {\it Maximization step}: We find the value of  $\pmb{\boldsymbol\theta}$ that maximizes the surrogate function  $g\left(\pmb{\boldsymbol\theta} \mid\pmb{\boldsymbol\theta}^{(k)}\right)$; i.e., 
\begin{align*}
\boldsymbol\theta^{(k+1)} =  \argmax_{\pmb{\boldsymbol\theta}}g\left(\pmb{\boldsymbol\theta}\mid\pmb{\boldsymbol\theta}^{(k)}\right).
\end{align*}
\end{itemize}
We iteratively repeat Steps 1 and 2 until the objective function $f\left(\pmb{\boldsymbol\theta}\right)$ converges. The MM algorithm ensures ascent as it progresses. That is, we have 
\begin{align*}
f\left(\pmb{\boldsymbol\theta}^{(k+1)}\right)  \ge  g\left(\pmb{\boldsymbol\theta}^{(k+1)} \mid\pmb{\boldsymbol\theta}^{(k)}\right) \ge g\left(\pmb{\boldsymbol\theta}^{(k)} \mid\pmb{\boldsymbol\theta}^{(k)}\right) = 	f\left(\pmb{\boldsymbol\theta}^{(k)}\right),  
\end{align*}
which in turn ensures numerical stability during optimization. However, algorithm performance relies on the choice of surrogate function. 

\subsection{Minorization}
Our target function is the log-likelihood function $\ell\left(\pmb{\boldsymbol\theta}; \, \mathbf{y}\left(\s.\right), \mathbf{u}\left(\s.\right), \x(\s.) \right)$ in Equation \eqref{Likelihoodmain}. 
We seek a surrogate function $g\left(\pmb{\boldsymbol\theta} \mid\pmb{\boldsymbol\theta}^{(k)}\right)$ whose maximization is easier to find relative to the target function $f\left(\pmb{\boldsymbol\theta}\right)$. By replacing the first two terms in Equation \eqref{Likelihoodmain} with suitable respective minorizing surrogate  functions, we show that the resulting surrogate function is simply a pseudo weighted-Poisson log-likelihood function.  \\

For the first term in Equation \eqref{Likelihoodmain}, Jensen's inequality and the concavity of the logarithm yield the minorizing function on the right-hand side of the inequality \eqref{mainterm1}.
\begin{align}\label{mainterm1}
 \ln\left(\exp\left\lbrace \x(\s_{i})^{T} \boldsymbol\beta_{j} + u_{j}(\s_{i}) \right\rbrace  + t\right)  \ge&\frac{\exp\left\lbrace \x(\s_{i} )^{T} \boldsymbol\beta^{(k)}_{j} + u^{(k)}_{j}\!(\s_{i}) \right\rbrace  }{\exp\left\lbrace \x(\s_{i})^{T} \boldsymbol\beta^{(k)}_{j} + u^{(k)}_{j}\!(\s_{i}) \right\rbrace + t}(\x(\s_{i})^{T} \boldsymbol\beta_{j}  +  u_{j}(\s_{i}))  + A_{ijt}^{(k)},
\end{align}
where $A_{ijt}^{(k)}$ is a constant depending on $\boldsymbol\beta^{(k)}_{j}$ and $u^{(k)}_{j}\!(\s_{i})$, and is given by
\begin{align*}
A_{ijt}^{(k)} =  
& - \frac{\exp\left\lbrace \x\!\left(\s_{i} \right)^{T} \boldsymbol\beta^{(k)}_{j} + u^{(k)}_{j}\!\left(\s_{i} \right) \right\rbrace  }{\exp\left\lbrace \x\!\left(\s_{i} \right)^{T} \boldsymbol\beta^{(k)}_{j} + u^{(k)}_{j}\!\left(\s_{i} \right) \right\rbrace  + t} \left(\x\!\left(\s_{i} \right)^{T} \boldsymbol\beta^{(k)}_{j} + u^{(k)}_{j}\!\left(\s_{i} \right)\right) +\\
& \qquad\qquad \qquad\qquad \qquad\qquad \qquad 
\ln\left(\exp\left\lbrace \x\!\left(\s_{i} \right)^{T} \boldsymbol\beta^{(k)}_{j} + u^{(k)}_{j}\!\left(\s_{i} \right) \right\rbrace  + t\right).
\end{align*}

For the second term in Equation \eqref{Likelihoodmain}, we use the supporting hyperplane inequality based on the first-order Taylor expansion of the convex function $-\ln(x)$; that is, $ -\ln\left(x\right) \ge -\ln\left(y\right) -\frac{x-y}{y}$, to obtain the minorizing function given by the right-hand side of inequality \eqref{mainterm2}
\begin{align}\label{mainterm2}
-\ln\left(\displaystyle \sum_{j = 1}^{J}\exp\left\lbrace \x\!\left(\s_{i} \right)^{T} \boldsymbol\beta_{j} + u_{j}\!\left(\s_{i} \right) \right\rbrace  +	t\right) \ge -\frac{\displaystyle \sum_{j = 1}^{J}\exp\left\lbrace \x\!\left(\s_{i} \right)^{T} \boldsymbol\beta_{j} + u_{j}\!\left(\s_{i} \right) \right\rbrace  }{\displaystyle \sum_{j = 1}^{J}\exp\left\lbrace \x\!\left(\s_{i} \right)^{T} \boldsymbol\beta^{(k)}_{j} + u^{(k)}_{j}\!\left(\s_{i} \right) \right\rbrace  +	t} + A_{it}^{(k)},
\end{align}
where $A_{it}^{(k)}$ is a constant depending on $\boldsymbol\beta^{(k)}_{j}$ and $u^{(k)}_{j}\!\left(\s_{i}\right)$ and is given by
\[A_{it}^{(k)}  = \frac{\displaystyle \sum_{j = 1}^{J}\exp\left\lbrace \x(\s_{i})^{T} \boldsymbol\beta^{(k)}_{j} + u^{(k)}_{j}\!(\s_{i}) \right\rbrace }{\displaystyle \sum_{j = 1}^{J}\exp\left\lbrace \x(\s_{i})^{T} \boldsymbol\beta^{(k)}_{j} + u^{(k)}_{j}\!(\s_{i}) \right\rbrace  + t} - \ln\left(\displaystyle \sum_{j = 1}^{J}\exp\left\lbrace \x\!(\s_{i})^{T} \boldsymbol\beta^{(k)}_{j} + u^{(k)}_{j}\!(\s_{i}) \right\rbrace  +  t \right).\] 
Combining the minorizers from inequalities \eqref{mainterm1} and \eqref{mainterm2}, we obtain the following minorizer surrogate function for Equation \eqref{Likelihoodmain}:
\begin{align}\label{MainDecomp}
 g(\pmb{\boldsymbol\theta}\mid\pmb{\boldsymbol\theta}^{(k)})\;\; =  &\quad \hspace{-0.1in}\displaystyle  \sum_{j = 1}^{J}\Biggl\{ \sum_{i = 1}^{n} \omega^{(k)}(\s_{i})  \Biggl(y^{(k)}_{*j}(\s_{i})\Biggl(\x(\s_{i})^{T} \boldsymbol\beta_{j} +  u_{j}(\s_{i})\Biggr) - \exp\left\lbrace \x(\s_{i})^{T} \boldsymbol\beta_{j} + u_{j}(\s_{i} )\right\rbrace\Biggr) +\notag \\&\quad\ln\mathcal{N}(\mathbf{u}_{j}(\s.)\mid\0, \, \sigma_{j}^{2}(\I_{n}  -   \rho_{j}\H)^{-1})\Biggr\}  +  A^{(k)},\notag\\
\;\; =  & \quad \sum_{j = 1}^{J}g_{j}(\boldsymbol\theta_{j}\mid\boldsymbol\theta_{j}^{(k)})  +  A^{(k)},
\end{align}
where $	A^{(k)}$ is a constant with respect to $\pmb{\boldsymbol\theta}$, expressed as
\begin{align*}
A^{(k)} \;\; = \;\; \displaystyle\sum_{i = 1}^{n}\displaystyle\sum_{j = 1}^{J}\displaystyle\sum_{t= 0}^{y_{j}\left(\s_{i}\right) - 1}c_{j}\left( \s_{i}\right)A_{ijt}^{(k)} + \displaystyle\sum_{i = 1}^{n}\displaystyle\sum_{t= 0}^{m\left(\s_{i}\right) - 1}A_{it}^{(k)} + \displaystyle\sum_{i=1}^{n}\ln\binom{m\left(\s_{i}\right)}{\y\left(\s_{i}\right)}.
\end{align*}
Here, the taxon-specific surrogate function $g_{j}(\boldsymbol\theta_{j}\mid\boldsymbol\theta_{j}^{(k)})$ takes the form
\begin{align}\label{MainReexpressed}
\begin{aligned}
g_{j}(\boldsymbol\theta_{j}\mid\boldsymbol\theta_{j}^{(k)})  \;\; = &\quad \sum_{i = 1}^{n} \omega^{(k)}(\s_{i})  \Biggl(y^{(k)}_{*j}(\s_{i})\Biggl(\x(\s_{i})^{T} \boldsymbol\beta_{j} +  u_{j}(\s_{i})\Biggr) - \exp\left\lbrace \x(\s_{i})^{T} \boldsymbol\beta_{j} + u_{j}(\s_{i} )\right\rbrace\Biggr) + \\&\quad\ln\mathcal{N}(\mathbf{u}_{j}(\s.)\mid\0, \, \sigma_{j}^{2}(\I_{n}  -   \rho_{j}\H)^{-1}).
\end{aligned}
\end{align}
The quantities $\omega^{(k)}\left(\s_{i} \right)$ and $y^{(k)}_{*j}\left(\s_{i} \right)$ are defined as
\begin{align*}
\begin{aligned}
\omega^{(k)}\left(\s_{i} \right)  & \;\; =   \displaystyle\sum_{t= 0}^{m\left(\s_{i} \right)  - 1}\left(\displaystyle\sum_{j = 1}^{J}\exp\left\lbrace \x\left(\s_{i} \right)^{T} \boldsymbol\beta^{(k)}_{j} + u^{(k)}_{j}\left(\s_{i} \right) \right\rbrace  +	t\right)^{-1},\\ 
y^{(k)}_{*j}\left(\s_{i} \right) &\;\; = \;\; \displaystyle\frac{1}{\omega^{(k)}\left(\s_{i} \right) }\sum_{t= 0}^{y_{j}\left(\s_{i} \right)  - 1}\frac{c_{j}\left( \s_{i}\right)\exp\left\lbrace \x\left(\s_{i} \right)^{T} \boldsymbol\beta^{(k)}_{j} + u^{(k)}_{j}\left(\s_{i} \right) \right\rbrace  }{\exp\left\lbrace \x\left(\s_{i} \right)^{T} \boldsymbol\beta^{(k)}_{j} + u^{(k)}_{j}\left(\s_{i} \right) \right\rbrace  + t}.
\end{aligned}
\end{align*}

For each $j = 1, 2, \cdots, J$, when optimizing $g_{j}(\boldsymbol\theta_{j}\mid\boldsymbol\theta_{j}^{(k)})$ with respect to $\boldsymbol\beta_{j}$, we note that the first term of the taxon-specific surrogate function in Equation \eqref{MainReexpressed} resembles the log-likelihood function of a weighted Poisson mixed-effects regression model,  where (suppressing the iteration indicator $k$ for simplicity) $\omega\!\left(\s_{i} \right) $ is the weight, and  $y_{*j}\!\left(\s_{i}\right)$ is the observed value of the working response $Y_{*j}\!\left(\s_{i}\right)$. Since $Y_{*j}(\s_{i})$ is not a count variable, we assume that the working response $Y_{*j}\!\left(\s_{i}\right)$, conditional on the random effect $U_{j}\left(\mathbf{s}_{i}\right)$, follows a pseudo-weighted Poisson regression model, denoted by x$\omega$Poisson, specified as
\begin{align}\label{MainPoissLLH}
Y_{*j}(\s_{i}) \mid U_{j}\left(\mathbf{s}_{i}\right)  = u_{j}(\s_{i}) \sim \text{x$\omega$Poisson}\left( \alpha_{j}\left(\mathbf{s}_{i}\right) = \exp\{ \mathbf{x}\left(\mathbf{s}_{i}\right)^{T} \boldsymbol\beta_{j} + u_{j}(\s_{i})\},\, \omega\left(\s_{i} \right)\right).
\end{align}
Under this specification, the conditional mean and variance of the working response are both equal to $\alpha_{j}\left(\mathbf{s}_{i}\right)  = \exp\{ \mathbf{x}\left(\mathbf{s}_{i}\right)^{T} \boldsymbol\beta_{j} + u_{j}(\s_{i})\}$. The remaining term in  $g_{j}(\boldsymbol\theta_{j}\mid\boldsymbol\theta_{j}^{(k)})$ of  Equation \eqref{MainReexpressed} does not depend on any $\boldsymbol\beta_{j}.$ In addition, Equation \eqref{MainDecomp} shows that the minorizing surrogate function for Equation \eqref{Likelihoodmain} can be decomposed into a sum of $J$ independent functions (or taxon-specific surrogate functions). The taxon-specific surrogate function in Equation \eqref{MainReexpressed} resembles the log-likelihood function of a pseudo-weighted Poisson mixed-effects regression, which is the joint probability distribution function of $\U_{j}\left(\s.\right)$ and $\mathbf{Y}_{*j}\left(\s.\right)$. In short, we can maximize the multivariate objective function by separately (or in parallel) solving the $J$ univariate, taxon-specific optimization problems.
\subsection{Maximization} 
Since observations are dependent through spatially structured random effects $\U_{j}\!\left(\s. \right)$ with variance-covariance structure $\sigma_{j}^{2}\left(\I_{n}-\rho_{j}\H \right)^{-1}$, the optimization procedures for standard generalized linear mixed-effect models do not apply. Under a Bayesian framework, let $P\left(\boldsymbol\theta_{j}\right)$ represent the prior distribution for $\boldsymbol\theta_{j}$. The joint posterior distribution $P\left(\u_{j}\left(\s.\right), \,\boldsymbol\theta_{j}\mid \mathbf{y}_{*j}\left(\s.\right)\right)$  of $\U_{j}\left(\s.\right)$ and $\boldsymbol\theta_{j}$ is proportional to the product of the likelihood and prior distribution functions as follows, 
\begin{align}\label{JointPosteriorDistribution}
P\left(\u_{j}\left(\s.\right),\, \boldsymbol\theta_{j}\mid \mathbf{y}_{*j}\left(\s.\right)\right)  \propto\; & P\left(\boldsymbol\theta_{j}\right)P\left(\u_{j}\left(\s.\right)  \mid\boldsymbol\theta_{j}\right)  P\left(\mathbf{y}_{*j}\left(\s.\right) \mid \u_{j}\left(\s.\right),\,  \boldsymbol\theta_{j} \right).
\end{align}
By specifying non-informative prior distributions on the hyperparameters $\sigma_{j}^{2}$ and $\rho_{j}$ in Equation \eqref{MainRandomEffect} and on the parameter $\boldsymbol\beta_{j}$ in Equation \eqref{MainPoissLLH} for $j = 1, \ldots, J$, our full model can be summarized as follows:
\begin{align}\label{ModelConfiguration}
\begin{aligned}
\displaystyle\ln\left(\frac{1}{\sigma_{j}^{2}}\right)  & \sim \text{Log-Gamma}\left(a_{1}, a_{2}\right),\\
logit\left(\rho_{j}\right) &\sim\mathcal{N}\left(a_{3}, a_{4}\right),\\
\boldsymbol\beta_{j}  & \sim \mathcal{N}\left(\0, a_{5}\I_{q+1}\right),\\
\U_{j}(\s.)\mid \sigma^{2}_{j}, \; \rho_{j}&\sim  \mathcal{N}\left(\0, \; \sigma^{2}_{j}\left(\I_{n} -   \rho_{j}\H \right)^{-1}\right),\\
\ln\left(\alpha_{j}\left(\mathbf{s}_{i}\right)\right) &= \mathbf{x}(\mathbf{s}_{i}) \boldsymbol\beta_{j} + u_{j}\left(\s_{i}\right),\\
Y_{*j}\left(\s_{i}\right) \mid U_{j}\left(\s_{i}\right) = u_{j}\left(\s_{i}\right),\; \alpha_{j}\left(\mathbf{s}_{i}\right)&\sim  \text{x$\omega$Poisson}\left(\alpha_{j}\left(\mathbf{s}_{i}\right),\, \omega\left(\s_{i} \right)\right),
\end{aligned}
\end{align}
where $a_{1}$, $a_{2}$, $\cdots$, $a_{5}$ are hyperparameters of the respective hyperprior and prior distributions. In practice, we pre-specify these values at the time of optimization.\\

INLA-based optimization relies on the marginal posterior distributions of each component in $\mathbf{U}_{j}\left(\s.\right)$ and $\boldsymbol\theta_{j}$. We compute the marginal distributions $P\left(u_{j}\left(\s_{i}\right)  \mid \mathbf{y}_{*j}\left(\s.\right)\right)$ for $i = 1, 2, \cdots, n$ and $j \nobreak=\nobreak 1, 2, \cdots, J$, as well as $P\left(\theta_{b} \mid \y_{*j}\left(\s.\right)\right)$ for each component $\theta_{b}$ of $\boldsymbol\theta_{j}$, with $b = 1, 2, \cdots, q+3$. These marginal distributions are obtained from the joint posterior distribution $P\left(\u_{j}\left(\s.\right),\, \boldsymbol\theta_{j} \mid \mathbf{y}_{j*}\left(\s.\right) \right)$ in Equation \eqref{JointPosteriorDistribution} and are given by:
\begin{align}
P\left(\theta_{b} \mid \y_{*j}\left(\s.\right) \right)  &= \int P\left(\boldsymbol\theta_{j} \mid\y_{*j}\left(\s.\right)\right) d\boldsymbol\theta_{-b},\label{MainJDLVPar}\\
P\left( u_{j}(\s_{i})\mid \mathbf{y}_{*j}\left(\s.\right) \right) &= \int P\left(u_{j}\left(\s_{i}\right) \mid \mathbf{y}_{*j}\left(\s.\right),\, \boldsymbol\theta_{j}\right) P\left(\boldsymbol\theta_{j} \mid \mathbf{y}_{*j}\left(\s.\right) \right)d\boldsymbol\theta_{j}, \label{MainJDLV}
\end{align}
respectively, where $\boldsymbol\theta_{-b}$ denotes the subvector of $\boldsymbol\theta_{j}$ obtained by excluding the $b$th parameter, $\theta_{b}$.   \\

We are now perfectly positioned to use INLA, which uses numerical integration based on Laplace approximations \citep[Chap.~4]{ rue2009approximate, martins2013bayesian, Martínez-Minaya03072023, de1981asymptotic}.  In particular, to generate samples of $\boldsymbol{\theta}_{j}$, Laplace approximations are used to approximate the density function  $P\left(\boldsymbol\theta_{j} \mid \y_{*j}\left(\s.\right) \right)$ in Equation \eqref{MainJDLVPar}, which can be expressed as follows:
\begin{align}\label{ThetaApp}
P\left(\boldsymbol\theta_{j} \mid \mathbf{y}_{*j}(\s.)\right) \approx\displaystyle \frac{P\left(\mathbf{y}_{*j}(\s.)\mid \u_{j}(\s.),\,  \boldsymbol\theta_{j}\right)P\left(\u_{j}(\s.) \mid \boldsymbol\theta_{j}\right)  P\left( \boldsymbol\theta_{j};  \boldsymbol\vartheta\right)}{P\left(\u_{j}(\s.) \mid \mathbf{y}_{*j}(\s.),\, \boldsymbol\theta_{j}\right)}\Bigg|_{\u_{j}(\s.) = \hat{\u}_{j}(\s.)} ,
\end{align} 
where $\boldsymbol\vartheta$ denotes the vector of parameters of the prior and hyperprior distributions, $\hat{\u}_{j}(\s.)$ represents the mode (or maximizer) of $\ln P\left(\u_{j}(\s.),\, \mathbf{y}_{*j}(\s.)\mid \boldsymbol\theta_{j}\right)$ such that  $\nabla_{\u_{j}(\s.)}\ln P\left(\hat{\u}_{j}(\s.),\, \mathbf{y}_{*j}(\s.)\mid \boldsymbol\theta_{j}\right) = \0$, and  
\begin{align*}
P\bigl(\u_{j}(\s.) &\mid \mathbf{y}_{*j}(\s.),\, \boldsymbol\theta_{j}\bigr)  \approx  \mathcal{N}\left(\hat{\u}_{j}(\s.), -\left[\nabla_{{\u}_{j}(\s.)}^{2}\ln P\left(\hat{\u}_{j}(\s.),\; \mathbf{y}_{*j}(\s.)\mid \boldsymbol\theta_{j}\right)\right] ^{-1}\right),
\end{align*}
see Section {\color{blue}S1} of the  {\color{blue} Supplementary Material} for details. \\

To obtain samples of $\U_{j}(\s.)$ from the distribution in Equation \eqref{MainJDLV}, we first need to approximate the conditional density function $P\left(u_{j}\left(\s_{i}\right) \mid \mathbf{y}_{*j}\left(\s.\right),\, \boldsymbol\theta_{j}\right)$ for each observation, given by 
\begin{align}\label{RandomEffectApp}
P\left(u_{j}\left(\s_{i}\right) \mid \mathbf{y}_{*j}\left(\s.\right),\, \boldsymbol\theta_{j}\right) \approx\displaystyle \frac{P\left(\mathbf{u}_{j}\left(\s.\right), \, \mathbf{y}_{*j}\left(\s.\right),\, \boldsymbol\theta_{j} \right)}{P_{L}\left(\mathbf{u}_{j}\left(\s._{-i}\right) \mid u_{j}\left(\mathbf{s}_{i}\right), \, \mathbf{y}_{*j}\left(\s.\right),\,  \boldsymbol\theta_{j}\right)} \Bigg|_{\u_{j}(\s._{-i}) = \hat{\u}_{j}(\s._{-i})},
\end{align}
where  $P_{L}(\hat{\mathbf{u}}_{j}(\s._{-i}) \mid u_{j}(\mathbf{s}_{i}),\, \mathbf{y}_{*j}(\s.),\, \boldsymbol\theta_{j})$ represents the Laplace  approximation to the conditional distribution $P(\mathbf{u}_{j}(\s._{-i}) \mid u_{j}(\mathbf{s}_{i}), \,\mathbf{y}_{*j}(\s.),\, \boldsymbol{\theta})$, and  $\hat{\u}_{j}(\s._{-i})$ is the mode of this approximation. Equations \eqref{MainJDLV}  and \eqref{MainJDLVPar} are then solved via numerical integration using the approximations obtained in Equations \eqref{ThetaApp} and \eqref{RandomEffectApp}. Per \cite{rue2009approximate}, we use only a few grid points to effectively capture the distributional variability of the parameters and each marginal posterior $P\left( \theta_{b} \mid \mathbf{y}_{*j}\left(\s.\right) \right)$ is then  computed via an interpolation algorithm based on the density values  $P\left(\boldsymbol\theta_{j} \mid \mathbf{y}_{*j}\left(\s.\right)\right)$ evaluated at the integration points \citep{martins2013bayesian}.  Given each sampled grid point, the conditional posteriors $P\left(u_{j}\left(\mathbf{s}_{i}\right)  \mid \mathbf{y}_{*j}\left(\s.\right), \boldsymbol\theta_{j}\right) $ are evaluated, and the marginal posteriors $P\left(u_{j}\left(\s_{i}\right) \mid \mathbf{y}_{*j}\left( \s.\right)\right)$ are obtained through numerical integration. \\

Our derived MM-algorithm is now clear: we iteratively propose a minorizing surrogate function for the log-likelihood function in the minorization step. Within each iteration, we decompose
the surrogate function into a sum of (univariate) taxon-specific functions, and use INLA to maximize
the respective joint posterior distributions of random effects and parameters in the maximization step. See Section {\color{blue}S1} of the {\color{blue}Supplementary Material} for technical details, including the pseudo algorithm for the estimation procedure of the proposed SDM mixed-effects model. Our algorithm is implemented in the R software (https://github.com/FekaduBayisa/SDM-Mixed-Effects-Model).\\

Finally, we specify the hyperparameters of the hyperprior distributions in Equation \eqref{ModelConfiguration} as $a_{1}=1$, $a_{2}=0.025$, $a_{3}=0$, and $a_{4}=0.025$. We set $a_{5}=10^{3}$ in the prior distribution of $\boldsymbol\beta_{j}$. These specifications are used for both the simulation study and the real-data analysis. We found that these choices work well in practice; however, alternative specifications may also be adopted as needed.
\section{Simulation study}\label{SimulationStudy}
We conducted a simulation study to evaluate the performance of our proposed SDM mixed-effects model relative to that of the standard DM regression model, which does not account for spatial dependence between observations. Specifically, we considered eight simulation scenarios to investigate the comparative performance of the models using two levels of signal strength $\pmb{\boldsymbol\beta}$, noise variance $\boldsymbol\sigma^{2}$, and spatial dependence parameter $\boldsymbol\rho$.

\subsection{Simulation study design} \label{SimulationDesign}
We generated spatially sampled data from a bounded two-dimensional space $S \subset \R^{2}$, producing samples of observations at $n = 500$ spatial locations, denoted by $\s_{i}$, $i = 1, 2, \cdots, n$, for $J = 7$ taxa, based on $q = 4$ covariates. The total count $m\left(\s_{i}\right)$ at spatial location $\s_{i}$ was sampled from a log-normal distribution with a logarithmic-scale mean $\log\mu = 12$ and a logarithmic-scale standard deviation $\log\tau = 1$. Among the four covariates, $x_{i1}$ and $x_{i2}$ were generated from  standard normal distributions. The binary covariate $x_{i3}$ was generated from a Bernoulli$\left(0.45\right)$ distribution, while  the categorical covariate  $x_{i4}$ was generated from a multinomial$\left(1, \left(0.45, 0.3, 0.25\right)\right)$ distribution, taking one of three possible respective values (0, 1, or 2). Regression parameters $\boldsymbol\beta_{j}$, $j = 1, 2, \cdots, J$, were sampled from independent normal distributions with mean $0.25$  and standard deviation  $0.5$. Hyperparameters $\sigma^{2}_{j}$ and $ \rho_{j}$ were sampled from uniform distributions in the ranges $\left(0.01, 0.35\right)$ and $\left(0, 0.45\right)$, respectively.  Let $\mathbf{p}(\mathbf{s}_{i})^{\top} = (p_{1}(\s_{i}), \, p_{2}(\s_{i}), \,  \cdots, \, p_{J}(\s_{i}))$. Given a set of specified and simulated parameters values, we generated the response vector for each observation  as follows:
\begin{align} \label{MainsimRE}
\begin{aligned}
\U_{j}\left(\s.\right) 	\sim& \;\mathcal{N}\left(\0, \; \sigma_{j}^{2}\left(\I  -   \rho_{j}\H \right)^{-1}\right),\\
\alpha_{j}\left(\s_{i}\right) = & \exp\left\lbrace \x_{i}\boldsymbol\beta_{j} + u_{j}\left(\s_{i}\right)\right\rbrace,\\
\mathbf{p}\left(\mathbf{s}_{i}\right) \sim &\; \mbox{Dirichlet}\left(\alpha_{1}\!\left(\s_{i}\right), \alpha_{2}\!\left(\s_{i}\right), \cdots, \alpha_{J}\!\left(\s_{i}\right)\right), \\
m\left(\s_{i}\right) \sim & \;\mbox{Log-normal}\left(\mu,  \tau^{2}\right),\\
\Y\left(\s_{i}\right)\mid \u\left( \s_{i}\right)\sim &\;\mbox{Multinomial}\left(m\left(\s_{i}\right),\mathbf{p}\!\left(\mathbf{s}_{i}\right) \right),
\end{aligned}
\end{align}
where $i = 1, 2, \cdots, n$, $\u(\s_{i})$ denotes the realization of $\U(\s_{i})$ across the $J$ taxa at location $\s_{i}$ and $\x_{i}$ is a vector of covariates consisting of $x_{i1}$, $x_{i2}$ and $x_{i3}$, together with the indicator variables derived from the categorical covariate $x_{i4}$.\\

Spatial information in the simulated data can be captured using Manhattan distance between pairs of observation locations to generate the spatial neighbourhood matrix $\mathbf{H}$ with a neighborhood threshold $d_{0}=10$.  We used the Cholesky decomposition of the precision matrix $\displaystyle(\I -  \rho_{j}\H)/\sigma^{2}_{j}$ to efficiently sample random effects from the multivariate normal distribution. Using the same set of generated parameters, we simulated $m=100$ replicates of the multivariate count data $\mathbf{y}(\s.)$ for each of eight scenarios according to a factorial design represented by all combinations of two levels of each of three simulation parameters:  association strength ($\pmb{\boldsymbol\beta}$ and $2\pmb{\boldsymbol\beta}$) between the covariates and the pseudocounts, two levels of noise ($\boldsymbol\sigma^{2}$ and $2\boldsymbol\sigma^{2}$), and two levels of spatial dependence parameter ($\boldsymbol\rho$ and $2\boldsymbol\rho$).

\subsection{Evaluation metrics}\label{Evaluation Methods}
We evaluate the performance of our SDM mixed-effects model using three approaches.  First, we compare the regression coefficient estimates in the SDM mixed-effects model with that of the baseline DM regression model, which does not account for spatial dependence \citep{zhang2017regression,kim2018mglm} using box plots and 95\% empirical confidence intervals across the eight scenarios.  Second, we compare the sensitivity of the proposed model with that of the DM model across different sample sizes. Third, we evaluate the SDM mixed-effects model by comparing the estimated pseudocount  $\hat{\boldsymbol\alpha}(s_{i})=  \exp\{\x_{i}\hat{\pmb{\boldsymbol\beta}} + \hat{\mathbf{u}}\left(\s_{i}\right)\}$, $i = 1, 2, \cdots, n$, across the $n=500$ spatial locations with the corresponding true pseudocount vectors  $\boldsymbol\alpha(s_{i})$ used to generate the count data.\\

To compare the performance in estimating the covariate effects between the SDM mixed-effects model and the baseline DM model, we compute the Absolute Bias Difference (ABD) and the Mean Absolute Error Difference (MAED) between the true and estimated regression coefficients, respectively, given by
\begin{align*}
\begin{aligned}
\text{ABD}(\beta_{kj}) &= \left|\left(\frac{1}{m}\sum_{t = 1}^{m} \hat{\beta}_{kjt}^{\text{SDM}}\right) - \beta_{kj}\right| - \left|\left(\frac{1}{m}\sum_{t = 1}^{m} \hat{\beta}_{kjt}^{\text{DM}}\right) - \beta_{kj}\right|,\\
\text{MAED}(\beta_{kj}) &= \frac{1}{m} \sum_{t = 1}^{m} \left( \left\lvert \,\hat{\beta}_{kjt}^{\text{SDM}} - \beta_{kj} \right\rvert - \left\lvert\, \hat{\beta}_{kjt}^{\text{DM}} - \beta_{kj} \right\rvert \right),
\end{aligned}
\end{align*}
where $\hat{\beta}_{kjt}$ denotes the estimate of $\beta_{kj}$ (under the model specified in the superscript) obtained from the $t^{th}$ simulated dataset, with $t = 1, 2, \ldots, m$; $k = 0, 1, 2, \dots, q$, and $j = 1, 2, \dots, J$.  We further compute the MAED in estimating the pseudocounts and observed counts, respectively, at each spatial location as 
\begin{align*}
\text{MAED}\left(\alpha_{j}(\s_{i})\right) &= \frac{1}{m} \sum_{t = 1}^{m} \left(\left\lvert \hat{\alpha}_{jt}^{\text{SDM}}(\s_{i})- \alpha_{jt}(\s_{i})\right\rvert - \left\lvert \hat{\alpha}_{jt}(\s_{i})^{\text{DM}} - \alpha_{jt}(\s_{i}) \right\rvert \right),\\
\text{MAED}\left(y_{j}(\s_{i})\right) &= \frac{1}{m} \sum_{t = 1}^{m} \left( \left\lvert \hat{y}_{jt}^{\text{SDM}}(\s_{i}) -y_{jt}(\s_{i}) \right\rvert - \left\lvert \hat{y}_{jt}^{\text{DM}}(\s_{i}) - y_{jt}(\s_{i})\right\rvert \right),
\end{align*}
where $\hat{\alpha}_{jt}(\s_{i})$ is the estimated pseudocount under the model specified in the superscript and $\hat{y}_{jt}(\s_{i})$ is the mean fitted value of the count $y_{jt}(\s_{i})$. Negative ABD and MAED values indicate that the SDM mixed-effects model achieves smaller absolute bias and mean absolute error than the DM model, respectively and hence are associated with better model performance. 

\subsection{Simulation results}
Table \ref{table:ParameterEstimates} presents the true values and median estimates of the regression parameters for each taxon under the SDM mixed-effects and DM models using the 100 replicates generated under the simulation scenario $(2\pmb{\boldsymbol\beta}, \boldsymbol\sigma^{2}, 2\boldsymbol\rho)$.  In general, the SDM mixed-effects model provides parameter estimates that were closer to the true values than those obtained from the DM model across the seven taxa. Among the 42 regression parameters, the median estimates obtained using the SDM mixed-effects model were closer to the true parameter values for 36 parameters, whereas those obtained using the DM regression model were closer for only one parameter. For the remaining five parameters, the median estimates from the two models were equally close to the true values.\\

Figure~\ref{fig:Regressionpar7} presents box plots of the estimated regression parameters across 8 scenarios for taxon 7 under both the SDM mixed-effects and DM regression  models. Rows correspond to parameter estimates while columns correspond to simulation scenarios. The solid vertical lines represent the associated empirical 95\% confidence interval, and the horizontal dashed lines indicate the true value of the regression parameter. Overall, parameter estimates from our proposed SDM mixed-effects model showed narrower empirical confidence intervals and smaller empirical interquartile ranges relative to those from the DM model. Further, over the 100 simulation replicates, the medians of the regression parameter estimates from the SDM mixed-effects model were closer to the true parameter values than those from the DM model. For example, see the box plots for $\hat{\beta}_{1}$ when the association strength corresponding to taxon 7 was doubled ($2\boldsymbol\beta$). The DM model generally underestimated $\beta_1$ but the SDM mixed-effects model was able to estimate $\beta_{1}$ with a median close to the true value of $\beta_{1}$ and a much narrower empirical confidence interval. For numerical summaries of these box plots and analogous results for the other 6 taxa, see Section {\color{blue}S2} of the {\color{blue}Supplementary Material}.

\begin{figure}[H]
\centering
\captionof{table}{True regression parameter values and median estimates obtained from the SDM mixed-effects and DM regression models for the seven taxa under the simulation scenario $(2\pmb{\boldsymbol\beta}, \boldsymbol\sigma^{2}, 2\boldsymbol\rho)$. Each cell reports the true value of the parameter, followed by its corresponding median estimates obtained from the SDM mixed-effects and DM regression  models. }
\label{table:ParameterEstimates}
\begin{tabular}{c|r@{.}lr@{.}lr@{.}l|r@{.}lr@{.}lr@{.}l|r@{.}lr@{.}lr@{.}l}
& \multicolumn{6}{c}{$\beta_{0}$}
& \multicolumn{6}{c}{$\beta_{1}$}
& \multicolumn{6}{c}{$\beta_{2}$} \\
\cline{2-19}
Taxon
& \multicolumn{2}{c}{True}
& \multicolumn{2}{c}{SDM}
& \multicolumn{2}{c|}{DM}
& \multicolumn{2}{c}{True}
& \multicolumn{2}{c}{SDM}
& \multicolumn{2}{c|}{DM}
& \multicolumn{2}{c}{True}
& \multicolumn{2}{c}{SDM}
& \multicolumn{2}{c}{DM} \\
\hline
1 & -0 & 00 & -$\mathbf{0}$ & $\mathbf{00}$ & -0 & 01 & 0 & 63 & $\mathbf{0}$ & $\mathbf{63}$ & 0 & 57 & 0 & 42 & $\mathbf{0}$ & $\mathbf{42}$ & 0 & 40 \\
2 & -0 & 08 & -0 & 09 & -0 & 09 & 1 & 21 & $\mathbf{1}$ & $\mathbf{22}$ & 1 & 15 & -0 & 33 & $\mathbf{-0}$ & $\mathbf{33}$ & -0 & 34 \\
3 & 0 & 30 & 0 & 29 & 0 & 29 & 1 & 24 & $\mathbf{1}$ & $\mathbf{24}$ & 1 & 17 & 0 & 62 & $\mathbf{0}$ & $\mathbf{62}$ & 0 & 61 \\
4 & -0 & 41 & -0 & 42 & -0 & 42 & 2 & 81 & $\mathbf{2}$ & $\mathbf{82}$ & 2 & 74 & 0 & 06 & $\mathbf{0}$ & $\mathbf{06}$ & 0 & 04 \\
5 & -0 & 31 & $\mathbf{-0}$ & $\mathbf{31}$ & -0 & 30 & 0 & 06 & $\mathbf{0}$ & $\mathbf{06}$ & 0 & 01 & -0 & 22 & -0 & 21 & -$\mathbf{0}$ & $\mathbf{22}$ \\
6 & 0 & 41 & $\mathbf{0}$ & $\mathbf{40}$ & 0 & 41 & 2 & 26 & $\mathbf{2}$ & $\mathbf{26}$ & 2 & 19 & 0 & 36 & 0 & 37 & 0 & 35 \\
7 & 0 & 68 & $\mathbf{0}$ & $\mathbf{67}$ & 0 & 66 & 0 & 92 & $\mathbf{0}$ & $\mathbf{92}$ & 0 & 85 & 1 & 57 & $\mathbf{1}$ & $\mathbf{57}$ & 1 & 55 \\
\end{tabular}
\vspace{1em}

\begin{tabular}{c|r@{.}lr@{.}lr@{.}l|r@{.}lr@{.}lr@{.}l|r@{.}lr@{.}lr@{.}l}
& \multicolumn{6}{c}{$\beta_{3}$}
& \multicolumn{6}{c}{$\beta_{4}$}
& \multicolumn{6}{c}{$\beta_{5}$} \\
\cline{2-19}
Taxon
& \multicolumn{2}{c}{True}
& \multicolumn{2}{c}{SDM}
& \multicolumn{2}{c|}{DM}
& \multicolumn{2}{c}{True}
& \multicolumn{2}{c}{SDM}
& \multicolumn{2}{c|}{DM}
& \multicolumn{2}{c}{True}
& \multicolumn{2}{c}{SDM}
& \multicolumn{2}{c}{DM} \\
\hline
1 & 1 & 39 & $\mathbf{1}$ & $\mathbf{38}$ & 1 & 34 & 0 & 62 & $\mathbf{0}$ & $\mathbf{62}$ & 0 & 60 & 0 & 82 & $\mathbf{0}$ & $\mathbf{83}$ & 0 & 79 \\
2 & 0 & 14 & $\mathbf{0}$ & $\mathbf{14}$ & 0 & 11 & 0 & 59 & $\mathbf{0}$ & $\mathbf{59}$ & 0 & 58 & 0 & 60 & $\mathbf{0}$ & $\mathbf{61}$ & 0 & 57 \\
3 & 0 & 47 & $\mathbf{0}$ & $\mathbf{47}$ & 0 & 43 & 0 & 11 & $\mathbf{0}$ & $\mathbf{12}$ & 0 & 09 & 1 & 01 & $\mathbf{1}$ & $\mathbf{02}$ & 0 & 97 \\
4 & 1 & 26 & $\mathbf{1}$ & $\mathbf{27}$ & 1 & 23 & 0 & 76 & $\mathbf{0}$ & $\mathbf{76}$ & 0 & 74 & 1 & 27 & $\mathbf{1}$ & $\mathbf{28}$ & 1 & 24 \\
5 & 0 & 73 & $\mathbf{0}$ & $\mathbf{72}$ & 0 & 68 & -0 & 66 & -0 & 66 & -0 & 66 & 0 & 75 & $\mathbf{0}$ & $\mathbf{75}$ & 0 & 71 \\
6 & 0 & 39 & $\mathbf{0}$ & $\mathbf{39}$ & 0 & 36 & -0 & 19 & $\mathbf{-0}$ & $\mathbf{19}$ & -0 & 20 & 0 & 28 & $\mathbf{0}$ & $\mathbf{28}$ & 0 & 25 \\
7 & 1 & 47 & $\mathbf{1}$ & $\mathbf{47}$ & 1 & 44 & 0 & 40 & $\mathbf{0}$ & $\mathbf{40}$ & 0 & 39 & 1 & 90 & $\mathbf{1}$ & $\mathbf{90}$ & 1 & 86 \\
\end{tabular}
\end{figure}
\begin{figure}[H]
\centering
\begin{subfigure}[t]{2.7in}
\centering
\includegraphics[width=2.5in, height=1.25in]{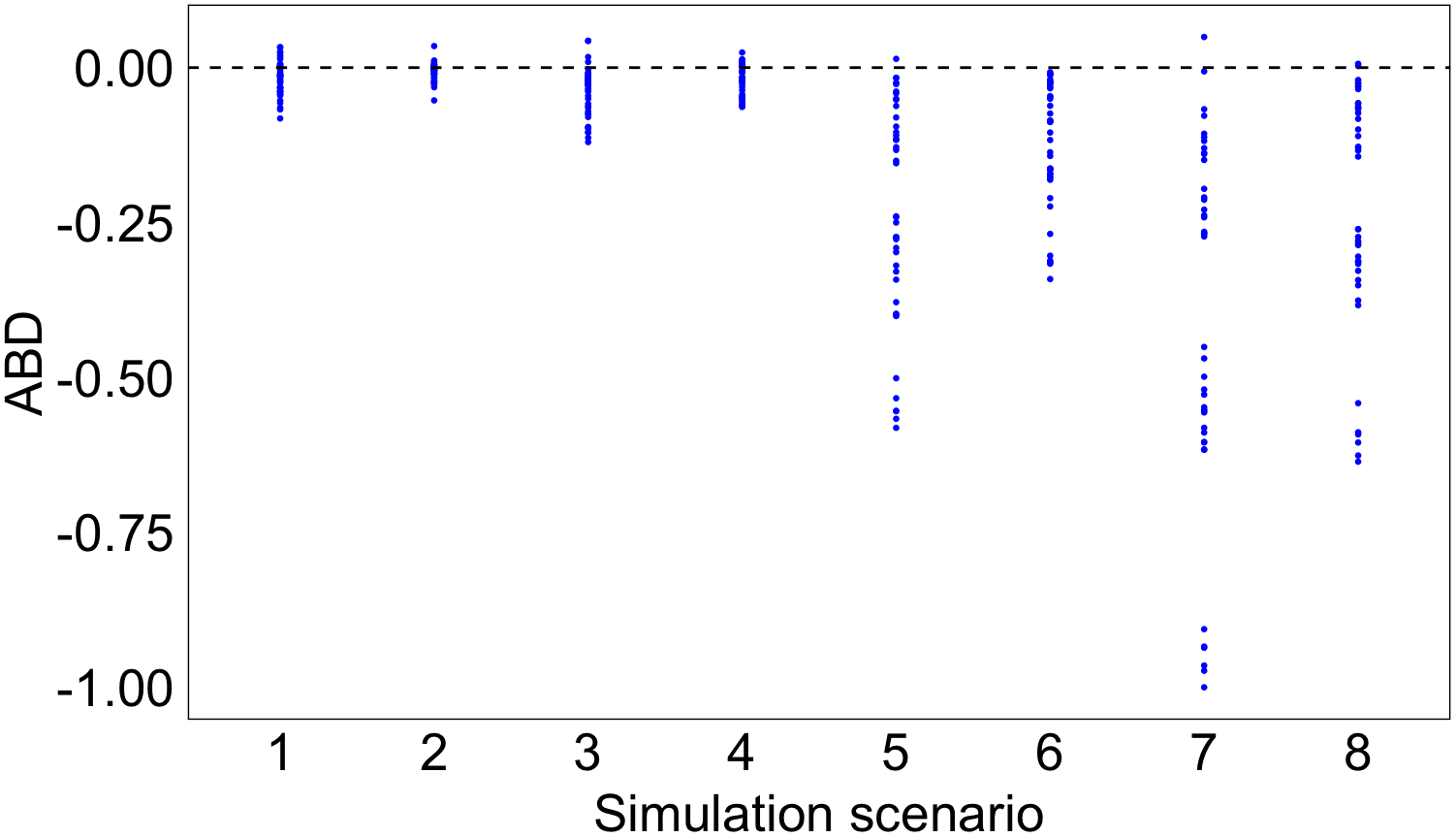}
\caption{ABD for regression parameters}
\label{fig:AbsBiasPropMinusAbsBiasBase}
\end{subfigure}\hfill
\begin{subfigure}[t]{2.7in}
\centering
\includegraphics[width=2.5in, height=1.25in]{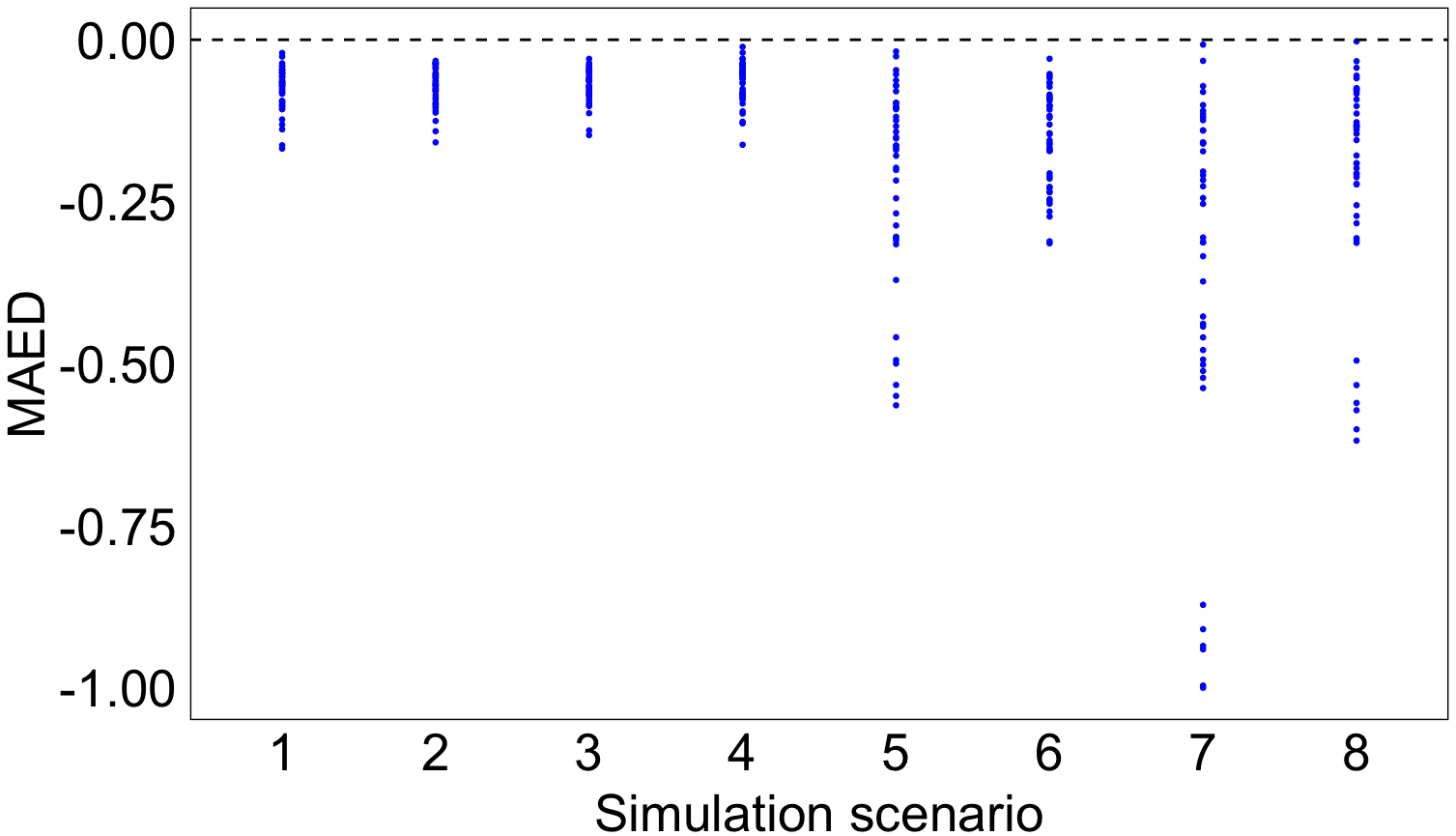}
\caption{MAED for regression parameters}
\label{fig:MAEPropMinusMAEBaseSigma1}
\end{subfigure}
\vspace{0.5em}
\begin{subfigure}[t]{2.7in}
\centering
\includegraphics[width=2.5in, height=1.25in]{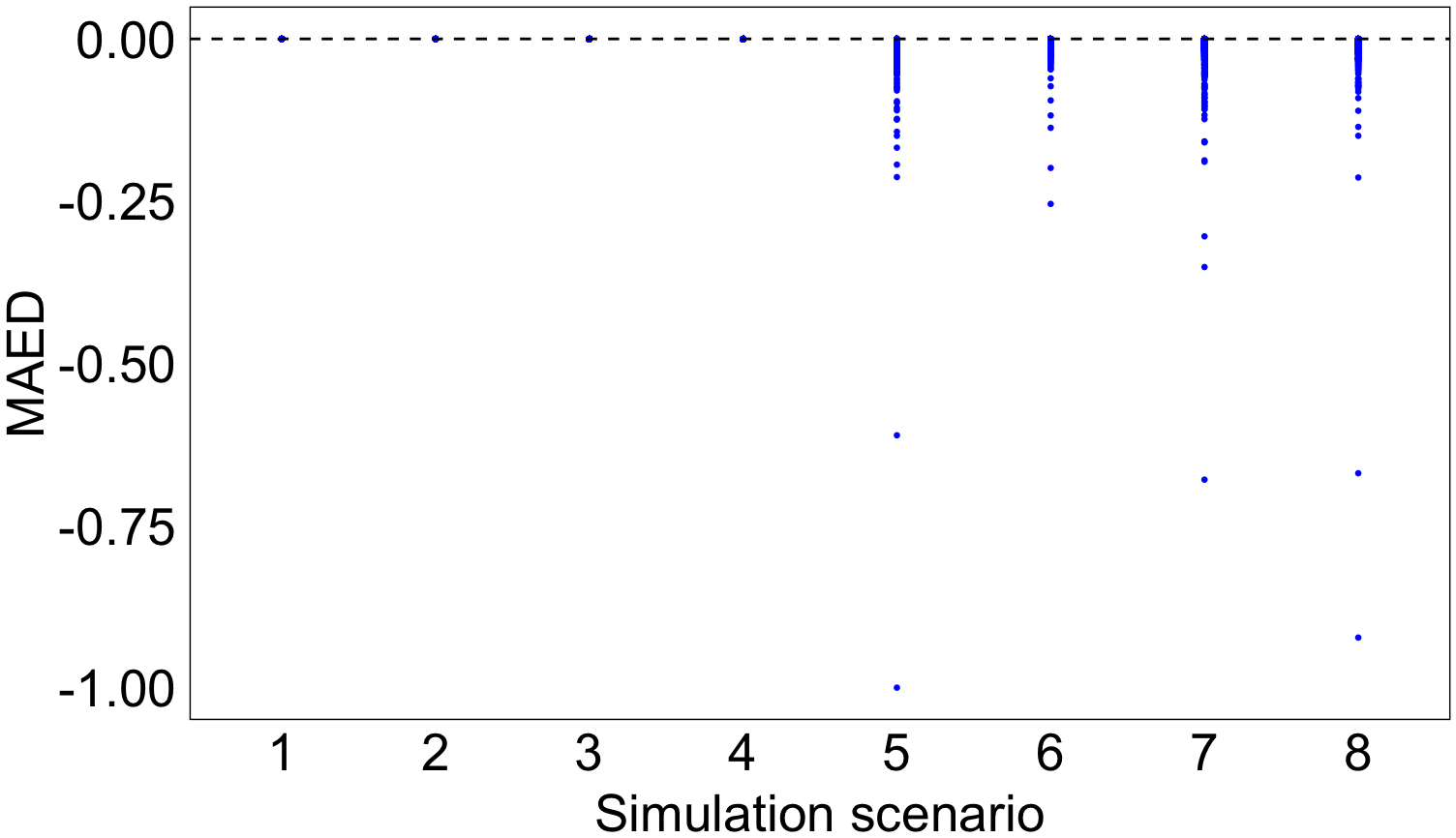}
\caption{MAED for pseudocounts}
\label{fig:Pseudocount}
\end{subfigure}\hfill
\begin{subfigure}[t]{2.7in}
\centering
\includegraphics[width=2.5in, height=1.25in]{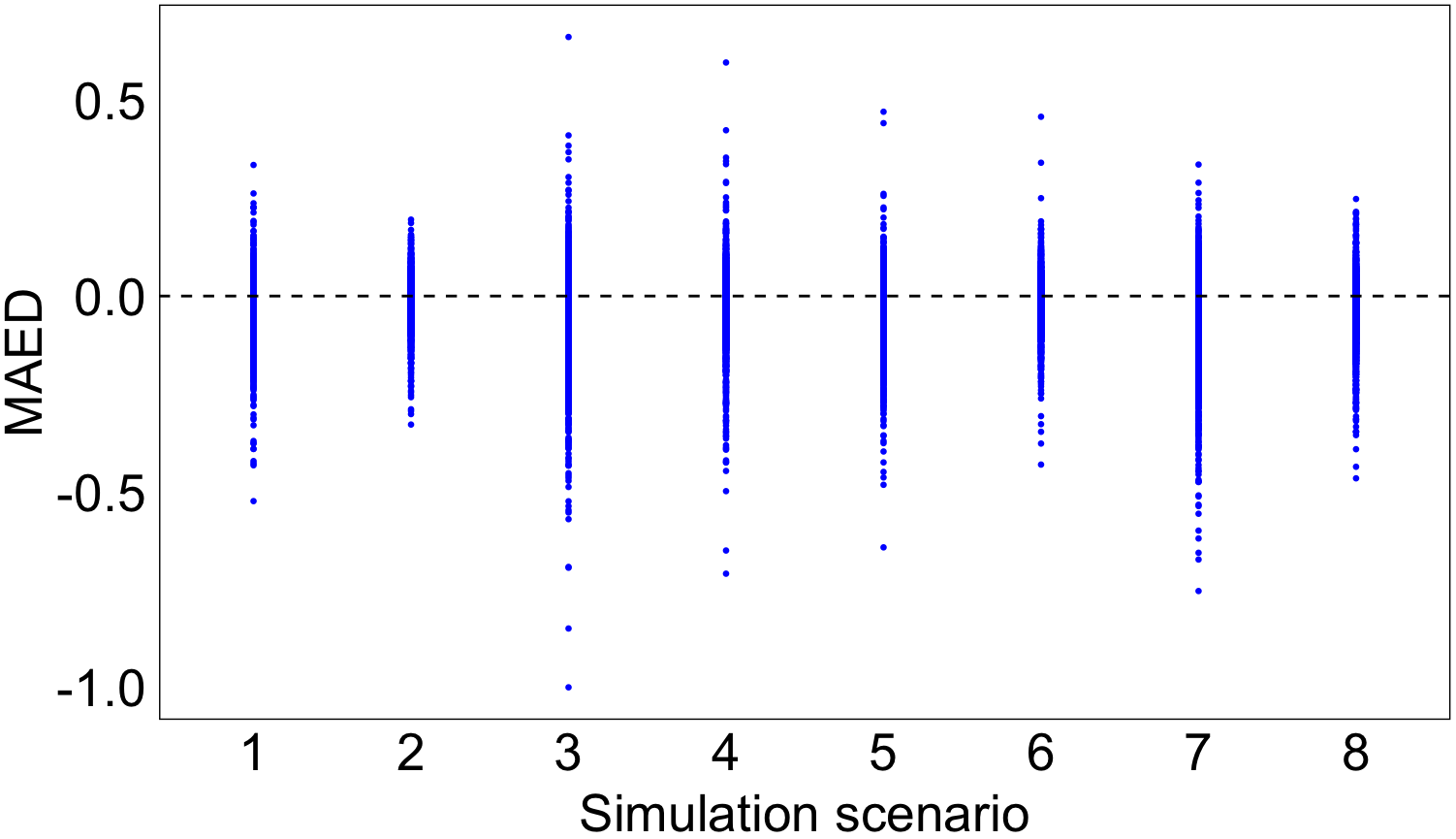}
\caption{MAED for counts}
\label{fig:count}
\end{subfigure}
\caption{Differences in performance metrics (SDM-DM) across the seven taxa.  (\subref{fig:AbsBiasPropMinusAbsBiasBase}) ABD for the regression parameters; (\subref{fig:MAEPropMinusMAEBaseSigma1}) MAED for the regression parameters; (\subref{fig:Pseudocount}) MAED for the  pseudocounts, and (\subref{fig:count}) MEAD for the  taxon counts. The horizontal line indicates zero difference.}
\label{fig:MainEvaluationSDMDM}
\end{figure}

To further compare the estimation performance of the proposed SDM mixed-effects and DM regression models, we examined the estimated regression parameters and pseudocounts, as well as the fitted values of the observed counts. Figure~\ref{fig:MainEvaluationSDMDM} presents the ABDs and MAEDs for all taxa and simulation replications across the different simulation scenarios. The majority (86.31\%) of the ABD values for the regression parameters were negative, indicating that the estimates from the SDM mixed-effects model generally showed smaller  bias than those estimated using the DM regression model (Figure~\ref{fig:MainEvaluationSDMDM}(\subref{fig:AbsBiasPropMinusAbsBiasBase})). Moreover, the MAED values for the parameter estimates were negative across all simulation scenarios and taxon categories, supporting that the SDM mixed-effects model consistently outperforms the DM regression model (Figure~\ref{fig:MainEvaluationSDMDM}(\subref{fig:MAEPropMinusMAEBaseSigma1})). Nearly all (99.88\%) of the MAED values for the pseudocounts were negative, indicating that the estimates from the SDM mixed-effects model were generally closer to the true pseudocount values than those from the DM regression model. However, the two models were competitive across the first four scenarios where the association strength was low ($\pmb{\boldsymbol\beta}$) (Figure~\ref{fig:MainEvaluationSDMDM}(\subref{fig:Pseudocount})). Interestingly, the improved performance of the SDM mixed-effects model was more discernible across simulation scenarios 4 to 8, where the effect size was doubled ($2\pmb{\boldsymbol\beta}$). However, for the fitted counts, 65.40\% of the MAED values were negative (Figure~\ref{fig:MainEvaluationSDMDM}(\subref{fig:count})). 
\begin{figure}[H]
\centering
\includegraphics[width = 5.4in, height = 6in]{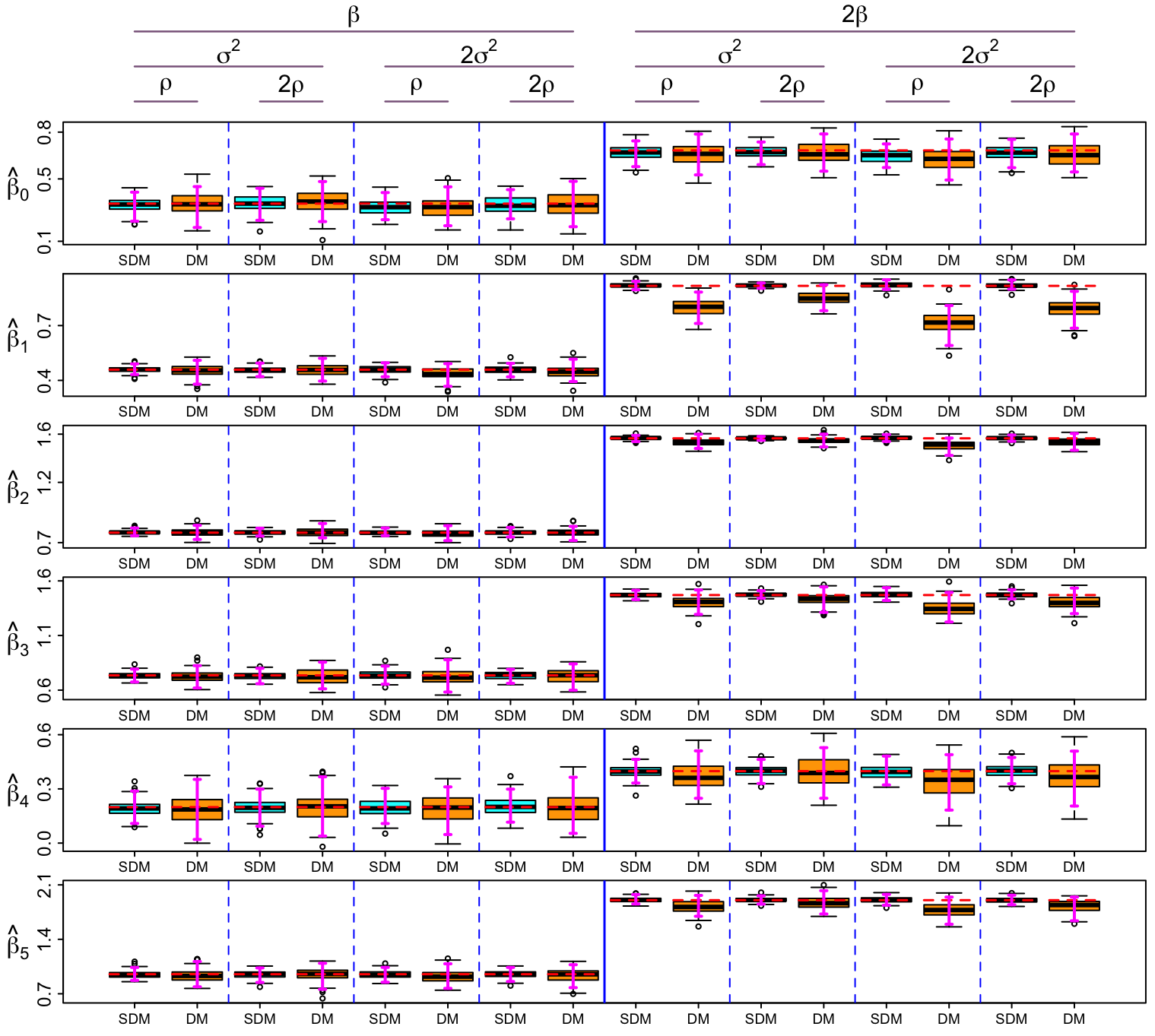}
\caption{Distribution of regression parameter estimates for the SDM mixed-effects and DM models. }
\label{fig:Regressionpar7}
\end{figure}
The sensitivity of the SDM mixed-effects and DM regression models to sample size was evaluated using 100 simulation replications for each of the sample sizes 300, 500, 700, and 900 under each of the eight simulation scenarios. We found that our proposed method was stable across all sample sizes and consistently outperformed the DM regression model. Detailed results of this sensitivity analysis are provided in Section {\color{blue}S2} of the {\color{blue} Supplementary Material}.
Figure \ref{fig:Pseudocountcorr} plots, by taxon, the median estimated pseudocounts from the 100 replications of simulation scenario ($2\pmb{\boldsymbol\beta}$, $\boldsymbol\sigma^{2}$, $2\boldsymbol\rho$)  against their corresponding true simulated values. The estimated pseudocounts were closely aligned  with the true pseudocounts, as the points in each plot tended to cluster around the line of equality (Pearson correlation:  $r \geq 0.93$).  
\begin{figure}[H]
\centering
\begin{minipage}[t]{5.4in}
\includegraphics[width=1.3in, height=1.3in]{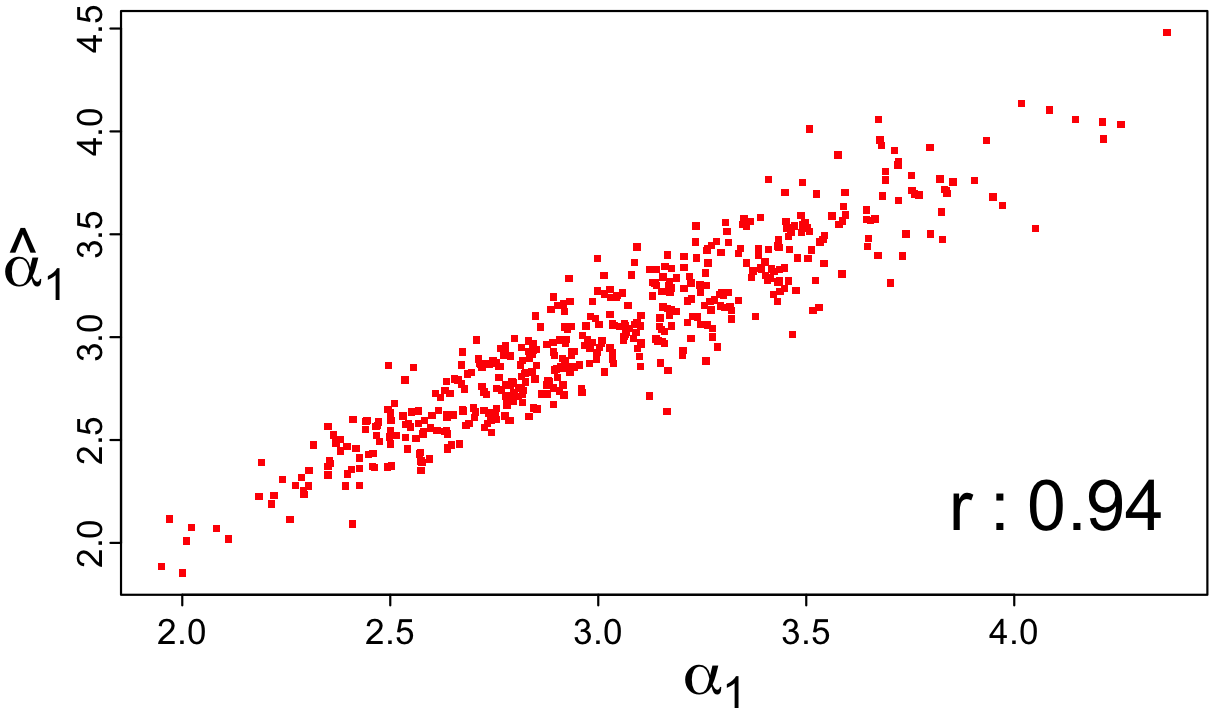}\hfill
\includegraphics[width=1.3in, height=1.3in]{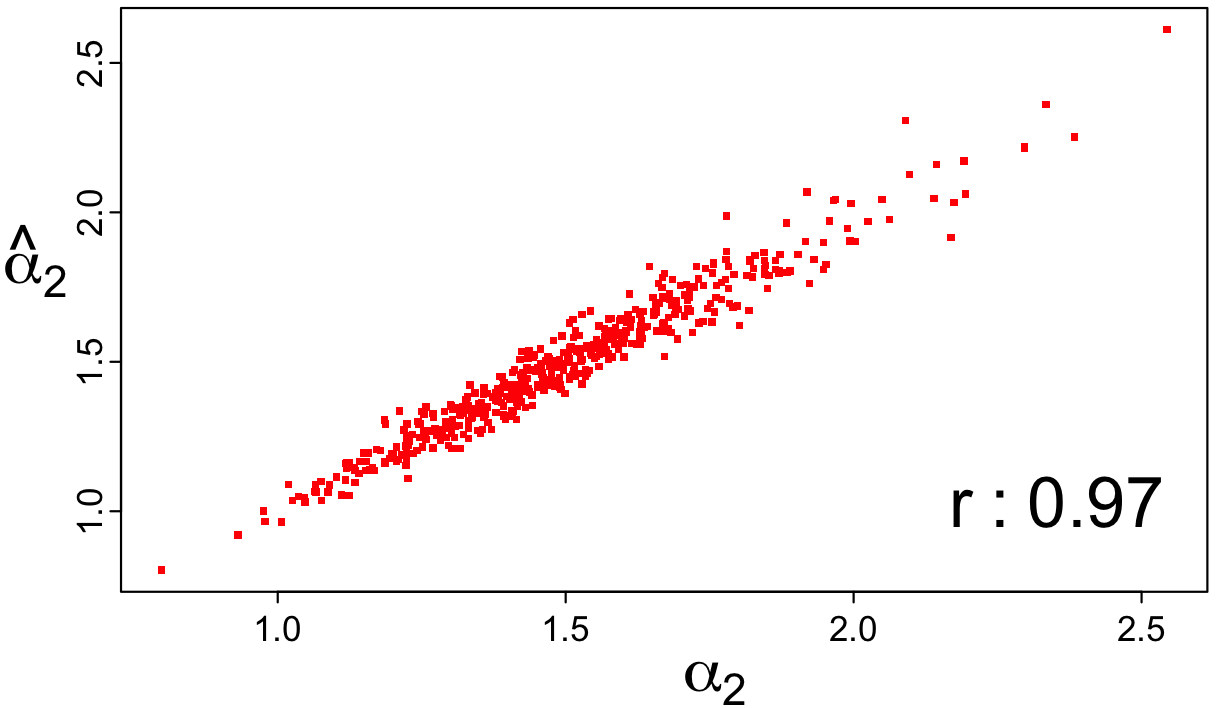}\hfill
\includegraphics[width=1.3in, height=1.3in]{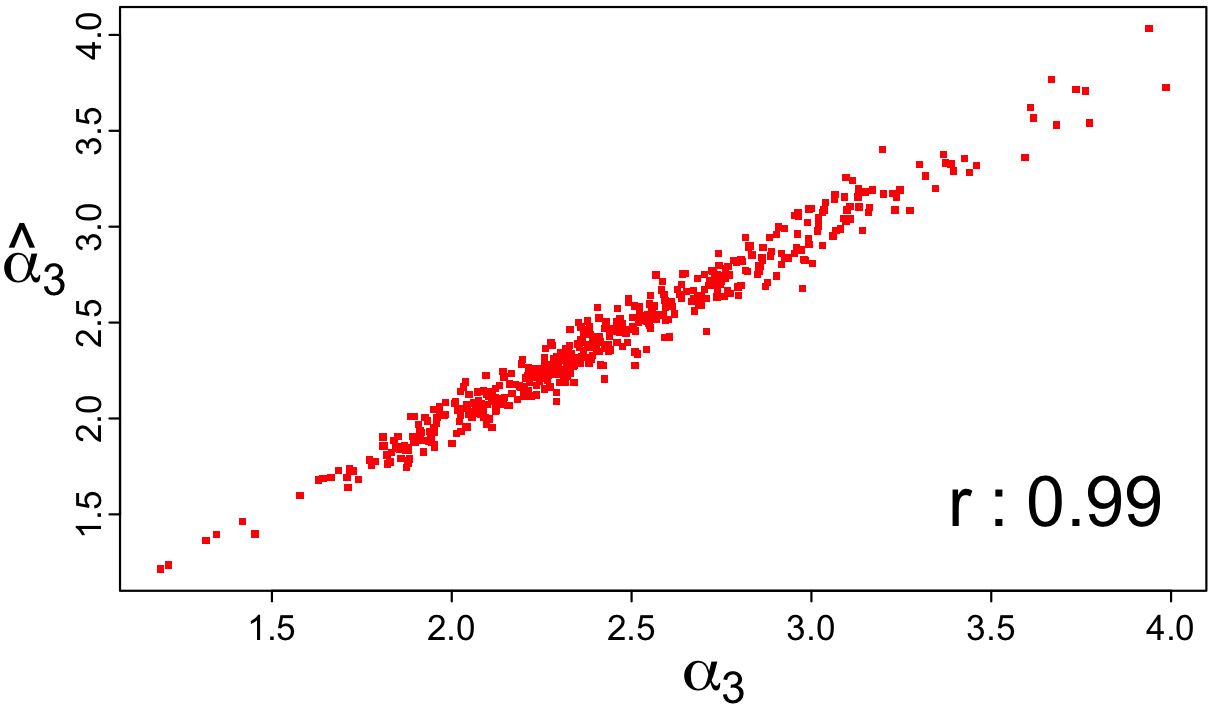}
\vspace{0.5em}
\end{minipage}
\begin{minipage}[t]{5.4in}
\includegraphics[width=1.3in, height=1.3in]{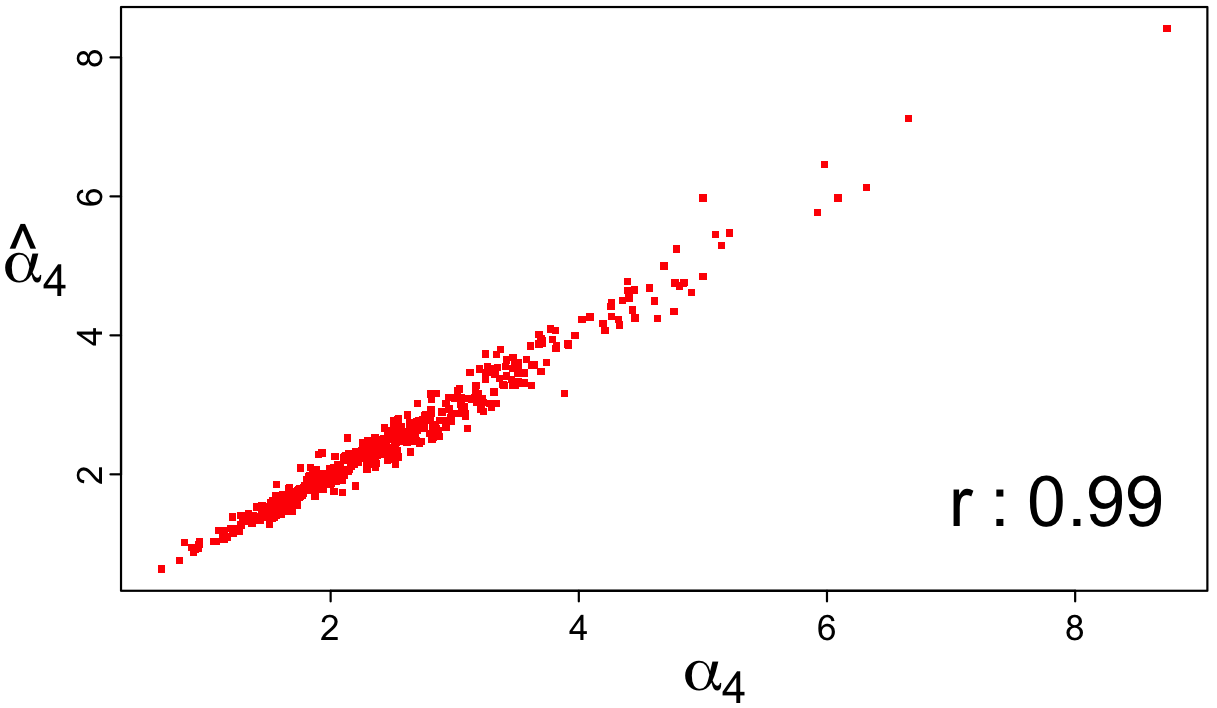}\hfill
\includegraphics[width=1.3in, height=1.3in]{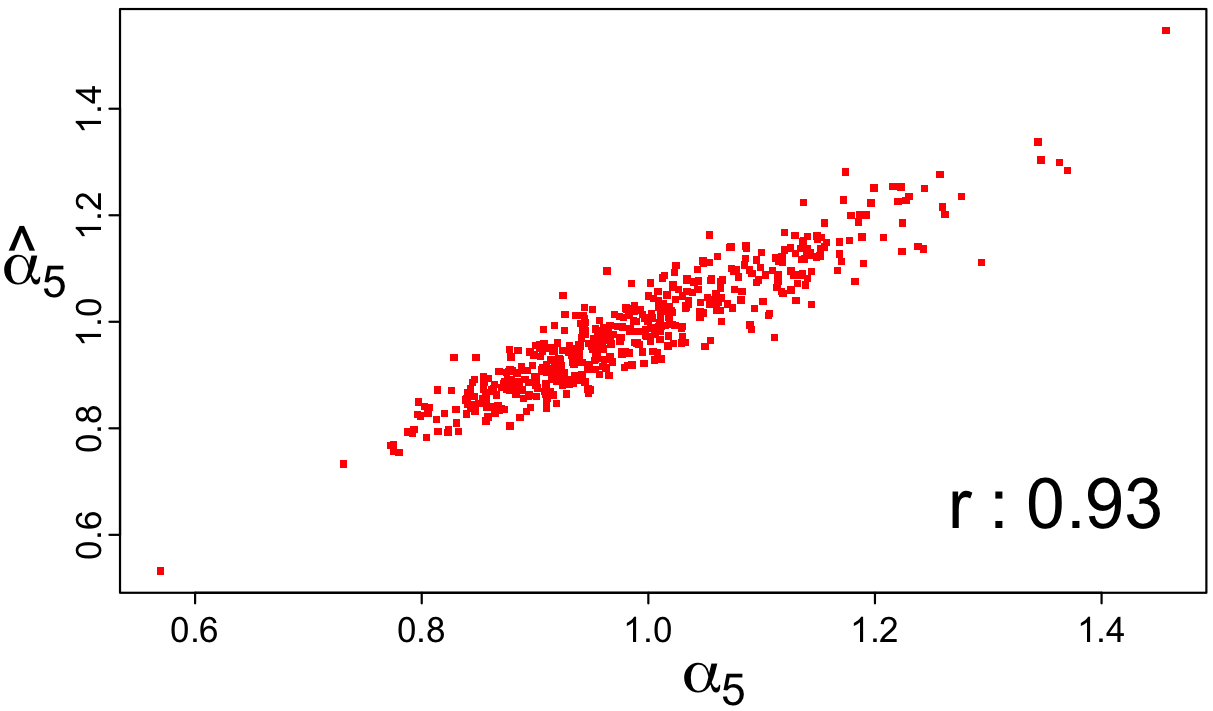}\hfill
\includegraphics[width=1.3in, height=1.3in]{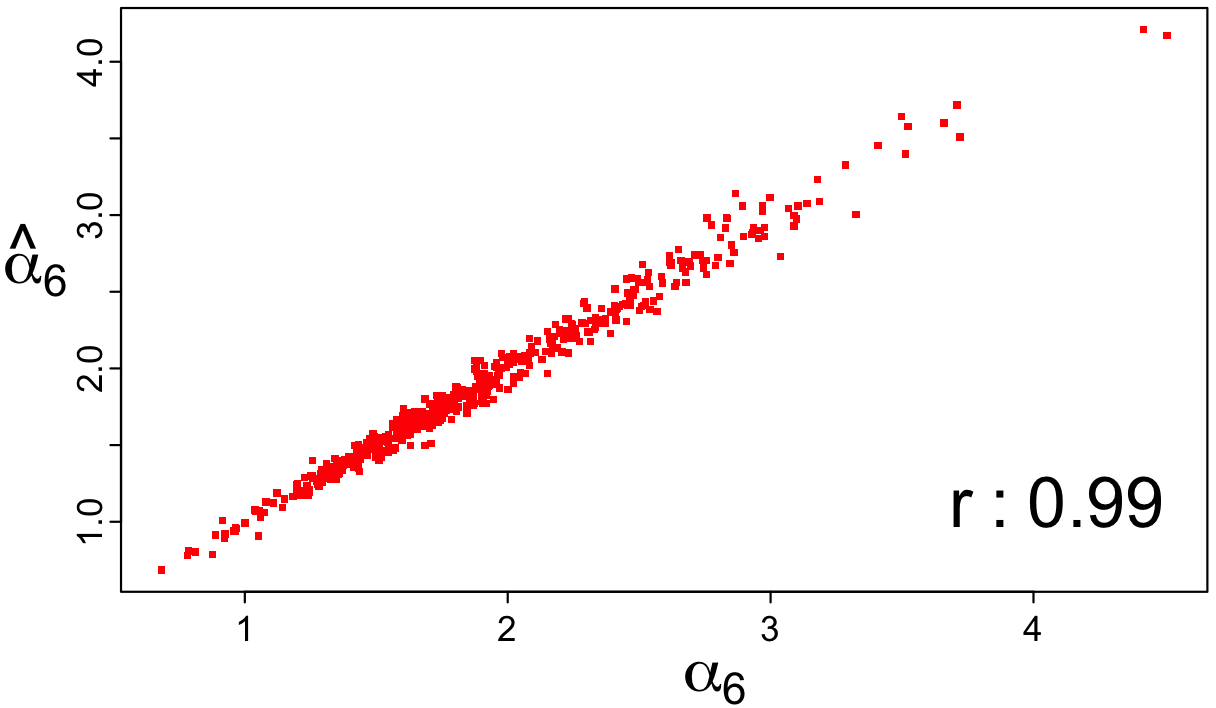}\hfill
\includegraphics[width=1.3in, height=1.3in]{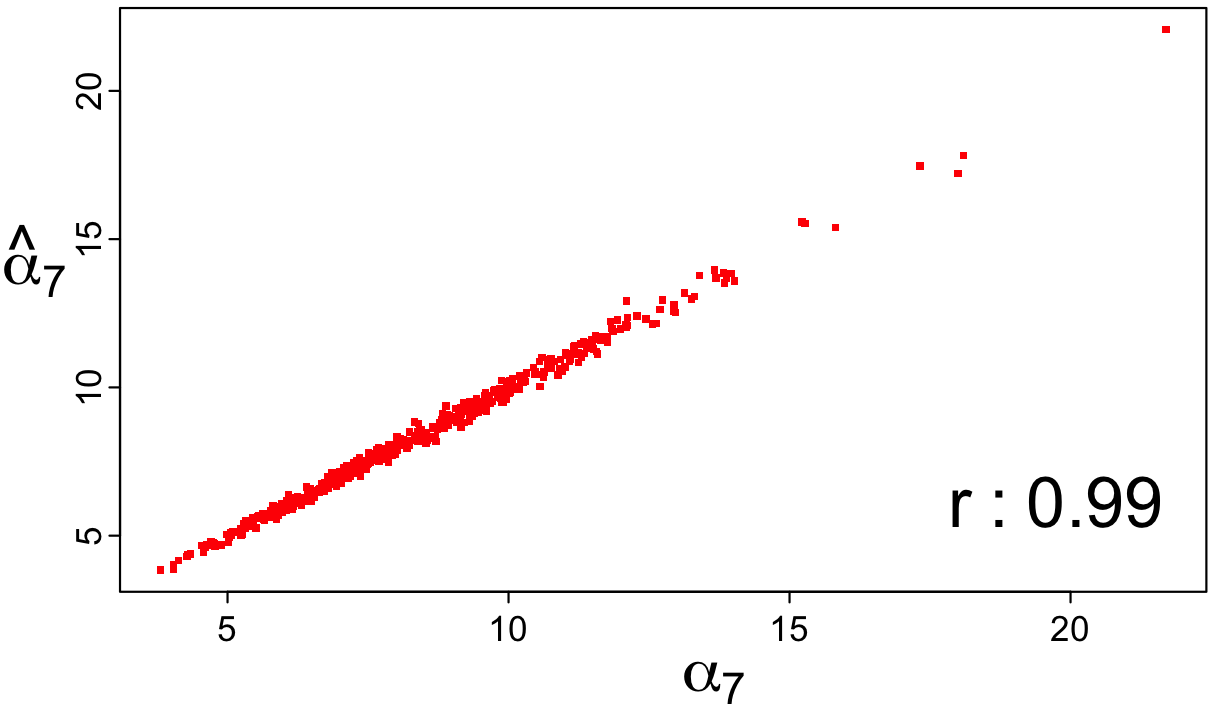}
\end{minipage}
\captionof{figure}{Scatter plots of median estimated pseudocount against median true pseudocount across 100 simulation replications, by taxon, under the simulation scenario ($2\pmb{\boldsymbol\beta}$, $\boldsymbol\sigma^{2}$, $2\boldsymbol\rho$).  The Pearson correlation coefficient is shown in the lower-right corner of each panel.}
\label{fig:Pseudocountcorr}
\end{figure}
\noindent These plots support that the proposed model performed well in estimating the pseudocounts.  When considering the mean estimates, the Pearson correlation coefficients were even higher, reaching at least 0.99 across taxa; see Section {\color{blue}S2} of the {\color{blue} Supplementary Material}.
\section{Application to honeybee gut microbiome data}\label{ApplicationToRealData}
The real data used in this study consist of honeybee gut microbiome data and environmental covariates \citep{bridson2022genetic}. Below, we describe the study area and covariates, but we refer the reader to \cite{bridson2022genetic} for details about DNA extraction, the sequencing of bacterial communities in the honeybee gut, and the techniques used to obtain the composition of the landscape or land-cover surrounding each colony. 

\subsection{Study area} 
\begin{figure}[H]
\centering
\includegraphics[width=5.5in, height=4in]{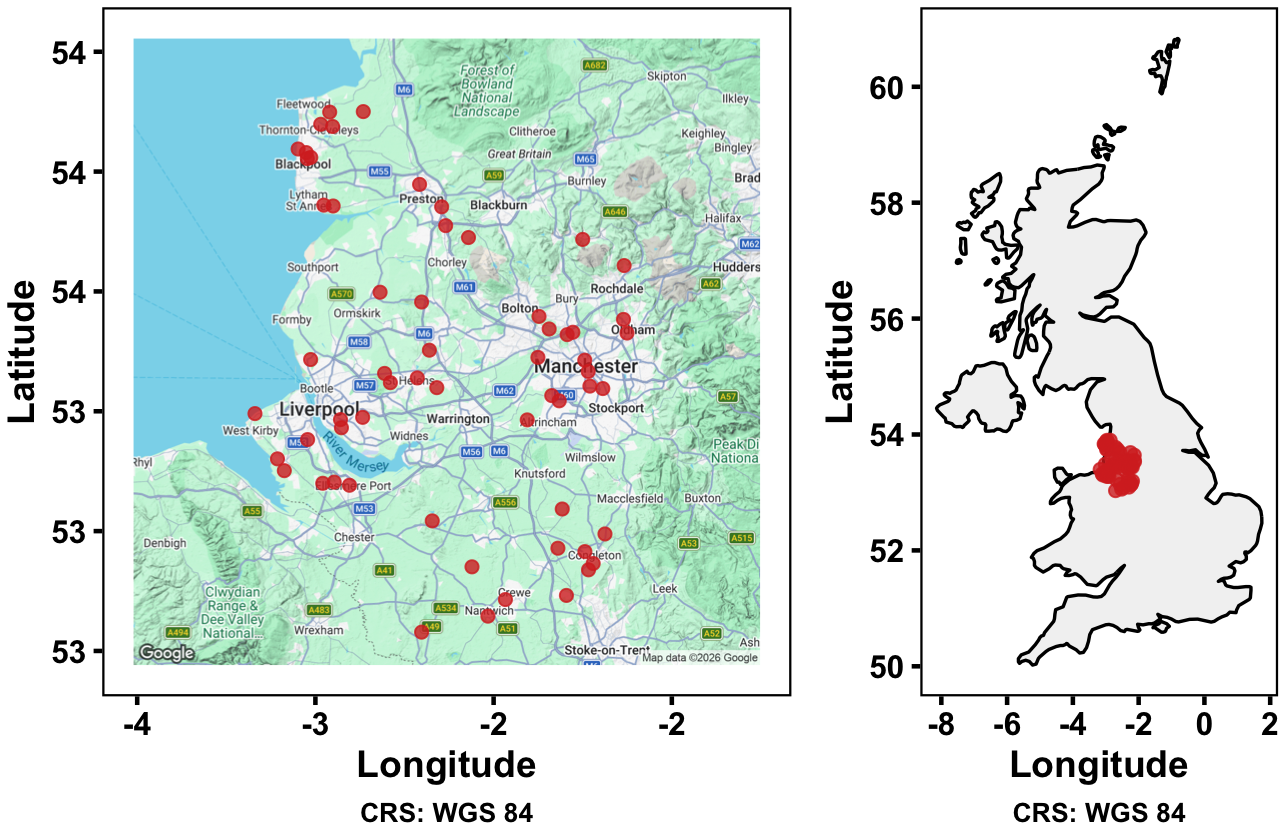}
\caption{Map of the study area in North-West England (left) and its location within the United Kingdom (right). The sample locations are shown as dots. }
\label{fig:MapOfStudyArea}
\end{figure}

Honeybees were collected from 64 colonies across North West England during May and June 2016. The colonies were located in both rural and urban areas, including three major urban centers, and were primarily managed by amateur beekeepers who volunteered to participate in the study. One colony per apiary was sampled, with five nurse bees randomly selected from each colony. Nurse bees are adult workers that remain within the nest, performing tasks such as feeding the brood and guarding the nest \citep{winston1987biology}. The nurse stage was chosen for sampling because these bees receive food from multiple foragers and distribute it to the larvae, making them more likely to reflect the overall microbiota community of the colony \citep{kapheim2015caste}. Of the 293 sampled honeybees, 286 bees from 60 colony locations remained after bioinformatics preprocessing of the microbiome sequencing data and the associated metadata, with two to five honeybee samples per colony. 
In Figure \ref{fig:MapOfStudyArea}, we show the 60 colony locations.
\subsection{Description of variables}
The composition of the landscape surrounding each colony, except one with no recorded GPS location, was determined using the Land-Cover Map 2015 (25 m raster resolution, Great Britain;  \cite{rowland2017land}). This map classifies each 25 m $\times$ 25 m pixel into one of 21 distinct land-cover categories. The Land-Cover Map raster layer was overlaid on the colony locations, and buffer zones were created to extract environmental covariates. The sizes of these buffer zones were selected based on the frequency at which honeybees forage at different distances from the colony \citep{steffan2003honeybee, visscher1982foraging, waddington1994comparisons}. The LecoS plugin \citep{jung2016lecos} was used to determine the proportion of each buffer zone belonging to each of the 21 land-cover classes at nested radii of  0.5, 1.5, 5, and 10~km around each sampled colony.\\

Following \cite{almeida2023geographical}, \cite{tilocca2024bee}, and \cite{bleau2020dynamics}, who analyzed honeybee gut microbiome composition at the family level, we focused on the six dominant taxa at the family level: \emph{Lactobacillaceae} (37\%), \emph{Orbaceae} (27\%), \emph{Bifidobacteriaceae} (12\%), \emph{Neisseriaceae} (11\%), \emph{Bartonellaceae} (8\%), and \emph{Acetobacteraceae} (4\%), which in total accounts for 99\% of the observed counts.  See Section {\color{blue}S3} of the {\color{blue} Supplementary Material} for summaries of taxon counts and percentages, as well as the numbers and percentages of nonzero counts across the samples at the family taxonomic level. The environmental features considered in this study include 13 land-cover classes:  Broadleaved Forest (BLF), Arable Land (AL), Improved Grassland (IG), Neutral Grassland (NG), Urban (U),  Suburban (S), Coniferous Woodland (CW),  Calcareous Grassland (CG), Acid Grassland (AG), Fen, Marsh, and Swamp (FMS), Heather (H), Heather Grassland (HG) and Bog (B).  Further details of the environmental covariates are available in \cite{rowland2017land}. The observed covariates were the proportions of the land-cover classes within each buffer zone. \\

Since buffer zones were nested, the land-cover classes relevant to our study that were present at any radii were also present at all larger radii, and thus contributed to the land-cover class proportions for the larger radii as well.  At any radii, we excluded land-cover classes absent in 10\% or more of the 60 sampling locations, which did not affect the inclusion of the land-cover classes within the 10 km
buffer zone.

\subsection{Analysis of honeybee gut microbiome data}
We applied our SDM mixed-effects and the standard (non-spatial) DM regression models to analyze the honeybee gut microbiome data, performing separate analyses for each buffer zone. Note that honeybees have a high potential to explore the landscape for floral resources due to their ability to travel long distances, up to 10~km from their colonies \citep{seeley1986social, couvillon2014dancing}.  We used 10~km as the distance threshold (i.e., $d_{0} = 10~\text{km}$) to define the spatial neighbourhood structure  in Equation \eqref{MainNeighborhoodH}, and initialized the regression parameter matrix ($\pmb{\boldsymbol\beta}$) at zero. \\

\Cref{ResultRelaData0.5km} and \Cref{ResultRelaData1.5km} report the parameter estimates and their corresponding 95\% credible intervals for buffer zones with radii of 0.5~km and 1.5~km, respectively. The associations observed for \emph{Lactobacillaceae}, \emph{Neisseriaceae}, \emph{Bifidobacteriaceae}, and \emph{Bartonellaceae} largely overlapped. These taxa were associated with nearly all land-cover classes within the 0.5~km buffer zone. However, \emph{Bifidobacteriaceae} was not associated with broadleaved forest or neutral grassland, while \emph{Bartonellaceae} was not associated with neutral grassland. By contrast, \emph{Orbaceae} was associated with only neutral grassland and  \emph{Acetobacteraceae} was associated with only arable and suburban land-cover classes within the 0.5~km buffer zone.\\

The taxon–land-cover class associations within the 1.5-km buffer zone largely differed from those within the 0.5-km buffer zone. For example, \emph{Bifidobacteriaceae} became associated with neutral grassland, while \emph{Bartonellaceae} and \emph{Orbaceae} were associated only with coniferous woodland and improved grassland, respectively. Within the 1.5~km buffer zone, \emph{Acetobacteraceae} was not associated with any land-cover classes. More generally, as the buffer radius increased from 0.5 to 1.5~km, fewer land-cover classes were associated with each taxon. This pattern may reflect the changing relative proportion of land-cover classes as the buffer area increases. Note that the number of land-cover classes included in the analysis varies across buffer zones. We found 6, 7, 12, and 13 relevant land-cover classes present, respectively, at the 0.5, 1.5, 5, and 10~km  buffer zones.

\begin{figure}[H]
\centering
\begin{minipage}{5.5in}
\captionof{table}{Parameter estimates (95\% credible intervals) from our SDM mixed-effects model, for 0.5~km buffer zone with columns (response) corresponding to bacterial taxa at the family level. Int = Intercept.}
\label{ResultRelaData0.5km}
\centering
\begin{tabular}{l|
r@{.}l@{\ }@{\ }r@{.}l@{,\ }r@{.}l@{\quad}
r@{.}l@{\ }@{\ }r@{.}l@{,\ }r@{.}l@{\quad}
r@{.}l@{\ }@{\ }r@{.}l@{,\ }r@{.}l@{\quad}
r@{.}l@{\ }@{\ }r@{.}l@{,\ }r@{.}l@{\ }}
 & \multicolumn{6}{c}{\emph{Lactobacillaceae}}
& \multicolumn{6}{c}{\emph{Orbaceae}}
& \multicolumn{6}{c}{\emph{Bifidobacteriaceae}}
& \multicolumn{6}{c}{\emph{Neisseriaceae}} \\
\hline
Int
& 2&05 & (1&62 & 2&48)$^{*}$
& 0&60 & (0&02 & 1&18)$^{*}$
& -2&28 & (-3&38 & -1&19)$^{*}$
& 0&71 & (-0&07 & 1&48) \\

BLF
& -0&67 & (-1&20 & -0&15)$^{*}$
& 0&31 & (-0&38 & 0&99)
& 1&25 & (-0&03 & 2&54)
& -1&39 & (-2&34 & -0&44)$^{*}$ \\

AL
& -2&08 & (-2&55 & -1&61)$^{*}$
& -0&35 & (-0&96 & 0&26)
& 1&45 & (0&30 & 2&60)$^{*}$
& -0&85 & (-1&66 & -0&04)$^{*}$ \\

IG
& -0&82 & (-1&27 & -0&36)$^{*}$
& 0&01 & (-0&59 & 0&61)
& 2&84 & (1&72 & 3&95)$^{*}$
& -0&90 & (-1&71 & -0&10)$^{*}$ \\

NG
& -1&81 & (-2&49 & -1&13)$^{*}$
& -1&27 & (-2&12 & -0&41)$^{*}$
& 1&19 & (-0&24 & 2&62)
& -3&17 & (-4&45 & -1&89)$^{*}$ \\

U
& -1&91 & (-2&38 & -1&43)$^{*}$
& -0&43 & (-1&05 & 0&19)
& 1&43 & (0&27 & 2&60)$^{*}$
& -1&60 & (-2&44 & -0&75)$^{*}$ \\

S
& -1&34 & (-1&78 & -0&90)$^{*}$
& -0&08 & (-0&67 & 0&51)
& 2&07 & (0&98 & 3&16)$^{*}$
& -0&91 & (-1&69 & -0&12)$^{*}$ \\
\hline
\end{tabular}

\vspace{0.4cm}
\centering
\scriptsize\begin{tabular}{l|
r@{.}l@{\ }@{\ }r@{.}l@{,\ }r@{.}l@{\quad}
r@{.}l@{\ }@{\ }r@{.}l@{,\ }r@{.}l@{\ }}
 & \multicolumn{6}{c}{\emph{Bartonellaceae}}
& \multicolumn{6}{c}{\emph{Acetobacteraceae}} \\
\hline
Int
& -4&71 & (-7&06 & -2&36)$^{*}$
& -2&70 & (-4&22 & -1&17)$^{*}$ \\

BLF
& 3&20 & (0&55 & 5&85)$^{*}$
& 0&83 & (-0&97 & 2&63) \\

AL
& 3&00 & (0&56 & 5&44)$^{*}$
& 1&61 & (0&03 & 3&19)$^{*}$ \\

IG
& 3&19 & (0&79 & 5&58)$^{*}$
& 1&53 & (-0&04 & 3&09) \\

NG
& 1&45 & (-1&56 & 4&45)
& 1&22 & (-0&72 & 3&17) \\

U
& 3&00 & (0&52 & 5&47)$^{*}$
& 1&53 & (-0&07 & 3&13) \\

S
& 3&81 & (1&48 & 6&15)$^{*}$
& 1&85 & (0&31 & 3&39)$^{*}$ \\
\hline
\end{tabular}

\vspace{0.2cm}

{\footnotesize\raggedright
\hspace{10em}$\ast$ indicates a significant association with the taxon at the 5\% level.\par
}
\end{minipage}
\end{figure}

\begin{figure}[H]
\centering
\begin{minipage}{5.5in}
\captionof{table}
{Parameter estimates (95\% credible intervals) from our SDM mixed-effects model, for 1.5~km buffer zone with columns (response) corresponding to bacterial taxa at the family level. Int = Intercept.}
\label{ResultRelaData1.5km}
\centering
\begin{tabular}{l|
r@{.}l@{\ }@{\ }r@{.}l@{,\ }r@{.}l@{\quad}
r@{.}l@{\ }@{\ }r@{.}l@{,\ }r@{.}l@{\quad}
r@{.}l@{\ }@{\ }r@{.}l@{,\ }r@{.}l@{\quad}
r@{.}l@{\ }@{\ }r@{.}l@{,\ }r@{.}l@{\ }}
 & \multicolumn{6}{c}{\emph{Lactobacillaceae}}
& \multicolumn{6}{c}{\emph{Orbaceae}}
& \multicolumn{6}{c}{\emph{Bifidobacteriaceae}}
& \multicolumn{6}{c}{\emph{Neisseriaceae}} \\
\hline
Int
& 0&55 & (0&28 & 0&84)$^{*}$
& 0&54 & (0&24 & 0&83)$^{*}$
& -1&06 & (-1&60 & -0&52)$^{*}$
& 0&31 & (-0&09 & 0&72) \\

BLF
& 1&87 & (1&40 & 2&34)$^{*}$
& 0&15 & (-0&42 & 0&71)
& 0&25 & (-0&71 & 1&21)
& -1&07 & (-1&92 & -0&22)$^{*}$ \\

AL
& -14&01 & (-17&92 & -10&11)$^{*}$
& -0&48 & (-4&18 & 3&23)
& 1&02 & (-5&80 & 7&53)
& -2&29 & (-7&79 & 3&18) \\

IG
& -0&35 & (-0&73 & 0&02)
& -0&48 & (-0&88 & -0&08)$^{*}$
& -0&22 & (-0&90 & 0&47)
& -0&56 & (-1&10 & -0&01)$^{*}$ \\

NG
& 0&42 & (0&09 & 0&75)$^{*}$
& -0&12 & (-0&48 & 0&24)
& 1&34 & (0&71 & 1&97)$^{*}$
& -0&70 & (-1&20 & -0&21)$^{*}$ \\

U
& -0&87 & (-1&81 & 0&07)
& 0&06 & (-0&97 & 1&09)
& 2&18 & (0&68 & 3&68)$^{*}$
& -0&90 & (-2&43 & 0&62) \\

S
& 0&13 & (-0&21 & 0&47)
& -0&15 & (-0&52 & 0&21)
& 0&65 & (0&01 & 1&29)$^{*}$
& -1&27 & (-1&82 & -0&73)$^{*}$ \\

CW
& -0&18 & (-0&50 & 0&14)
& -0&17 & (-0&52 & 0&17)
& 0&62 & (0&03 & 1&22)$^{*}$
& -0&59 & (-1&07 & -0&12)$^{*}$ \\
\end{tabular}

\vspace{0.4cm}
\centering
\scriptsize
\begin{tabular}{l|
r@{.}l@{\ }@{\ }r@{.}l@{,\ }r@{.}l@{\quad}
r@{.}l@{\ }@{\ }r@{.}l@{,\ }r@{.}l@{\ }}
 & \multicolumn{6}{c}{\emph{Bartonellaceae}}
& \multicolumn{6}{c}{\emph{Acetobacteraceae}} \\
\hline
Int
& -2&66 & (-3&85 & -1&47)$^{*}$
& -1&35 & (-2&00 & -0&71)$^{*}$ \\

BLF
& 0&61 & (-1&33 & 2&55)
& -0&51 & (-1&78 & 0&77) \\

AL
& -6&03 & (-23&66 & 11&24)
& 1&27 & (-6&44 & 8&96) \\

IG
& 0&80 & (-0&58 & 2&18)
& 0&42 & (-0&40 & 1&25) \\

NG
& 1&09 & (-0&30 & 2&47)
& -0&03 & (-0&80 & 0&74) \\

U
& 2&16 & (-0&70 & 5&02)
& -0&26 & (-2&42 & 1&89) \\

S
& 0&65 & (-0&76 & 2&05)
& 0&10 & (-0&68 & 0&89) \\

CW
& 1&97 & (0&72 & 3&22)$^{*}$
& 0&61 & (-0&12 & 1&33) \\
\end{tabular}
\end{minipage}

\vspace{0.20em}
{\footnotesize\raggedright
\hspace{10em}$\ast$ indicates a significant association with the taxon (95\% CI).\par
}
\end{figure}
\Cref{ResultRelaData0.51.5510km} summarizes the associations between taxon abundances and land-cover class proportions across the four buffer zones. Each check mark indicates a significant  association between a taxon and a land-cover class within the corresponding buffer zone. Conversely, an unchecked cell indicates that the corresponding land-cover class was not significantly  associated with that taxon within that buffer zone. We found that, among other land-cover classes, broadleaved forest, neutral grassland, heather grassland, bog, and urban land within the 10~km buffer zone were associated with family-level taxon abundances. Within the 5~km buffer zone, associations with broadleaved forest, neutral grassland, heather, improved grassland, urban,  and heather grassland were observed. Overall, broadleaved forest, neutral grassland, and urban land are more consistently associated with taxon abundance across the buffer zones. Further details  of the taxon–land-cover class associations within the 5~km and 10~km buffer zones, along with the results of the DM regression models for the four buffer zones, are provided in Section {\color{blue}S3} of the {\color{blue}Supplementary Material}.

\begin{figure}[H]
\centering
\captionof{table}{Summary of taxon-land-cover class association modelling results across buffer zones (km).  Each check mark indicates an association between a taxon and a land-cover class within the corresponding buffer zone.}
\label{ResultRelaData0.51.5510km}
\begin{tabular}{c|c|cccccc:c:ccccc:c|}
\multicolumn{2}{c}{} &
\multicolumn{13}{c}{10~km buffer zone}\\
\cline{3-15}
\multicolumn{2}{c|}{} &
\multicolumn{12}{c}{5~km buffer zone} &
\multicolumn{1}{c|}{} \\
\cline{3-14}
\multicolumn{2}{c|}{} &
\multicolumn{7}{c}{1.5~km buffer zone} &
\multicolumn{5}{c|}{} &
\multicolumn{1}{c|}{}\\
\cline{3-9}
\multicolumn{2}{c|}{} &
\multicolumn{6}{c}{0.5~km buffer zone} &
\multicolumn{1}{c|}{} &
\multicolumn{5}{c|}{} &
\multicolumn{1}{c|}{}\\
\cline{3-8}

\multicolumn{1}{c}{\shortstack{Buffer zone\\(km)}} &
\multicolumn{1}{c|}{Taxon} &
\multicolumn{1}{c}{BLF} &
\multicolumn{1}{c}{AL} &
\multicolumn{1}{c}{IG} &
\multicolumn{1}{c}{NG} &
\multicolumn{1}{c}{U} &
\multicolumn{1}{c|}{S} &
\multicolumn{1}{c|}{CW} &
\multicolumn{1}{c}{CG} &
\multicolumn{1}{c}{AG} &
\multicolumn{1}{c}{FMS} &
\multicolumn{1}{c}{H} &
\multicolumn{1}{c|}{HG} &
\multicolumn{1}{c|}{B} \\
\hline
0.5 & \multirow{4}{*}{\rotatebox{90}{\emph{Lactobacillaceae}}}
& $\checkmark$ & $\checkmark$ & $\checkmark$ & $\checkmark$ & $\checkmark$ & $\checkmark$ & & & & & & & \\
1.5 &
& $\checkmark$ & $\checkmark$ & & $\checkmark$ & & & & & & & & & \\
5 &
& & $\checkmark$ & & $\checkmark$ & $\checkmark$ & $\checkmark$ & & & & & $\checkmark$ & & \\
10 &
& $\checkmark$ & $\checkmark$ & & $\checkmark$ & $\checkmark$ & & & & & & & $\checkmark$ & $\checkmark$ \\
\hline

0.5 & \multirow{4}{*}{\rotatebox{90}{\emph{Orbaceae}}}
& & & & $\checkmark$ & & & & & & & & & \\
1.5 &
& & & $\checkmark$ & & & & & & & & & & \\
5 &
& $\checkmark$ & & & $\checkmark$ & $\checkmark$ & & & & & & & $\checkmark$ & \\
10 &
& & & & $\checkmark$ & $\checkmark$ & & $\checkmark$ & & $\checkmark$ & $\checkmark$ & $\checkmark$ & $\checkmark$ & $\checkmark$ \\
\hline

0.5 & \multirow{4}{*}{\rotatebox{90}{\emph{Bifidobacteriaceae}}}
& & $\checkmark$ & $\checkmark$ & & $\checkmark$ & $\checkmark$ & & & & & & & \\
1.5 &
& & & & $\checkmark$ & $\checkmark$ & $\checkmark$ & $\checkmark$ & & & & & & \\
5 &
& $\checkmark$ & & $\checkmark$ & $\checkmark$ & $\checkmark$ & & & & $\checkmark$ & & $\checkmark$ & $\checkmark$ & \\
10 &
& $\checkmark$ & & $\checkmark$ & $\checkmark$ & $\checkmark$ & & & & & & $\checkmark$ & $\checkmark$ & $\checkmark$ \\
\hline

0.5 & \multirow{4}{*}{\rotatebox{90}{\emph{Neisseriaceae}}}
& $\checkmark$ & $\checkmark$ & $\checkmark$ & $\checkmark$ & $\checkmark$ & $\checkmark$ & & & & & & & \\
1.5 &
& $\checkmark$ & & $\checkmark$ & $\checkmark$ & & $\checkmark$ & $\checkmark$ & & & & & & \\
5 &
& $\checkmark$ & & & $\checkmark$ & & $\checkmark$ & & & & & $\checkmark$ & $\checkmark$ & \\
10 &
& $\checkmark$ & & & & $\checkmark$ & & & $\checkmark$ & $\checkmark$ & & & & \\
\hline

0.5 & \multirow{4}{*}{\rotatebox{90}{\emph{Bartonellaceae}}}
& $\checkmark$ & $\checkmark$ & $\checkmark$ & & $\checkmark$ & $\checkmark$ & & & & & & & \\
1.5 &
& & & & & & & $\checkmark$ & & & & & & \\
5 &
& $\checkmark$ & & & & & & & & & & & & \\
10 &
& $\checkmark$ & & & $\checkmark$ & & & $\checkmark$ & & & $\checkmark$ & & $\checkmark$ & \\
\hline

0.5 & \multirow{4}{*}{\rotatebox{90}{\emph{Acetobacteraceae}}}
& & $\checkmark$ & & & & $\checkmark$ & & & & & & & \\
1.5 &
& & & & & & & & & & & & & \\
5 &
& $\checkmark$ & & $\checkmark$ & $\checkmark$ & $\checkmark$ & & & & & & & & \\
10 &
& $\checkmark$ & & & $\checkmark$ & $\checkmark$ & & & & & & & & \\\hline
\end{tabular}
\end{figure}

Table \ref{ResultRelaDataHyperParametersTop} presents the estimated spatial variance and spatial dependence parameters in the variance-covariance structure of the spatial random effects for each taxon under the 0.5~km, 1.5~km, 5~km and 10~km buffer zones, along with their corresponding credible intervals.

\begin{figure}[H]
\centering
\captionof{table}{Spatial variance and spatial dependence parameter estimates (95\% credible intervals) from our SDM mixed-effects model for the 0.5~km, 1.5~km, 5~km and 10~km  buffer zones. Columns correspond to bacterial taxa at the family level.}
\label{ResultRelaDataHyperParametersTop}
\centering
\begin{tabular}{c|c|
r@{.}l@{\ }@{\ }r@{.}l@{,\ }r@{.}l@{\quad}
r@{.}l@{\ }@{\ }r@{.}l@{,\ }r@{.}l@{\quad}}
& & \multicolumn{12}{c}{Parameter}\\
\cline{3-14}
Taxon & Buffer Zone (km)
& \multicolumn{6}{c}{$\widehat{\sigma^2}$}
& \multicolumn{6}{c}{$\widehat{\rho}$}\\
\hline

\multirow{4}{*}{\emph{Lactobacillaceae}}
& 0.5
& 0&007 & (0&003 & 0&017)
& 0&639 & (0&198 & 0&937)\\
& 1.5
& 0&007 & (0&003 & 0&018)
& 0&634 & (0&185 & 0&939)\\
& 5
& 0&008 & (0&004 & 0&021)
& 0&752 & (0&305 & 0&968)\\
& 10
& 0&007 & (0&003 & 0&018)
& 0&672 & (0&207 & 0&956)\\
\hline

\multirow{4}{*}{\emph{Orbaceae}}
& 0.5
& 0&007 & (0&003 & 0&016)
& 0&510 & (0&121 & 0&880)\\
& 1.5
& 0&007 & (0&003 & 0&018)
& 0&522 & (0&121 & 0&892)\\
& 5
& 0&007 & (0&003 & 0&019)
& 0&561 & (0&137 & 0&916)\\
& 10
& 0&007 & (0&003 & 0&019)
& 0&593 & (0&150 & 0&932)\\
\hline

\multirow{4}{*}{\emph{Bifidobacteriaceae}}
& 0.5
& 0&012 & (0&005 & 0&052)
& 0&978 & (0&926 & 0&996)\\
& 1.5
& 0&012 & (0&004 & 0&051)
& 0&904 & (0&648 & 0&990)\\
& 5
& 0&011 & (0&004 & 0&043)
& 0&648 & (0&075 & 0&981)\\
& 10
& 0&011 & (0&004 & 0&038)
& 0&622 & (0&083 & 0&976)\\
\hline

\multirow{4}{*}{\emph{Neisseriaceae}}
& 0.5
& 0&010 & (0&004 & 0&031)
& 0&551 & (0&074 & 0&946)\\
& 1.5
& 0&010 & (0&004 & 0&032)
& 0&546 & (0&070 & 0&947)\\
& 5
& 0&010 & (0&004 & 0&034)
& 0&575 & (0&075 & 0&959)\\
& 10
& 0&010 & (0&004 & 0&033)
& 0&580 & (0&078 & 0&961)\\
\hline

\multirow{4}{*}{\emph{Bartonellaceae}}
& 0.5
& 0&016 & (0&005 & 0&099)
& 0&993 & (0&974 & 0&999)\\
& 1.5
& 0&016 & (0&005 & 0&103)
& 0&993 & (0&975 & 0&999)\\
& 5
& 0&016 & (0&005 & 0&098)
& 0&994 & (0&978 & 0&999)\\
& 10
& 0&016 & (0&005 & 0&104)
& 0&988 & (0&953 & 0&999)\\
\hline

\multirow{4}{*}{\emph{Acetobacteraceae}}
& 0.5
& 0&012 & (0&004 & 0&047)
& 0&466 & (0&025 & 0&947)\\
& 1.5
& 0&012 & (0&004 & 0&050)
& 0&478 & (0&024 & 0&955)\\
& 5
& 0&012 & (0&004 & 0&051)
& 0&489 & (0&025 & 0&959)\\
& 10
& 0&012 & (0&004 & 0&050)
& 0&493 & (0&027 & 0&959)\\
\hline
\end{tabular}
\end{figure}
The estimated variances of the taxon-specific random effects were small, ranging from 0.007 (\emph{Lactobacillaceae} and \emph{Orbaceae}) to 0.016 (\emph{Bartonellaceae}) across the six taxa. Furthermore, the estimated variances remained relatively stable across buffer-zones. In contrast, the estimated spatial dependence parameter varied considerably across taxa and buffer zones, ranging from 0.466 (\emph{Acetobacteraceae} at 0.5 km) to 0.994 (\emph{Bartonellaceae} at 5 km). Especially for Bifidobacteriaceae within the 0.5~km  and 1.5~km buffer zones and Bartonellaceae, the estimated spatial dependence parameters  $\hat{\rho}$ are relatively high and their corresponding credible intervals are relatively narrow,  suggesting that the spatial dependence structure among random effects can not be ignored.

\section{Discussion and Conclusion}\label{DiscussConc}
In this paper, we have introduced the SDM mixed-effects model for compositional multivariate count data, which accounts for spatial dependence among observations through spatially dependent random effects. We employed a spatial neighborhood structure to model their dependence, which poses challenges in the model-fitting process. Accordingly, we developed a novel optimization algorithm that falls within the MM framework, where the maximization step is carried out via INLA  \citep{rue2009approximate}.  The simulation study indicated convergence of the SDM mixed-effects model estimation algorithm, with the rate of change in the log-likelihood values eventually falling below a prespecified threshold over successive iterations (see {\color{blue}Fig S1} in the {\color{blue}Supplementary Material}). The pseudocounts estimated using the SDM mixed-effects model also showed strong agreement with the true pseudocount values. Compared to the baseline DM model, the SDM mixed-effects model produced estimates with generally smaller absolute biases and lower mean absolute errors across the eight simulation  scenarios.  Additionally, we consistently observed  narrower empirical confidence intervals and smaller empirical interquartile ranges for the parameter estimates across the 100 replicates, resulting in tighter distributions for parameter estimates.  The sensitivity analysis suggested that these benefits persist across varying sample sizes. Moreover, the SDM mixed-effects model consistently maintained lower bias and mean absolute error, both of which decreased as sample size grew, thereby demonstrating empirical asymptotic consistency.\\

Analysis of the UK honeybee gut microbiome data showed that by accounting for spatial dependence among colonies, the SDM mixed-effects model could identify associations between land-cover classes and honeybee gut microbial families. \cite{donkersley2018bacterial} reported associations between land-cover classes and honeybee gut bacterial community richness, which was assessed based on the number of operational taxonomic units (OTUs) present in each sample. For instance, using principal component analysis within the 0.5~km buffer zone, \cite{donkersley2018bacterial} found that bacterial community richness at the genus level was negatively associated with freshwater, broadleaf woodland and  rough grassland, but positively associated with acid grassland, rough grassland and  broadleaf woodland. Similarly, within the 10~km buffer zone, it was positively associated with improved grassland, urban and Coniferous woodland. Our approach, however, is able to accommodate spatial dependence between colonies and directly link \emph{specific} taxon abundances to individual land-cover classes, thereby enabling a more detailed assessment of the associations between land-cover and honeybee gut bacterial communities. \\

\cite{bridson2022genetic} found marginally significant associations between landscape composition and pooled gut bacterial community composition of honeybee colonies within the 5 km and 10 km buffer zones. No significant associations were detected within the 0.5 km or 1.5 km buffer zones. However, their analysis relied on distance-based association tests using the partial Mantel test, which cannot identify taxon-land cover specific associations. In contrast, our proposed method allows identification of the taxon-covariate specific associations and incorporates spatially structured random effects to account for the unobserved influences shared among nearby locations. We chose to use the neighborhood matrix to model the spatial dependence structure, letting the honeybee's natural activity range determine a realistic colony neighborhood size. However, future work may consider other dependence structures.\\

The SDM mixed-effects model provides a powerful and flexible framework for investigating associations between environmental factors and the honeybee gut microbiome, with potential applications in ecology, epidemiology, and genomics. Our findings highlight the importance of incorporating spatial information into statistical modelling for compositional count data. Future work could extend this framework to accommodate zero inflation \citep{chen2018gmpr}, temporal dynamics \citep{castelli2022seasonal, gaggia2023environment}, and inclusion of host genetic factors \citep{gaggia2023environment, bridson2022genetic}. As the number of covariates increases, this framework could also be extended to incorporate  regularization for variable selection. However, model fitting of a more complex model is challenging.   Regardless, our work lays a foundation for analyzing related research on spatially dependent compositional  count data that exhibit overdispersion in general and contributes to statistical analysis tool for studying of the honeybee gut microbiota.

\begin{acks}[Acknowledgments]
Statistical computations are conducted using the Digital Research Alliance of Canada High Performance Computing centers, centrally managed resources available to faculty, staff, students, and collaborators. We thank them for their support during this research work.
\end{acks}

\begin{funding}
The authors were supported by the Food from Thought research program at the University of Guelph, the Natural Sciences and Engineering Research Council of Canada (NSERC), and the Canadian Statistical Sciences Institute (CANSSI).
\end{funding}

\section*{Statement on AI use}
The authors declare that no AI tools were used in any aspect of this work.

\begin{supplement}
\stitle{Spatial Dirichlet--Multinomial Mixed Model for Compositional Count Data}
\sdescription{This supplementary material provides (a) technical details of the Spatial Dirichlet--Multinomial Mixed Model formulation, (b) details of the statistical methods of the estimation procedure, (c) the estimation flowchart and algorithm, (d) simulation study results, and (e) results from applying the proposed method to a real dataset.  The code used in the analyses will be made publicly available upon acceptance of the manuscript in the GitHub repository: https://github.com/FekaduBayisa/SDM-Mixed-Effects-Model.}
\end{supplement}

\bibliographystyle{apalike}

\bibliography{Ref2026}

@article{hanberry2025potential,
	title={Potential expanded pollinator distributions in  \text{N}orth  \text{A}merica under future climate},
	author={Hanberry, Brice B},
	journal={Ecological Solutions and Evidence},
	volume={6},
	number={2},
	pages={e70025},
	year={2025},
	publisher={Wiley Online Library}
}

@article{kwong2016gut,
	title={Gut microbial communities of social bees},
	author={Kwong, Waldan K and Moran, Nancy A},
	journal={Nature reviews microbiology},
	volume={14},
	number={6},
	pages={374--384},
	year={2016},
	publisher={Nature Publishing Group UK London}
}

@article{koch2012gut,
	title={Gut microbiota instead of host genotype drive the specificity in the interaction of a natural host-parasite system},
	author={Koch, Hauke and Schmid-Hempel, Paul},
	journal={Ecology letters},
	volume={15},
	number={10},
	pages={1095--1103},
	year={2012},
	publisher={Wiley Online Library}
}

@article{kapheim2015caste,
	title={Caste-specific differences in hindgut microbial communities of honey bees ( \text{A}pis mellifera)},
	author={Kapheim, Karen M and Rao, Vikyath D and Yeoman, Carl J and Wilson, Brenda A and White, Bryan A and Goldenfeld, Nigel and Robinson, Gene E},
	journal={PloS one},
	volume={10},
	number={4},
	pages={e0123911},
	year={2015},
	publisher={Public Library of Science San Francisco, CA USA}
}

@article{Martínez-Minaya03072023,
author = {Joaquín Martínez-Minaya and Finn Lindgren and Antonio López-Quílez and Daniel Simpson and David Conesa},
title = {The Integrated Nested Laplace Approximation for Fitting Dirichlet Regression Models},
journal = {Journal of Computational and Graphical Statistics},
volume = {32},
number = {3},
pages = {805--823},
year = {2023},
publisher = {Taylor \& Francis},
doi = {10.1080/10618600.2022.2144330}
}

@article{bridson2022genetic,
	title={Genetic diversity of honeybee colonies predicts gut bacterial diversity of individual colony members},
	author={Bridson, Calum and Vellaniparambil, Latha and Antwis, Rachel E and M{\"u}ller, Werner and Gilman, R Tucker and Rowntree, Jennifer K},
	journal={Environmental microbiology},
	volume={24},
	number={12},
	pages={5643--5653},
	year={2022},
	publisher={Wiley Online Library}
}

@article{hehemann2012bacteria,
	title={Bacteria of the human gut microbiome catabolize red seaweed glycans with carbohydrate-active enzyme updates from extrinsic microbes},
	author={Hehemann, Jan-Hendrik and Kelly, Amelia G and Pudlo, Nicholas A and Martens, Eric C and Boraston, Alisdair B},
	journal={Proceedings of the National Academy of Sciences},
	volume={109},
	number={48},
	pages={19786--19791},
	year={2012},
	publisher={National Acad Sciences}
}

@article{zilber2008role,
	title={Role of microorganisms in the evolution of animals and plants: the hologenome theory of evolution},
	author={Zilber-Rosenberg, Ilana and Rosenberg, Eugene},
	journal={FEMS microbiology reviews},
	volume={32},
	number={5},
	pages={723--735},
	year={2008},
	publisher={Blackwell Publishing Ltd Oxford, UK}
}

@article{engel2016bee,
	title={The bee microbiome: impact on bee health and model for evolution and ecology of host-microbe interactions},
	author={Engel, Philipp and Kwong, Waldan K and McFrederick, Quinn and Anderson, Kirk E and Barribeau, Seth Michael and Chandler, James Angus and Cornman, R Scott and Dainat, Jacques and De Miranda, Joachim R and Doublet, Vincent and others},
	journal={MBio},
	volume={7},
	number={2},
	pages={10--1128},
	year={2016},
	publisher={Am Soc Microbiol}
}

@article{kleijn2006interacting,
	title={Interacting effects of landscape context and habitat quality on flower visiting insects in agricultural landscapes},
	author={Kleijn, David and Van Langevelde, Frank},
	journal={Basic and Applied Ecology},
	volume={7},
	number={3},
	pages={201--214},
	year={2006},
	publisher={Elsevier}
}

@article{botias2017quantifying,
	title={Quantifying exposure of wild bumblebees to mixtures of agrochemicals in agricultural and urban landscapes},
	author={Bot{\'\i}as, Cristina and David, Arthur and Hill, Elizabeth M and Goulson, Dave},
	journal={Environmental pollution},
	volume={222},
	pages={73--82},
	year={2017},
	publisher={Elsevier}
}

@article{potts2010global,
	title={Global pollinator declines: trends, impacts and drivers},
	author={Potts, Simon G and Biesmeijer, Jacobus C and Kremen, Claire and Neumann, Peter and Schweiger, Oliver and Kunin, William E},
	journal={Trends in ecology \& evolution},
	volume={25},
	number={6},
	pages={345--353},
	year={2010},
	publisher={Elsevier}
}

@article{donkersley2018bacterial,
	title={Bacterial communities associated with honeybee food stores are correlated with land use},
	author={Donkersley, Philip and Rhodes, Glenn and Pickup, Roger W and Jones, Kevin C and Wilson, Kenneth},
	journal={Ecology and Evolution},
	volume={8},
	number={10},
	pages={4743--4756},
	year={2018},
	publisher={Wiley Online Library}
}

@article{diggle1998model,
	title={Model-based geostatistics},
	author={Diggle, Peter J and Tawn, Jonathan A and Moyeed, Rana A},
	journal={Journal of the Royal Statistical Society Series C: Applied Statistics},
	volume={47},
	number={3},
	pages={299--350},
	year={1998},
	publisher={Oxford University Press}
}

@article{breslow1993approximate,
	title={Approximate inference in generalized linear mixed models},
	author={Breslow, Norman E and Clayton, David G},
	journal={Journal of the American statistical Association},
	volume={88},
	number={421},
	pages={9--25},
	year={1993},
	publisher={Taylor \& Francis}
}

@article{christensen2002bayesian,
	title={Bayesian prediction of spatial count data using generalized linear mixed models},
	author={Christensen, Ole F and Waagepetersen, Rasmus},
	journal={Biometrics},
	volume={58},
	number={2},
	pages={280--286},
	year={2002},
	publisher={Wiley Online Library}
}

@article{zhang2002estimation,
	title={On estimation and prediction for spatial generalized linear mixed models},
	author={Zhang, Hao},
	journal={Biometrics},
	volume={58},
	number={1},
	pages={129--136},
	year={2002},
	publisher={Wiley Online Library}
}

@article{baghishani2011data,
	title={A data cloning algorithm for computing maximum likelihood estimates in spatial generalized linear mixed models},
	author={Baghishani, Hossein and Mohammadzadeh, Mohsen},
	journal={Computational statistics \& data analysis},
	volume={55},
	number={4},
	pages={1748--1759},
	year={2011},
	publisher={Elsevier}
}

@article{torabi2015likelihood,
	title={Likelihood inference for spatial generalized linear mixed models},
	author={Torabi, Mahmoud},
	journal={Communications in Statistics-Simulation and Computation},
	volume={44},
	number={7},
	pages={1692--1701},
	year={2015},
	publisher={Taylor \& Francis}
}

@article{rue2009approximate,
	title={Approximate  \text{B}ayesian inference for latent  \text{G}aussian models by using integrated nested  \text{L}aplace approximations},
	author={Rue, H{\aa}vard and Martino, Sara and Chopin, Nicolas},
	journal={Journal of the Royal Statistical Society Series B: Statistical Methodology},
	volume={71},
	number={2},
	pages={319--392},
	year={2009},
	publisher={Oxford University Press}
}

@article{lange2000optimization,
	title={Optimization transfer using surrogate objective functions},
	author={Lange, Kenneth and Hunter, David R and Yang, Ilsoon},
	journal={Journal of computational and graphical statistics},
	volume={9},
	number={1},
	pages={1--20},
	year={2000},
	publisher={Taylor \& Francis}
}

@article{zhou2010mm,
	title={ \text{MM} algorithms for some discrete multivariate distributions},
	author={Zhou, Hua and Lange, Kenneth},
	journal={Journal of Computational and Graphical Statistics},
	volume={19},
	number={3},
	pages={645--665},
	year={2010},
	publisher={Taylor \& Francis}
}

@article{ugarte2014fitting,
	title={On fitting spatio-temporal disease mapping models using approximate  \text{B}ayesian inference},
	author={Ugarte, Mar{\'\i}a Dolores and Adin, Aritz and Goicoa, Tomas and Militino, Ana Fernandez},
	journal={Statistical methods in medical research},
	volume={23},
	number={6},
	pages={507--530},
	year={2014},
	publisher={SAGE Publications Sage UK: London, England}
}

@book{cressie2015statistics,
	title={Statistics for spatio-temporal data},
	author={Cressie, Noel and Wikle, Christopher K},
	year={2015},
	publisher={John Wiley \& Sons}
}

@book{de1981asymptotic,
	title={Asymptotic methods in analysis},
	author={De Bruijn, Nicolaas Govert},
	volume={4},
	year={1981},
	publisher={Courier Corporation}
}

@book{winston1987biology,
	title={The biology of the honey bee},
	author={Winston, Mark L},
	year={1987},
	publisher={harvard university press}
}

@article{steffan2003honeybee,
	title={Honeybee foraging in differentially structured landscapes},
	author={Steffan-Dewenter, Ingolf and Kuhn, Arno},
	journal={Proceedings of the Royal Society of London. Series B: Biological Sciences},
	volume={270},
	number={1515},
	pages={569--575},
	year={2003},
	publisher={The Royal Society}
}

@article{visscher1982foraging,
	title={Foraging strategy of honeybee colonies in a temperate deciduous forest},
	author={Visscher, P Kirk and Seeley, Thomas D},
	journal={Ecology},
	volume={63},
	number={6},
	pages={1790--1801},
	year={1982},
	publisher={Wiley Online Library}
}

@article{waddington1994comparisons,
	title={Comparisons of forager distributions from matched honey bee colonies in suburban environments},
	author={Waddington, Keith D and Herbert, Thomas J and Visscher, P Kirk and Richter, Monica Raveret},
	journal={Behavioral Ecology and Sociobiology},
	volume={35},
	pages={423--429},
	year={1994},
	publisher={Springer}
}

@article{jung2016lecos,
	title={ \text{LecoS}— \text{A} python plugin for automated landscape ecology analysis},
	author={Jung, Martin},
	journal={Ecological informatics},
	volume={31},
	pages={18--21},
	year={2016},
	publisher={Elsevier}
}

@article{zhang2017regression,
	title={Regression models for multivariate count data},
	author={Zhang, Yiwen and Zhou, Hua and Zhou, Jin and Sun, Wei},
	journal={Journal of Computational and Graphical Statistics},
	volume={26},
	number={1},
	pages={1--13},
	year={2017},
	publisher={Taylor \& Francis}
}

@article{kim2018mglm,
	title={ \text{MGLM}: an  \text{R} package for multivariate categorical data analysis},
	author={Kim, Juhyun and Zhang, Yiwen and Day, Joshua and Zhou, Hua},
	journal={The R journal},
	volume={10},
	number={1},
	pages={73},
	year={2018}
}

@article{couvillon2014dancing,
	title={Dancing bees communicate a foraging preference for rural lands in high-level agri-environment schemes},
	author={Couvillon, Margaret J and Sch{\"u}rch, Roger and Ratnieks, Francis LW},
	journal={Current Biology},
	volume={24},
	number={11},
	pages={1212--1215},
	year={2014},
	publisher={Elsevier}
}

@article{engel2012functional,
	title={Functional diversity within the simple gut microbiota of the honey bee},
	author={Engel, Philipp and Martinson, Vincent G and Moran, Nancy A},
	journal={Proceedings of the National Academy of Sciences},
	volume={109},
	number={27},
	pages={11002--11007},
	year={2012},
	publisher={National Acad Sciences}
}

@article{lee2015saccharide,
 title={Saccharide breakdown and fermentation by the honey bee gut microbiome},
 author={Lee, Fredrick J and Rusch, Douglas B and Stewart, Frank J and Mattila, Heather R and Newton, Irene LG},
 journal={Environmental microbiology},
 volume={17},
 number={3},
 pages={796--815},
 year={2015},
 publisher={Wiley Online Library}
}

@article{martins2013bayesian,
	title={Bayesian computing with  \text{INLA}: new features},
	author={Martins, Thiago G and Simpson, Daniel and Lindgren, Finn and Rue, H{\aa}vard},
	journal={Computational Statistics \& Data Analysis},
	volume={67},
	pages={68--83},
	year={2013},
	publisher={Elsevier}
}

@article{zheng2018honey,
	title={Honey bees as models for gut microbiota research},
	author={Zheng, Hao and Steele, Margaret I and Leonard, Sean P and Motta, Erick VS and Moran, Nancy A},
	journal={Lab animal},
	volume={47},
	number={11},
	pages={317--325},
	year={2018},
	publisher={Nature Publishing Group US New York}
}

@article{hai2026honeybee,
	title={The honeybee gut microbiome: a novel multidimensional model of antimicrobial resistance transmission and immune homeostasis from environmental interactions to health regulation},
	author={Hai, Qianmin and Li, Dufu and Huang, Tingyue and Dang, Xiaoqun and Xu, Jinshan and Ma, Zhengang and Zhou, Zeyang},
	journal={FEMS Microbiology Reviews},
	pages={fuag001},
	year={2026},
	publisher={Oxford University Press}
}

@article{gaggia2023environment,
	title={Environment or genetic isolation? An atypical intestinal microbiota in the Maltese honey bee Apis mellifera spp. ruttneri},
	author={Gagg{\`\i}a, Francesca and Jakobsen, Rasmus Riemer and Alberoni, Daniele and Baffoni, Loredana and Cutajar, Simone and Mifsud, David and Nielsen, Dennis Sandris and Di Gioia, Diana},
	journal={Frontiers in microbiology},
	volume={14},
	pages={1127717},
	year={2023},
	publisher={Frontiers Media SA}
}

@article{chen2018gmpr,
	title={GMPR: A robust normalization method for zero-inflated count data with application to microbiome sequencing data},
	author={Chen, Li and Reeve, James and Zhang, Lujun and Huang, Shengbing and Wang, Xuefeng and Chen, Jun},
	journal={PeerJ},
	volume={6},
	pages={e4600},
	year={2018},
	publisher={PeerJ Inc.}
}

@article{castelli2022seasonal,
	title={Seasonal dynamics of the honey bee gut microbiota in colonies under subtropical climate: Seasonal dynamics of honey bee gut microbiota},
	author={Castelli, Loreley and Branchiccela, Bel{\'e}n and Romero, H{\'e}ctor and Zunino, Pablo and Ant{\'u}nez, Karina},
	journal={Microbial Ecology},
	volume={83},
	number={2},
	pages={492--500},
	year={2022},
	publisher={Springer}
}

@article{rowland2017land,
	title={Land cover map 2015 (vector, GB)},
	author={Rowland, CS and Morton, RD and Carrasco, L and McShane, Gareth and O’neil, AW and Wood, CM},
	journal={NERC Environmental Information Data Centre},
	volume={10},
	year={2017}
}

@article{almeida2023geographical,
	title={Geographical and seasonal analysis of the honeybee microbiome},
	author={Almeida, Eduardo L and Ribiere, Celine and Frei, Werner and Kenny, Denis and Coffey, Mary F and O’Toole, Paul W},
	journal={Microbial Ecology},
	volume={85},
	number={2},
	pages={765--778},
	year={2023},
	publisher={Springer}
}

@article{lazarova2023composition,
	title={Composition and diversity of bacterial communities associated with honey bee foragers from two contrasting environments},
	author={Lazarova, Stela and Lozanova, Lyudmila and Neov, Boyko and Shumkova, Rositsa and Balkanska, Ralitsa and Palova, Nadezhda and Salkova, Delka and Radoslavov, Georgi and Hristov, Peter},
	journal={Bulletin of Entomological Research},
	volume={113},
	number={5},
	pages={693--702},
	year={2023},
	publisher={Cambridge University Press}
}

@article{bleau2020dynamics,
	title={Dynamics of the honeybee (Apis mellifera) gut microbiota throughout the overwintering period in Canada},
	author={Bleau, Naomie and Bouslama, Sidki and Giovenazzo, Pierre and Derome, Nicolas},
	journal={Microorganisms},
	volume={8},
	number={8},
	pages={1146},
	year={2020},
	publisher={MDPI}
}

@article{tilocca2024bee,
	title={The bee gut microbiota: Bridging infective agents potential in the one health context},
	author={Tilocca, Bruno and Greco, Viviana and Piras, Cristian and Ceniti, Carlotta and Paonessa, Mariachiara and Musella, Vincenzo and Bava, Roberto and Palma, Ernesto and Morittu, Valeria Maria and Spina, Anna Antonella and others},
	journal={International Journal of Molecular Sciences},
	volume={25},
	number={7},
	pages={3739},
	year={2024},
	publisher={MDPI}
}

@article{mosimann1962compound,
  title={On the compound multinomial distribution, the multivariate $\beta$-distribution, and correlations among proportions},
  author={Mosimann, James E},
  journal={Biometrika},
  volume={49},
  number={1/2},
  pages={65--82},
  year={1962},
  publisher={JSTOR}
}

@article{heaton2019case,
  title={A case study competition among methods for analyzing large spatial data},
  author={Heaton, Matthew J and Datta, Abhirup and Finley, Andrew O and Furrer, Reinhard and Guinness, Joseph and Guhaniyogi, Rajarshi and Gerber, Florian and Gramacy, Robert B and Hammerling, Dorit and Katzfuss, Matthias and others},
  journal={Journal of agricultural, biological and environmental Statistics},
  volume={24},
  number={3},
  pages={398--425},
  year={2019},
  publisher={Springer}
}

@article{hazra2025exploring,
  title={Exploring the Efficacy of Statistical and Deep Learning Methods for Large Spatial Datasets: A Case Study: A. Hazra et al.},
  author={Hazra, Arnab and Nag, Pratik and Yadav, Rishikesh and Sun, Ying},
  journal={Journal of Agricultural, Biological and Environmental Statistics},
  volume={30},
  number={1},
  pages={231--254},
  year={2025},
  publisher={Springer}
}

@article{lindgren2011explicit,
  title={An explicit link between Gaussian fields and Gaussian Markov random fields: the stochastic partial differential equation approach},
  author={Lindgren, Finn and Rue, H{\aa}vard and Lindstr{\"o}m, Johan},
  journal={Journal of the royal statistical society: Series b (statistical methodology)},
  volume={73},
  number={4},
  pages={423--498},
  year={2011},
  publisher={Wiley Online Library}
}

@article{liu2020gaussian,
  title={When Gaussian process meets big data: A review of scalable GPs},
  author={Liu, Haitao and Ong, Yew-Soon and Shen, Xiaobo and Cai, Jianfei},
  journal={IEEE transactions on neural networks and learning systems},
  volume={31},
  number={11},
  pages={4405--4423},
  year={2020},
  publisher={IEEE}
}

@book{wood2017generalized,
  title={Generalized additive models: an introduction with R},
  author={Wood, Simon N},
  year={2017},
  publisher={chapman and hall/CRC}
}

@article{cressie2022basis,
  title={Basis-function models in spatial statistics},
  author={Cressie, Noel and Sainsbury-Dale, Matthew and Zammit-Mangion, Andrew},
  journal={Annual Review of Statistics and Its Application},
  volume={9},
  pages={373--400},
  year={2022},
  publisher={Annual Reviews}
}

@article{bakka2018spatial,
  title={Spatial modeling with R-INLA: A review},
  author={Bakka, Haakon and Rue, H{\aa}vard and Fuglstad, Geir-Arne and Riebler, Andrea and Bolin, David and Illian, Janine and Krainski, Elias and Simpson, Daniel and Lindgren, Finn},
  journal={Wiley Interdisciplinary Reviews: Computational Statistics},
  volume={10},
  number={6},
  pages={e1443},
  year={2018},
  publisher={Wiley Online Library}
}

@article{pinheiro1995approximations,
  title={Approximations to the log-likelihood function in the nonlinear mixed-effects model},
  author={Pinheiro, Jos{\'e} C and Bates, Douglas M},
  journal={Journal of computational and Graphical Statistics},
  volume={4},
  number={1},
  pages={12--35},
  year={1995},
  publisher={Taylor \& Francis}
}

@article{lesaffre2001effect,
  title={On the effect of the number of quadrature points in a logistic random effects model: an example},
  author={Lesaffre, Emmanuel and Spiessens, Bart},
  journal={Journal of the Royal Statistical Society: Series C (Applied Statistics)},
  volume={50},
  number={3},
  pages={325--335},
  year={2001},
  publisher={Wiley Online Library}
}

@article{mcculloch1997maximum,
  title={Maximum likelihood algorithms for generalized linear mixed models},
  author={McCulloch, Charles E},
  journal={Journal of the American statistical Association},
  volume={92},
  number={437},
  pages={162--170},
  year={1997},
  publisher={Taylor \& Francis}
}

@article{booth1999maximizing,
  title={Maximizing generalized linear mixed model likelihoods with an automated Monte Carlo EM algorithm},
  author={Booth, James G and Hobert, James P},
  journal={Journal of the Royal Statistical Society Series B: Statistical Methodology},
  volume={61},
  number={1},
  pages={265--285},
  year={1999},
  publisher={Oxford University Press}
}

@article{geyer1992constrained,
  title={Constrained Monte Carlo maximum likelihood for dependent data},
  author={Geyer, Charles J and Thompson, Elizabeth A},
  journal={Journal of the Royal Statistical Society: Series B (Methodological)},
  volume={54},
  number={3},
  pages={657--683},
  year={1992},
  publisher={Wiley Online Library}
}

@article{christensen2004monte,
  title={Monte Carlo maximum likelihood in model-based geostatistics},
  author={Christensen, Ole F},
  journal={Journal of computational and graphical statistics},
  volume={13},
  number={3},
  pages={702--718},
  year={2004},
  publisher={Taylor \& Francis}
}

@article{subedi2020cluster,
  title={Cluster analysis of microbiome data by using mixtures of Dirichlet--multinomial regression models},
  author={Subedi, Sanjeena and Neish, Drew and Bak, Stephen and Feng, Zeny},
  journal={Journal of the Royal Statistical Society Series C: Applied Statistics},
  volume={69},
  number={5},
  pages={1163--1187},
  year={2020},
  publisher={Oxford University Press}
}

@article{seeley1986social,
  title={Social foraging by honeybees: how colonies allocate foragers among patches of flowers},
  author={Seeley, Thomas D},
  journal={Behavioral Ecology and Sociobiology},
  volume={19},
  number={5},
  pages={343--354},
  year={1986},
  publisher={Springer}
}

@article{breda2022deeper,
	title={A deeper understanding of system interactions can explain contradictory field results on pesticide impact on honey bees},
	author={Breda, Dimitri and Frizzera, Davide and Giordano, Giulia and Seffin, Elisa and Zanni, Virginia and Annoscia, Desiderato and Topping, Christopher J and Blanchini, Franco and Nazzi, Francesco},
	journal={Nature Communications},
	volume={13},
	number={1},
	pages={5720},
	year={2022},
	publisher={Nature Publishing Group UK, London}
}

@article{osterman2021global,
	title={Global trends in the number and diversity of managed pollinator species},
	author={Osterman, Julia and Aizen, Marcelo A and Biesmeijer, Jacobus C and Bosch, Jordi and Howlett, Brad G and Inouye, David W and Jung, Chuleui and Martins, Dino J and Medel, Rodrigo and Pauw, Anton and others},
	journal={Agriculture, Ecosystems \& Environment},
	volume={322},
	pages={107653},
	year={2021},
	publisher={Elsevier}
}

@book{blangiardo2015spatial,
	title={Spatial and spatio-temporal Bayesian models with R-INLA},
	author={Blangiardo, Marta and Cameletti, Michela},
	year={2015},
	publisher={John Wiley \& Sons}
}

\clearpage 

\section*{Supplementary Material}
This supplementary material presents the statistical methods used in this work, along with additional results not included in the main document.

\def\MM{\mathbf M}
\def\CC{\mathbf C}
\def\Var{\mathbf Var}

\def\I{\mathbf I}
\def\u{\mathbf u}
\def\U{\mathbf U}
\def\0{\mathbf 0}
\def\s{\mathbf s}
\def\H{\mathbf H}
\def\L{\mathbf L}
\def\diag{diag}
\def\R{\mathbb R}
\def\y{\mathbf y}
\def\Y{\mathbf Y}
\def\x{\mathbf x}
\def\E{\mathbb E}

\def\S{\mathbf S}

\renewcommand{\arraystretch}{1.75}

\setcounter{figure}{0}
\renewcommand{\thefigure}{S\arabic{figure}}

\setcounter{table}{0}
\renewcommand{\thetable}{S\arabic{table}}

\setcounter{equation}{0}
\renewcommand{\theequation}{S\arabic{equation}}

\setcounter{section}{0}
\renewcommand{\thesection}{S\arabic{section}}

\section{INLA for the maximization step in the MM algorithm }\label{IntegratedNestedLaplaceApproximation}
In the maximization step, we estimate the parameters by maximizing the surrogate function. We will use approximate Bayesian inference with Integrated Nested Laplace Approximation (INLA) method \citep{rue2009approximate}. \\

The optimization strategy involves performing Bayesian inference based on the marginal posterior distributions for each element of $\boldsymbol\theta_{j}$  and $\mathbf{U}_{j}(\s.)$. Therefore, we need to compute the marginal distributions of $\boldsymbol\theta_{j}$  and $\mathbf{U}_{j}(\s.)$ from the posterior distribution, which can be expressed as follows.

\begin{align}
P\left(\theta_{b} \mid \y_{*j}\left(\s.\right) \right)  &= \int P\left(\boldsymbol\theta_{j} \mid\y_{*j}\left(\s.\right)\right) d\boldsymbol\theta_{-b}\label{JDLVPar}\\
P\left( u_{j}(\s_{i})\mid \mathbf{y}_{*j}\left(\s.\right) \right) &= \int P\left(u_{j}\left(\s_{i}\right) \mid \mathbf{y}_{*j}\left(\s.\right),\, \boldsymbol\theta_{j}\right) P\left(\boldsymbol\theta_{j} \mid \mathbf{y}_{*j}\left(\s.\right) \right)d\boldsymbol\theta_{j}, \label{JDLV}
\end{align}
respectively, where $\boldsymbol\theta_{-b}$ denotes the subvector of $\boldsymbol\theta_{j}$ obtained by excluding the $b$th parameter, $\theta_{b}$.  Equations \eqref{JDLVPar} and \eqref{JDLV} are equivalent to Equations ({\color{blue}13}) and ({\color{blue}14}) in the main paper. \\

The INLA method exploits the assumptions of the model  and the Laplace approximation \citep[Chap. 4]{de1981asymptotic} to compute a numerical approximation of the desired posterior distributions. It relies on two core steps:  1).  approximating the joint posterior distribution of the hyperparameters, $\tilde{P}\left(\boldsymbol\theta_{j}\mid \mathbf{y}_{*j}(\s.)\right)$; and 2).  approximating the conditional posterior distribution of each random effect, $\tilde{P}\left(u_{j}\left(\mathbf{s}_{i}\right) \mid \mathbf{y}_{*j}\left(\s.\right),\,  \boldsymbol\theta_{j}\right)$. Then, the integrals in Equations \eqref{JDLVPar} and \eqref{JDLV} can be approximated by numerical integration.   \\

First, we demonstrate how to obtain the approximation $\tilde{P}\left(\boldsymbol\theta_{j}\mid \mathbf{y}_{*j}(\s.)\right)$ of $P\left(\boldsymbol\theta_{j}\mid \mathbf{y}_{*j}(\s.)\right)$ inside the integrals in Equations  \eqref{JDLVPar} and \eqref{JDLV} as follows.
\small\begin{align}\label{AJDH}
P\left(\boldsymbol\theta_{j} \mid \mathbf{y}_{*j}(\s.)\right) &= \; \displaystyle P\left(\u_{j}(\s.), \,\boldsymbol\theta_{j}\mid \mathbf{y}_{*j}(\s.)\right) \frac{1}{P\left(\u_{j}(\s.) \mid \mathbf{y}_{*j}(\s.), \, \boldsymbol\theta_{j}\right)}\notag\\
&= \;\displaystyle \frac{P\left(\mathbf{y}_{*j}(\s.)\mid  \u_{j}(\s.), \,\boldsymbol\theta_{j}\right)P\left(\u_{j}(\s.),\, \boldsymbol\theta_{j}\right)}{P\left(\mathbf{y}_{*j}(\s.)\right)}\frac{1}{P\left(\u_{j}(\s.) \mid \mathbf{y}_{*j}(\s.), \,\boldsymbol\theta_{j}\right)}\notag\\
&= \;\displaystyle \frac{P\left(\mathbf{y}_{*j}(\s.)\mid  \u_{j}(\s.), \boldsymbol\theta_{j}\right)P\left(\u_{j}(\s.)\mid \boldsymbol\theta_{j}\right)  P\left( \boldsymbol\theta_{j};  \boldsymbol\vartheta\right)}{P\left(\mathbf{y}_{*j}(\s.)\right)}\frac{1}{P\left(\u_{j}(\s.) \mid \mathbf{y}_{*j}(\s.),\, \boldsymbol\theta_{j}\right)}\notag\\
&\propto\displaystyle \frac{P\left(\mathbf{y}_{*j}(\s.)\mid \u_{j}(\s.), \, \boldsymbol\theta_{j}\right)P\left(\u_{j}(\s.)\mid \boldsymbol\theta_{j}\right)  P\left( \boldsymbol\theta_{j};  \boldsymbol\vartheta\right)}{P\left(\u_{j}(\s.) \mid\mathbf{y}_{*j}(\s.), \, \boldsymbol\theta_{j}\right)}\notag\\
&\hspace{0.2in} \approx\displaystyle \frac{P\left(\mathbf{y}_{*j}(\s.)\mid \u_{j}(\s.),\,  \boldsymbol\theta_{j}\right)P\left(\u_{j}(\s.)\mid \boldsymbol\theta_{j}\right)  P\left( \boldsymbol\theta_{j};  \boldsymbol\vartheta\right)}{P\left(\u_{j}(\s.) \mid \mathbf{y}_{*j}(\s.),\, \boldsymbol\theta_{j}\right)}\Bigg|_{\u_{j}(\s.)  \hat{\u}_{j}(\s.)}  \hspace{-0.5in}  \equiv \; \tilde{P}\left(\boldsymbol\theta_{j} \mid \mathbf{y}_{*j}(\s.)\right), 
\end{align} 
where $\hat{\u}_{j}(\s.)$ is the mode of $P(\u_{j}(\s.) \mid \mathbf{y}_{*j}(\s.), \, \boldsymbol\theta_{j})$, and  $ \boldsymbol\vartheta$ is the vector of hyperparameters.  To obtain an approximation of $P\left(\boldsymbol\theta_{j} \mid \mathbf{y}_{*j}(\s.)\right)$, we need to approximate the probability density $P\left(\u_{j}(\s.) \mid \mathbf{y}_{*j}(\s.), \boldsymbol\theta_{j}\right)$ in the denominator of Equation \eqref{AJDH}.  The Laplace approximation $\tilde{P}\left(\hat{\u}_{j}(\s.) \mid \mathbf{y}_{*j}(\s.), \boldsymbol\theta_{j}\right)$ to $P\left(\u_{j}(\s.) \mid \mathbf{y}_{*j}(\s.), \boldsymbol\theta_{j}\right)$ is a Gaussian distribution, which can be obtained as follows:
\begin{align}\label{LIS}
P\left(\u_{j}(\s.) \mid \mathbf{y}_{*j}(\s.), \, \boldsymbol\theta_{j}\right) 
&= \frac{1}{P\left(\mathbf{y}_{*j}(\s.)\mid\boldsymbol\theta_{j}\right)}\exp\left\lbrace \ln\left(P(\mathbf{y}_{*j}(\s.)\mid\u_{j}(\s.),\,\boldsymbol\theta_{j})P(\u_{j}(\s.)\mid\boldsymbol\theta_{j})\right) \right\rbrace\notag\\   
& =\frac{1}{P\left(\mathbf{y}_{*j}(\s.)\mid\boldsymbol\theta_{j}\right)}\exp\left\lbrace \ln P\left(\u_{j}(\s.),\,  \mathbf{y}_{*j}(\s.)\mid\boldsymbol\theta_{j}\right)  \right\rbrace.
\end{align}
Let $\nabla_{\u_{j}(\s.)}\ln P\left(\u_{j}(\s.),\, \mathbf{y}_{*j}(\s.)\mid\boldsymbol\theta_{j}\right)$ and $\nabla_{\u_{j}(\s.)}^{2}\ln P\left(\u_{j}(\s.),\, \mathbf{y}_{*j}(\s.)\mid \boldsymbol\theta_{j}\right)$ denote the first  and the second gradients of $\ln P\left(\u_{j}(\s.),\, \mathbf{y}_{*j}(\s.)\mid\boldsymbol\theta_{j}\right)$ with respect to  $\u_{j}(\s.)$. Let $\hat{\u}_{j}(\s.)$ represent the mode (or maximizer) of $\ln P\left(\u_{j}(\s.),\, \mathbf{y}_{*j}(\s.)\mid \boldsymbol\theta_{j}\right)$ such that 
\begin{align*}
\nabla_{\u_{j}(\s.)}\ln P\left(\hat{\u}_{j}(\s.),\, \mathbf{y}_{*j}(\s.)\mid \boldsymbol\theta_{j}\right) = \0.  
\end{align*} 
Using the second-order Taylor expansion of $\ln P\left(\u_{j}(\s.), \mathbf{y}_{*j}(\s.)\mid\boldsymbol\theta_{j}\right)$ around $\hat{\u}_{j}(\s.)$, we obtain:

\small\begin{align}\label{TYLOR}
\begin{split}
\exp\Biggl\{ \ln &P\bigl(\u_{j}(\s.), \, \mathbf{y}_{*j}(\s.)\mid \boldsymbol\theta_{j}\bigr)\Biggr\} \\
\approx &  \exp \Biggl\{\ln P\left(\hat{\u}_{j}(\s.),\, \mathbf{y}_{*j}(\s.)\mid\boldsymbol\theta_{j}\right)+ \left(\u_{j}(\s.)-\hat{\u}_{j}(\s.)\right)^{T}\nabla_{\u_{j}(\s.)}\ln P\left(\hat{\u}_{j}(\s.),\, \mathbf{y}_{*j}(\s.)\mid\boldsymbol\theta_{j}\right) + \\& \hspace{0.35in}\frac{1}{2} \left(\u_{j}(\s.)-\hat{\u}_{j}(\s.)\right)^{T}\nabla_{\u_{j}(\s.)}^{2}\ln P\left(\hat{\u}_{j}(\s.),\, \mathbf{y}_{*j}(\s.)\mid \boldsymbol\theta_{j}\right)\left(\u_{j}(\s.)-\hat{\u}_{j}(\s.)\right)\Biggr\}\\
\approx &  \exp\Biggl\{\ln P\left(\hat{\u}_{j}(\s.),\, \mathbf{y}_{*j}(\s.)\mid \boldsymbol\theta_{j}\right) +\\ &\hspace{0.35in}\frac{1}{2} \left(\u_{j}(\s.)-\hat{\u}_{j}(\s.)\right)^{T}\nabla_{\u_{j}(\s.)}^{2}\ln P\left(\hat{\u}_{j}(\s.),\, \mathbf{y}_{*j}(\s.)\mid \boldsymbol\theta_{j}\right)\left(\u_{j}(\s.)-\hat{\u}_{j}(\s.)\right)\Biggr\}.
\end{split}
\end{align}
Next, by integrating out $\u_{j}(\s.)$  from Equation~\eqref{TYLOR},  we obtain the marginal distribution
$P\left(\mathbf{y}_{*j}(\s.)\mid\boldsymbol\theta_{j}\right)$. Specifically,
\small \begin{align}\label{GDFK}
P\bigl(\mathbf{y}_{*j}(\s.)\mid &\boldsymbol\theta_{j}\bigr) \notag\\
= &\int\exp\left\lbrace \ln P\left(\u_{j}(\s.), \,\mathbf{y}_{*j}(\s.)\mid  \boldsymbol\theta_{j}\right)\right\rbrace d\u_{j}(\s.)\notag\\
\approx& \int\exp\Biggl\{ \frac{1}{2} \left(\u_{j}(\s.)-\hat{\u}_{j}(\s.)\right)^{T}\nabla_{\u_{j}(\s.)}^{2}\ln P\left(\hat{\u}_{j}(\s.),\, \mathbf{y}_{*j}(\s.)\mid \boldsymbol\theta_{j}\right)\left(\u_{j}(\s.)-\hat{\u}_{j}(\s.)\right) +\notag \\&\hspace{0.5in}\ln P\left(\hat{\u}_{j}(\s.),\, \mathbf{y}_{*j}(\s.)\mid \boldsymbol\theta_{j}\right)
\Biggr\}d\u_{j}(\s.) \notag\\
\approx& \left\lbrace \det\left(-2\pi\left[\nabla_{\u_{j}(\s.)}^{2}\ln P\left(\hat{\u}_{j}(\s.),\, \mathbf{y}_{*j}(\s.)\mid  \boldsymbol\theta_{j}\right)\right] 
^{-1}\right)\right\rbrace^{1/2}\hspace{-0.12in} \exp\left\lbrace \ln P\left(\hat{\u}_{j}(\s.), \, \mathbf{y}_{*j}(\s.)\mid  \boldsymbol\theta_{j}\right)\right\rbrace.
\end{align}
Putting Equations \eqref{TYLOR} and \eqref{GDFK} into Equation \eqref{LIS}, we obtain:
\small\begin{align}\label{LISDFG}
P\bigl(\u_{j}(\s.) &\mid \mathbf{y}_{*j}(\s.),\, \boldsymbol\theta_{j}\bigr)\notag \\&\approx  \displaystyle\frac{\exp\left\lbrace \frac{1}{2} \left(\u_{j}(\s.)-\hat{\u}_{j}(\s.)\right)^{T}\nabla_{\u_{j}(\s.)}^{2}\ln P\left(\hat{\u}_{j}(\s.),\, \mathbf{y}_{*j}(\s.)\mid \boldsymbol\theta_{j}\right)\left(\u_{j}(\s.)-\hat{\u}_{j}(\s.)\right)\right\rbrace}{\left\lbrace \det\left(-2\pi\left[\nabla_{\u_{j}(\s.)}^{2}\ln P\left(\hat{\u}_{j}(\s.),\, \mathbf{y}_{*j}(\s.)\mid \boldsymbol\theta_{j}\right)\right] ^{-1}\right)\right\rbrace^{1/2}}\notag\\
& \approx  \mathcal{N}\left(\hat{\u}_{j}(\s.), -\left[\nabla_{{\u}_{j}(\s.)}^{2}\ln P\left(\hat{\u}_{j}(\s.),\; \mathbf{y}_{*j}(\s.)\mid \boldsymbol\theta_{j}\right)\right] ^{-1}\right) \equiv  \tilde{P}\left(\u_{j}(\s.) \mid \mathbf{y}_{*j}(\s.), \boldsymbol\theta_{j}\right),
\end{align}
where $\mathcal{N}\left(\cdot\right)$ denotes the probability density function of a multivariate normal distribution with the specified mean vector and variance--covariance matrix. Therefore, the mean and variance of the Laplace approximation to the conditional distribution $P\left(\u_{j}(\s.)\mid  \mathbf{y}_{*j}(\s.),\, \boldsymbol\theta_{j}\right)$  are given by
\begin{align}
\begin{aligned}
\E\left[\U_{j}(\s.)\mid \mathbf{y}_{*j}(\s.), \,\boldsymbol\theta_{j}\right] &\approx \hat{\u}_{j}(\s.)\\\Var\left(\U_{j}(\s.)\mid \mathbf{y}_{*j}(\s.), \, \boldsymbol\theta_{j}\right) &  \approx -\left[\nabla_{\u_{j}(\s.)}^{2}\ln\left(\hat{\u}_{j}(\s.),\,  \mathbf{y}_{*j}(\s.)\mid \boldsymbol\theta_{j}\right) \right]^{-1}.
\end{aligned}
\end{align}

Second, we show how \(P\left(u_{j}(\mathbf{s}_{i}) \mid \mathbf{y}_{*j}(\s.), \, \boldsymbol\theta_{j}\right)\) is approximated. Let $\mathbf{u}_{j}(\s._{-i})$ be the vector excluding the $i$th value $u_{j}(\mathbf{s}_{i})$ from \(\mathbf{u}_{j}(\s.)\).  Using the Laplace approximation, we  obtain: 

\begin{align}\label{Step2}
P\left(u_{j}\left(\mathbf{s}_{i}\right) \mid \mathbf{y}_{*j}\left(\s.\right),\, \boldsymbol\theta_{j}\right) &=  \displaystyle\frac{ P\left(u_{j}\left(\mathbf{s}_{i}\right), \, \mathbf{u}_{j}\left(\s._{-i}\right) \mid \mathbf{y}_{*j}\left(\s.\right),\, \boldsymbol\theta_{j}\right)}{P\left(\mathbf{u}_{j}\left(\s._{-i}\right) \mid u_{j}\left(\mathbf{s}_{i}\right), \, \mathbf{y}_{*j}\left(\s.\right),\, \boldsymbol\theta_{j}\right)}\notag\\
&= \displaystyle\frac{ P\left(\mathbf{u}_{j}\left(\s.\right) \mid \mathbf{y}_{*j}\left(\s.\right),\,  \boldsymbol\theta_{j}\right)}{P\left(\mathbf{u}_{j}\left(\s._{-i}\right) \mid u_{j}\left(\mathbf{s}_{i}\right),\,  \mathbf{y}_{*j}\left(\s.\right),\, \boldsymbol\theta_{j}\right)}\notag\\
&= \displaystyle\frac{ P\left(\mathbf{u}_{j}\left(\s.\right), \, \mathbf{y}_{*j}\left(\s.\right), \, \boldsymbol\theta_{j}\right)}{P\left(\mathbf{u}_{j}\left(\s._{-i}\right) \mid u_{j}\left(\mathbf{s}_{i}\right), \, \mathbf{y}_{*j}\left(\s.\right),\,  \boldsymbol\theta_{j}\right)}\frac{1}{P\left(\mathbf{y}_{*j}\left(\s.\right), \, \boldsymbol\theta_{j}\right)}\notag\\
&\propto \displaystyle \frac{P\left(\mathbf{u}_{j}\left(\s.\right),\,  \mathbf{y}_{*j}\left(\s.\right), \, \boldsymbol\theta_{j} \right)}{P\left(\mathbf{u}_{j}\left(\s._{-i}\right) \mid u_{j}\left(\mathbf{s}_{i}\right),\,  \mathbf{y}_{*j}\left(\s.\right),\, \boldsymbol\theta_{j}\right)}\notag\\
&\approx\displaystyle \frac{P\left(\mathbf{u}_{j}\left(\s.\right), \, \mathbf{y}_{*j}\left(\s.\right),\, \boldsymbol\theta_{j} \right)}{P_{L}\left(\mathbf{u}_{j}\left(\s._{-i}\right) \mid u_{j}\left(\mathbf{s}_{i}\right), \, \mathbf{y}_{*j}\left(\s.\right),\,  \boldsymbol\theta_{j}\right)} \Bigg|_{\u_{j}(\s._{-i}) = \hat{\u}_{j}(\s._{-i})} \hspace{-0.75in}\equiv \tilde{P}\left(u_{j}\left(\mathbf{s}_{i}\right) \mid \mathbf{y}_{*j}\left(\s.\right),\,  \boldsymbol\theta_{j}\right),
\end{align}
where  $P_{L}(\hat{\mathbf{u}}_{j}(\s._{-i}) \mid u_{j}(\mathbf{s}_{i}),\, \mathbf{y}_{*j}(\s.),\, \boldsymbol\theta_{j})$ represents the Laplace-Gaussian approximation to the conditional distribution $P(\mathbf{u}_{j}(\s._{-i}) \mid u_{j}(\mathbf{s}_{i}), \,\mathbf{y}_{*j}(\s.),\, \boldsymbol{\theta})$, and  $\hat{\u}_{j}(\s._{-i})$ is the mode of this approximation.  As $\mathbf{U}_{j}(\s.)\mid  \boldsymbol\theta_{j}$ follows a multivariate Gaussian distribution, $\mathbf{U}_{j}(\s._{-i}) \mid U_{j}(\mathbf{s}_{i}),\,  \boldsymbol\theta_{j}$ is also multivariate  Gaussian. Therefore, it is reasonable to approximate the distribution of $\mathbf{U}_{j}(\s._{-i}) \mid U_{j}(\mathbf{s}_{i}), \mathbf{y}_{*j}(\s.), \, \boldsymbol{\theta}$  by a multivariate Gaussian distribution. However, approximating Equation \eqref{Step2} for each $i = 1, 2, \cdots, n$ is computationally expensive.  To reduce this computational burden, a simplified Laplace approximation is used in Equation \eqref{Step2}, based on third-order Taylor expansions of both the numerator and  denominator. This approach is computationally efficient and corrects the Gaussian approximation for both location and skewness. It is the default option implemented in INLA \citep{blangiardo2015spatial}. \\

Using the approximations in Equations \eqref{AJDH} and \eqref{Step2}, the posterior marginals in Equation \eqref{JDLV} can be approximated by evaluating the integrand at a set of appropriately chosen integration points. The posterior marginal \(P( u_{j}(\s_{i}) \mid \mathbf{y}_{*j}(\s.))\) in Equation \eqref{JDLV} can be approximated as follows
\begin{align}\label{Marginalapprox}
\tilde{P}\left( u_{j}(\s_{i})\mid \mathbf{y}_{*j}(\s.) \right) =  \sum_{v} P\left( u_{j}(\s_{i}) \mid \mathbf{y}_{*j}(\s.), \,\boldsymbol{\theta}_{j}^{(v)}\right) P\left(\boldsymbol{\theta}_{j}^{(v)} \mid \mathbf{y}_{*j}(\s.)\right)\Delta\left(\boldsymbol{\theta}_{j}^{(v)}\right),
\end{align} 
where  the integral is approximated by a finite weighted sum for some relevant integration points  $\boldsymbol{\theta}_{j}^{(v)}$  with corresponding  weights $\Delta(\boldsymbol{\theta}_{j}^{(v)})$. To obtain the desired result, that is, to estimate $P\left( u_{j}(\s_{i})\mid \mathbf{y}_{*j}(\s.) \right)$,  we need to compute $ P(\boldsymbol\theta_{j} \mid \mathbf{y}_{*j}(\s.))$,  from which all relevant marginals, such as $P(\theta_{jk} \mid \mathbf{y}_{*j}(\s.))$, can be derived.  In addition, we need to compute $P(u_{j}(\mathbf{s}_{i}) \mid \mathbf{y}_{*j}(\s.),\, \boldsymbol\theta_{j})$,  which is required to determine the marginal $P(u_{j}(\mathbf{s}_i) \mid \mathbf{y}_{*j}(\s.))$.  \\

Equation \eqref{AJDH} can be expressed in terms of Equation \eqref{LISDFG}, while Equation \eqref{Marginalapprox}  can be further reformulated using Equations \eqref{AJDH} and \eqref{Step2}, as follows:
\begin{align}
\tilde{P}\left(\boldsymbol\theta_{j} \mid \mathbf{y}_{*j}(\s.)\right)& = \displaystyle \frac{P\left(\mathbf{y}_{*j}(\s.)\mid\hat{\u}_{j}(\s.),\,  \boldsymbol\theta_{j}\right)P\left(\hat{\u}_{j}(\s.)\mid \boldsymbol\theta_{j}\right)  P\left( \boldsymbol\theta_{j};  \boldsymbol\vartheta\right)}{\tilde{P}\left(\u_{j}(\s.) \mid \mathbf{y}_{*j}(\s.), \boldsymbol\theta_{j}\right)} \label{MarginalFinal}\\
\tilde{P}\left( u_{j}(\s_{i})\mid \mathbf{y}_{*j}(\s.) \right) &=  \sum_{v} \tilde{P}\left(u_{j}\left(\mathbf{s}_{i}\right) \mid \mathbf{y}_{*j}\left(\s.\right), \boldsymbol\theta_{j}^{(v)}\right) \tilde{P}\left(\boldsymbol\theta_{j}^{(v)} \mid \mathbf{y}_{*j}(\s.)\right)\Delta\left(\boldsymbol\theta_{j}^{(v)}\right). \label{MarginalapproxFinal}
\end{align}
In summary, we use INLA to approximate the joint posterior distribution $P\left(\boldsymbol\theta_{j} \mid \mathbf{y}_{*j}(\s.)\right)$ using Equation \eqref{MarginalFinal}, and select appropriate grid points $\boldsymbol\theta_{j}^{(v)}$ for the numerical
integration in Equation \eqref{JDLV}. The central composite design strategy, proposed by \cite{rue2009approximate}, uses fewer grid points while effectively capturing the variability in the parameter distribution.  Each marginal posterior $P(\theta_{jb} \mid \mathbf{y}_{*j}(\s.))$ is then obtained for $b = 1, 2, \cdots, q+3$,  via an interpolation algorithm based on the density values $P(\boldsymbol\theta^{(v)}_{j} \mid \mathbf{y}_{*j}(\s.))$ evaluated at the integration points $\boldsymbol\theta_{j}^{(v)}$; see \cite{martins2013bayesian}. In particular, the conditional posteriors $P(u_{j}(\mathbf{s}_{i}) \mid \mathbf{y}_{*j}(\s.), \boldsymbol\theta_{j}^{(v)})$  are evaluated on the grid of selected points $\boldsymbol{\theta}_{j}^{(v)}$, and the marginal posteriors $P(u_{j}(\s_{i})\mid \mathbf{y}_{*j}(\s.))$ are obtained through numerical integration, per Equation \eqref{MarginalapproxFinal}. Finally, our proposed INLA-integrated MM estimation method can be summarized as shown in Algorithm  \ref{alg:NewtonRaphsonBacktracking}. 
\begin{algorithm}[H]
\caption{SDM mixed model  estimation algorithm.}
\label{alg:NewtonRaphsonBacktracking}
\begin{algorithmic} 
\let\fmtlinenumber\Roman
\State Required: $\mathbf{y}(\s.)$, $\x(\s.)$, $\H = \I_{n} - \mathbf{R}$, $\mathbf{I}_n$ is the $n\times n$ identity matrix and $\mathbf{R}$ is the spatial neighborhood matrix
\State Set: $k = 0$, $a_{1}=1$, $a_{2}=0.025$, $a_{3}=0$,  $a_{4}=0.025$, $a_{5}=10^{3}$
\State Required: $\varepsilon  = tol = 5\times10^{-8}$, $max.iter = 1000$
\State Required: $\pmb{\boldsymbol\theta}^{(k)}$,  $\mathbf{u}^{(k)}(\s.)$
\State  Let $\ell\left(\cdot\right)$  be the log-likelihood function of the model parameters
\State	Obtain optimal estimates of $\pmb{\boldsymbol\theta}$ and  $\mathbf{u}(\s.)$ as follows

\begin{algorithmic}[1]
\While{$\varepsilon \ge tol$ and $k \le max.iter$}  
\State Compute the weights for $i = 1$ \text{to} $n$:
\begin{align*}
\omega^{(k)}\left(\s_{i} \right)  &=   \displaystyle\sum_{t= 0}^{m\left(\s_{i} \right)  - 1}\frac{1}{\displaystyle\sum_{j = 1}^{J}\exp\left\lbrace \x\left(\s_{i} \right)^{T} \boldsymbol\beta^{(k)}_{j} + u^{(k)}_{j}\left(\s_{i} \right) \right\rbrace  +	t}
\end{align*}
\For{ $j =  1$ \text{to}$J$} \label{STAP1}
\State Compute observed value of the working response:
\begin{align*}
y^{(k)}_{*j}\left(\s_{i} \right) &=  \displaystyle\frac{1}{\omega^{(k)}\left(\s_{i} \right) }\sum_{t= 0}^{y_{j}\left(\s_{i} \right)  - 1}\frac{c_{j}\left( \s_{i}\right)\exp\left\lbrace \x\left(\s_{i} \right)^{T} \boldsymbol\beta^{(k)}_{j} + u^{(k)}_{j}\left(\s_{i} \right) \right\rbrace  }{\exp\left\lbrace \x\left(\s_{i} \right)^{T} \boldsymbol\beta^{(k)}_{j} + u^{(k)}_{j}\left(\s_{i} \right) \right\rbrace  + t},\quad c_{j}\left( \s_{i}\right) = 1_{\left\lbrace y_{j}\left(\s_{i} \right) \;\ge\; 1\right\rbrace}
\end{align*}
\State  Maximization step to estimate $\pmb{\boldsymbol\theta}$ and $\mathbf{u}(\s.)$ under prior and hyperprior distributions:
\vspace{0.1in}
\begin{align*}
\ln\left(\frac{1}{\sigma_{j}^{2}}\right)  & \sim \text{Log-Gamma}\left(a_{1}, a_{2}\right)\\
logit\left(\rho_{j}\right) &\sim\mathcal{N}\left(a_{3}, a_{4}\right)\\
\boldsymbol\beta_{j}  & \sim \mathcal{N}\left(\0, a_{5}\I_{q+1}\right)\\
\U_{j}(\s.)\mid \sigma^{2}_{j}, \, \rho_{j}&\sim  \mathcal{N}\left(\0, \, \sigma^{2}_{j}\left(\I_{n} -   \rho_{j}\H \right)^{-1}\right)
\end{align*} 
\begin{enumerate}[label=5.\arabic*, start=1]
\setcounter{enumii}{5}
\item \quad \quad Use Equation \eqref{MarginalFinal} \label{ThatGen} to obtain integration points $\left\lbrace \boldsymbol\theta_{j}^{(v)} \right\rbrace$ of   $\boldsymbol\theta_{j}$ \label{IntegrationPoints}
\end{enumerate}
\begin{enumerate}[label=5.\arabic*, resume]
\item\quad\quad Compute posterior distribution of $U_{j}(\s_{i})$ via Equation  \eqref{MarginalapproxFinal} using $\left\lbrace \boldsymbol\theta_{j}^{(v)} \right\rbrace$ \label{RandomPoints}
\item\quad\quad  Compute posterior mean summaries for  $\boldsymbol\theta_{j}$ and $U_{j}(\s_{i})$ from Steps \ref{IntegrationPoints} and \ref{RandomPoints}
\vspace{0.1in}
\end{enumerate}
\EndFor \label{EndIterJ}

\State Obtain the updated values $\pmb{\boldsymbol\theta}^{(k+1)}$ and $\mathbf{u}^{(k+1)}(\s.)$ from Steps~\ref{STAP1} to \ref{EndIterJ}\label{STEP2}

\State Compute the stopping criterion:\label{StoppingC}

\begin{align}\label{RelativeChangeLogLikelihoodFunction}
\varepsilon =  \displaystyle\frac{\abs[\Big]{\ell\left(\pmb{\boldsymbol\theta}^{(k+1)}\mid \mathbf{y}(\s.),\,  \mathbf{u}^{(k+1)}(\s.)\right)  - \ell\left(\pmb{\boldsymbol\theta}^{(k)}\mid \mathbf{y}(\s.),\,  \mathbf{u}^{(k)}(\s.)\right)}}{\abs[\Big]{\ell\left(\pmb{\boldsymbol\theta}^{(k)} \mid \mathbf{y}(\s.), \, \mathbf{u}^{(k)}(\s.)\right)}}
\end{align} 
\State $k \leftarrow  k + 1$
\EndWhile
\end{algorithmic}
\State Return optimal estimates of $\pmb{\boldsymbol\theta}$ and  $\mathbf{u}$
\end{algorithmic} 
\end{algorithm}

\section{Simulation results}\label{SimulationResults}
\begin{figure}[H]
\includegraphics[width = 5in, height = 3in]{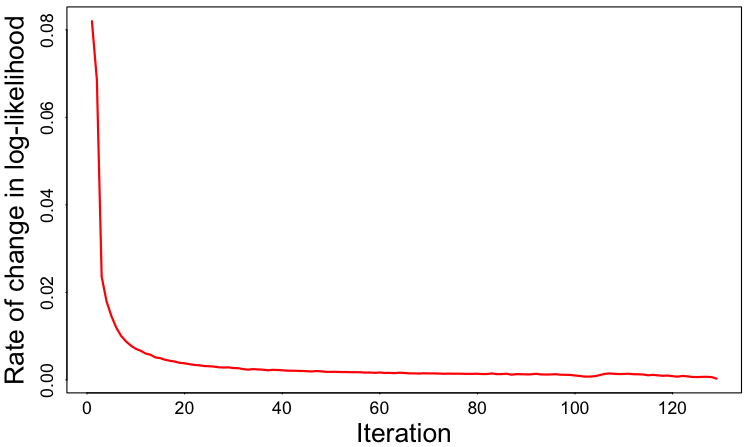}
\captionof{figure}{Log-likelihood based convergence of the SDM mixed-effects model estimation algorithm.}
\label{fig:Loglikelihood}
\end{figure}

We initialized the parameter matrix $\pmb{\boldsymbol\beta}$ to zero. Convergence  was assessed based on the relative change in the log-likelihood function. Figure \ref{fig:Loglikelihood} plots the relative change of  the log-likelihood values across iterations of the algorithm for simulation scenario  $\left( 2\pmb{\boldsymbol\beta}, \boldsymbol\sigma^{2}, 2\boldsymbol\rho\right)$ and shows that the log-likelihood function converged, particularly sometime after iteration 60. In the simulation study, we considered seven taxa to evaluate the performance of the proposed model.

\begin{figure}[H]
\centering
\includegraphics[width = 5.4in, height = 6in]{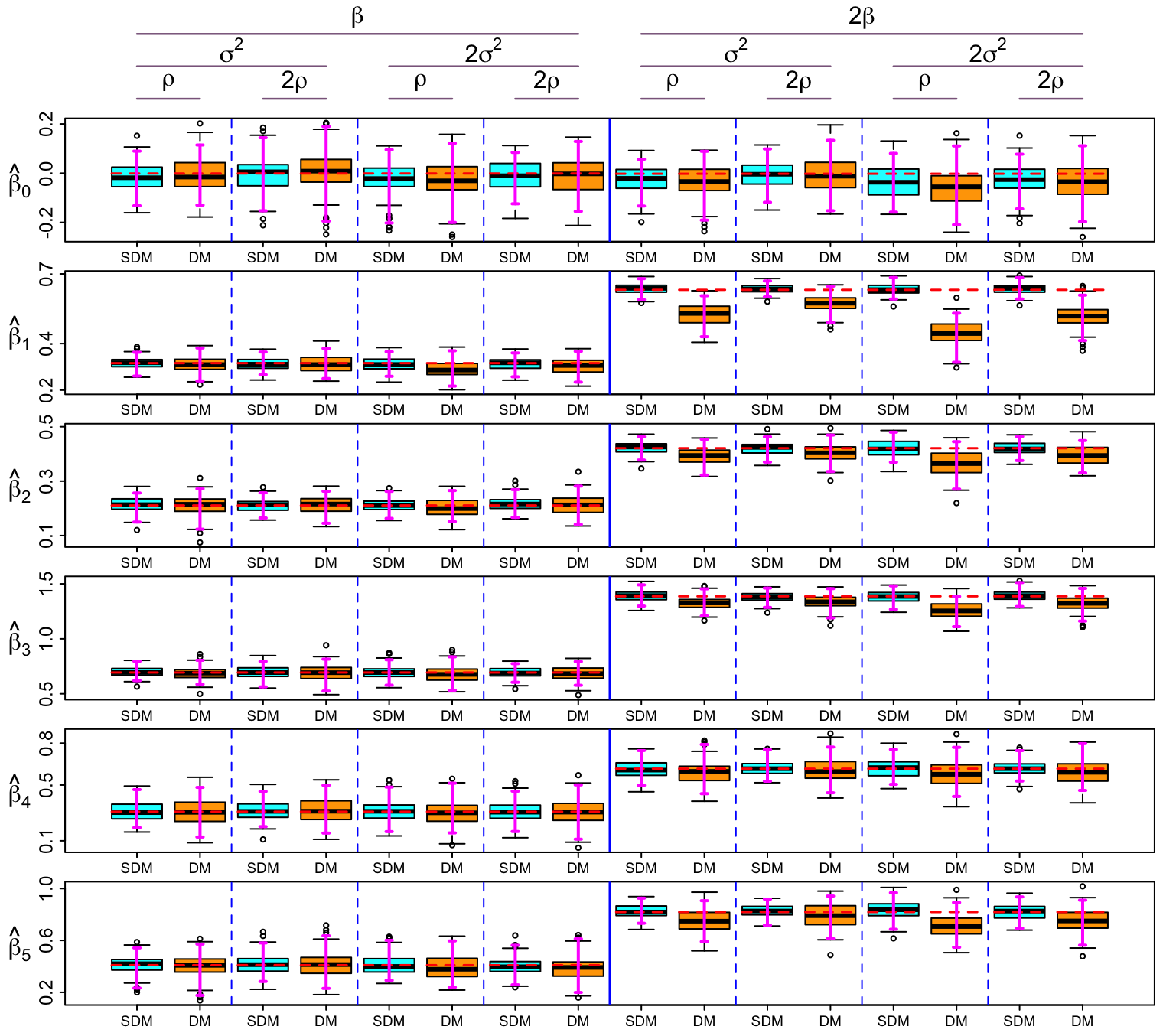}
\caption{Distributions of the estimated regression parameters for taxon 1  ($j = 1$) under the SDM mixed-effects and DM models across the simulation scenarios.}
\label{fig:Regressionpar1}
\end{figure}

The box plots in Figure~\ref{fig:Regressionpar1} display the distributions of the estimated regression parameters  for taxon 1  ($j = 1$)  under  the SDM mixed-effects model and the DM model. The solid vertical line indicates the empirical 95\% confidence interval, while the horizontal dashed line denotes the true value of the corresponding regression parameter. The number of rows and columns reflects the number of regression parameters and simulation scenarios.\\

 The rows in Table \ref{tab:IQRTaxon1} correspond to the eight simulation scenarios, and the columns represent the six regression parameter estimates for taxon 1 ($j = 1$), reported as median (IQR). A dragger $\dagger$ indicates that the interquartile interval does not include the true value of the corresponding regression coefficient. \\

In general, as shown by the box plots in Figure \ref{fig:Regressionpar1} and the results in Table \ref{tab:IQRTaxon1}, the parameter estimates from the DM model have wider empirical confidence intervals and larger interquartile ranges. The interquartile ranges indicate that the SDM mixed-effects  model has a smaller midspread 97.92~\% of the scenarios compared to the DM model. Each row-column cell contains a pair of box plots, with the first representing the distribution of parameter estimates from the SDM mixed-effects model and the second representing the distribution of parameter estimates from the DM model.  In each box plot, the vertical solid line indicates the empirical 95\% confidence interval, and the horizontal dashed line shows the true value of the corresponding regression parameter. The number of rows and columns corresponds to the number of simulation scenarios and regression parameters.

\begin{figure}[H]
\centering
\begin{minipage}{5.5in}
\centering
\captionof{table}{Medians and interquartile ranges (IQRs) of the estimated regression parameters for taxon 1 ($j=1$) obtained from  the SDM mixed-effect and DM models  across the simulation scenarios.  For each model, the table reports the results as median (IQR).}
\label{tab:IQRTaxon1}

\begin{tabular}{p{0.1in}p{0.1in}p{0.1in}|r@{.}lr@{.}l|r@{.}lr@{.}l|r@{.}lr@{.}l}
\multicolumn{3}{c|}{\multirow{2}{*}{\makecell[c]{Scenario}}}
& \multicolumn{4}{c}{$\hat{\beta}_{0}$}
& \multicolumn{4}{c}{$\hat{\beta}_{1}$}
& \multicolumn{4}{c}{$\hat{\beta}_{2}$}\\
\cline{4-15}
\multicolumn{3}{c|}{}
& \multicolumn{2}{c}{SDM} & \multicolumn{2}{c|}{DM}
& \multicolumn{2}{c}{SDM} & \multicolumn{2}{c|}{DM}
& \multicolumn{2}{c}{SDM} & \multicolumn{2}{c}{DM}\\
\hline
$\beta$ & $\sigma^{2}$ & $\rho$ & -0&02 (0.08) & -0&02 (0.10) & 0&32 (0.03) & 0&31 (0.04) & 0&21 (0.04) & 0&22 (0.05)\\
$\beta$ & $\sigma^{2}$ & $2\rho$ & 0&01 (0.08) & 0&01 (0.09) & 0&31 (0.04) & 0&31 (0.06) & 0&21 (0.03) & 0&22 (0.05)\\
$\beta$ & $2\sigma^{2}$ & $\rho$ & -0&02 (0.07) & -0&03 (0.09) & 0&31 (0.04) & 0&29 (0.05)$^{\dagger}$ & 0&21 (0.03) & 0&20 (0.05)\\
$\beta$ & $2\sigma^{2}$ & $2\rho$ & -0&01 (0.09) & -0&00 (0.11) & 0&32 (0.04) & 0&31 (0.05) & 0&22 (0.03) & 0&21 (0.05)\\
$2\beta$ & $\sigma^{2}$ & $\rho$ & -0&02 (0.08) & -0&03 (0.09) & 0&64 (0.03) & 0&53 (0.07)$^{\dagger}$ & 0&43 (0.03) & 0&39 (0.04)$^{\dagger}$ \\
$2\beta$ & $\sigma^{2}$ & $2\rho$ & -0&00 (0.08) & -0&01 (0.10) & 0&64 (0.03) & 0&57 (0.04)$^{\dagger}$ & 0&42 (0.03) & 0&40 (0.04)\\
$2\beta$ & $2\sigma^{2}$ & $\rho$ & -0&04 (0.10) & -0&06 (0.10)$^{\dagger}$ & 0&63 (0.03) & 0&44 (0.07)$^{\dagger}$ & 0&42 (0.05) & 0&37 (0.07)$^{\dagger}$ \\
$2\beta$ & $2\sigma^{2}$ & $2\rho$ & -0&03 (0.08) & -0&04 (0.11) & 0&64 (0.03) & 0&52 (0.06)$^{\dagger}$ & 0&42 (0.03) & 0&39 (0.06)\\
\hline
\end{tabular}

\vspace{0.5em}

\begin{tabular}{p{0.1in}p{0.1in}p{0.1in}|r@{.}lr@{.}l|r@{.}lr@{.}l|r@{.}lr@{.}l}
\multicolumn{3}{c|}{\multirow{2}{*}{\makecell[c]{Scenario}}}
& \multicolumn{4}{c}{$\hat{\beta}_{3}$}
& \multicolumn{4}{c}{$\hat{\beta}_{4}$}
& \multicolumn{4}{c}{$\hat{\beta}_{5}$}\\
\cline{4-15}
\multicolumn{3}{c|}{}
& \multicolumn{2}{c}{SDM} & \multicolumn{2}{c|}{DM}
& \multicolumn{2}{c}{SDM} & \multicolumn{2}{c|}{DM}
& \multicolumn{2}{c}{SDM} & \multicolumn{2}{c}{DM}\\
\hline
$\beta$ & $\sigma^{2}$ & $\rho$ & 0&69 (0.06) & 0&69 (0.07) & 0&30 (0.10) & 0&30 (0.14) & 0&42 (0.08) & 0&41 (0.10)\\
$\beta$ & $\sigma^{2}$ & $2\rho$ & 0&69 (0.08) & 0&69 (0.10) & 0&31 (0.10) & 0&31 (0.13) & 0&41 (0.10) & 0&41 (0.12)\\
$\beta$ & $2\sigma^{2}$ & $\rho$ & 0&69 (0.07) & 0&68 (0.10) & 0&31 (0.09) & 0&30 (0.11) & 0&40 (0.10) & 0&38 (0.14)\\
$\beta$ & $2\sigma^{2}$ & $2\rho$ & 0&69 (0.07) & 0&68 (0.09) & 0&31 (0.09) & 0&31 (0.12) & 0&40 (0.08) & 0&39 (0.11)\\
$2\beta$ & $\sigma^{2}$ & $\rho$ & 1&39 (0.07) & 1&33 (0.07)$^{\dagger}$ & 0&61 (0.09) & 0&60 (0.10) & 0&82 (0.07) & 0&75 (0.13)$^{\dagger}$ \\
$2\beta$ & $\sigma^{2}$ & $2\rho$ & 1&38 (0.06) & 1&34 (0.08)$^{\dagger}$ & 0&62 (0.07) & 0&60 (0.12) & 0&83 (0.07) & 0&79 (0.14)\\
$2\beta$ & $2\sigma^{2}$ & $\rho$ & 1&39 (0.08) & 1&25 (0.11)$^{\dagger}$ & 0&63 (0.10) & 0&58 (0.13) & 0&84 (0.09) & 0&71 (0.12)$^{\dagger}$ \\
$2\beta$ & $2\sigma^{2}$ & $2\rho$ & 1&39 (0.07) & 1&32 (0.09)$^{\dagger}$ & 0&62 (0.07) & 0&59 (0.12) & 0&83 (0.09) & 0&75 (0.12)$^{\dagger}$ \\
\hline
\end{tabular}
\end{minipage}

\vspace{0.3cm}
{\footnotesize\raggedright
\hspace{1.4em}$\ast$ indicates that the interquartile interval does not include  the true value of the regression coefficient.\par
}
\end{figure}

\begin{figure}[H]
\centering
\includegraphics[width = 5.4in, height = 6in]{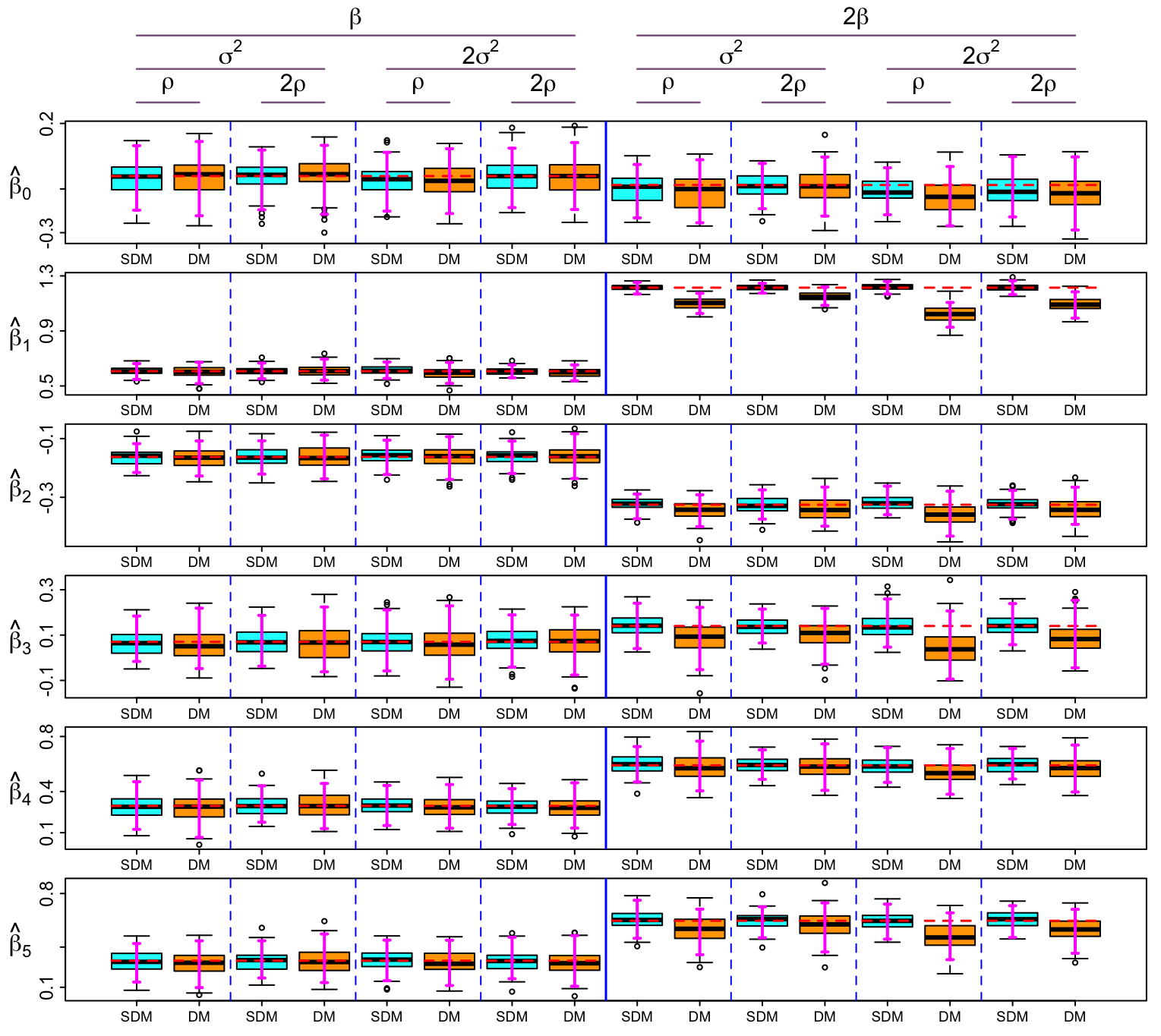}
\caption{Distributions of the estimated regression parameters for taxon 2 ($j = 2$) under the SDM mixed-effects  and DM models across the simulation scenarios. }
\label{fig:Regressionpar2}
\end{figure}

The box plots in Figure~\ref{fig:Regressionpar2} illustrate the distributions of the estimated regression parameters for taxon 2 ($j = 2$) under the SDM mixed-effects and DM models, while Table~\ref{tab:IQRTaxon2} summarizes the corresponding regression parameter estimates. The interquartile ranges indicate that the SDM mixed model has a smaller midspread in 97.92~\% of the scenarios compared to the DM model.

\begin{figure}[H]
\centering
\begin{minipage}{5.5in}
\centering
\captionof{table}{Medians and IQRs of the estimated regression parameters for taxon 2 ($j=2$) obtained from  the SDM mixed-effects and DM models across the simulation scenarios. For each model, the table reports the results as median (IQR).}
\label{tab:IQRTaxon2}
\begin{tabular}{p{0.1in}p{0.1in}p{0.1in}|r@{.}lr@{.}l|r@{.}lr@{.}l|r@{.}lr@{.}l}
\multicolumn{3}{c|}{\multirow{2}{*}{\makecell[c]{Scenario}}}
& \multicolumn{4}{c}{$\hat{\beta}_{0}$}
& \multicolumn{4}{c}{$\hat{\beta}_{1}$}
& \multicolumn{4}{c}{$\hat{\beta}_{2}$}\\
\cline{4-15}
\multicolumn{3}{c|}{}
& \multicolumn{2}{c}{SDM} & \multicolumn{2}{c|}{DM}
& \multicolumn{2}{c}{SDM} & \multicolumn{2}{c|}{DM}
& \multicolumn{2}{c}{SDM} & \multicolumn{2}{c}{DM}\\
\hline
$\beta$ & $\sigma^{2}$ & $\rho$
& -0&04 (0.10) & -0&03 (0.11)
& 0&61 (0.04) & 0&60 (0.05)
& -0&16 (0.04) & -0&17 (0.05)\\

$\beta$ & $\sigma^{2}$ & $2\rho$
& -0&04 (0.08) & -0&03 (0.08)
& 0&61 (0.04) & 0&61 (0.05)
& -0&17 (0.05) & -0&17 (0.06)\\

$\beta$ & $2\sigma^{2}$ & $\rho$
& -0&06 (0.08) & -0&06 (0.11)
& 0&61 (0.04) & 0&60 (0.05)
& -0&16 (0.04) & -0&16 (0.05)\\

$\beta$ & $2\sigma^{2}$ & $2\rho$
& -0&04 (0.10) & -0&04 (0.11)
& 0&61 (0.04) & 0&60 (0.05)
& -0&16 (0.03) & -0&16 (0.04)\\

$2\beta$ & $\sigma^{2}$ & $\rho$
& -0&09 (0.10) & -0&10 (0.13)
& 1&22 (0.03) & 1&10 (0.06)$^{\dagger}$ 
& -0&32 (0.03) & -0&34 (0.04)\\

$2\beta$ & $\sigma^{2}$ & $2\rho$
& -0&09 (0.08) & -0&10 (0.11)
& 1&22 (0.03) & 1&15 (0.05)$^{\dagger}$ 
& -0&33 (0.04) & -0&34 (0.06)\\

$2\beta$ & $2\sigma^{2}$ & $\rho$
& -0&12 (0.08) & -0&14 (0.11)$^{\dagger}$ 
& 1&22 (0.03) & 1&02 (0.09)$^{\dagger}$ 
& -0&32 (0.04) & -0&36 (0.05)$^{\dagger}$ \\

$2\beta$ & $2\sigma^{2}$ & $2\rho$
& -0&11 (0.10) & -0&12 (0.11)
& 1&22 (0.03) & 1&09 (0.07)$^{\dagger}$ 
& -0&32 (0.03) & -0&34 (0.05)\\
\hline
\end{tabular}

\vspace{0.5em}

\begin{tabular}{p{0.1in}p{0.1in}p{0.1in}|r@{.}lr@{.}l|r@{.}lr@{.}l|r@{.}lr@{.}l}
\multicolumn{3}{c|}{\multirow{2}{*}{\makecell[c]{Scenario}}}
& \multicolumn{4}{c}{$\hat{\beta}_{3}$}
& \multicolumn{4}{c}{$\hat{\beta}_{4}$}
& \multicolumn{4}{c}{$\hat{\beta}_{5}$}\\
\cline{4-15}
\multicolumn{3}{c|}{}
& \multicolumn{2}{c}{SDM} & \multicolumn{2}{c|}{DM}
& \multicolumn{2}{c}{SDM} & \multicolumn{2}{c|}{DM}
& \multicolumn{2}{c}{SDM} & \multicolumn{2}{c}{DM}\\
\hline
$\beta$ & $\sigma^{2}$ & $\rho$
& 0&06 (0.08) & 0&05 (0.09)
& 0&29 (0.12) & 0&29 (0.13)
& 0&29 (0.12) & 0&28 (0.12)\\

$\beta$ & $\sigma^{2}$ & $2\rho$
& 0&07 (0.09) & 0&07 (0.12)
& 0&29 (0.11) & 0&29 (0.14)
& 0&30 (0.10) & 0&29 (0.14)\\

$\beta$ & $2\sigma^{2}$ & $\rho$
& 0&07 (0.07) & 0&06 (0.10)
& 0&30 (0.09) & 0&29 (0.11)
& 0&31 (0.10) & 0&28 (0.12)\\

$\beta$ & $2\sigma^{2}$ & $2\rho$
& 0&07 (0.07) & 0&07 (0.10)
& 0&29 (0.09) & 0&28 (0.10)
& 0&30 (0.10) & 0&28 (0.11)\\

$2\beta$ & $\sigma^{2}$ & $\rho$
& 0&14 (0.07) & 0&09 (0.09)$^{\dagger}$ 
& 0&60 (0.10) & 0&57 (0.13)
& 0&60 (0.09) & 0&54 (0.14)\\

$2\beta$ & $\sigma^{2}$ & $2\rho$
& 0&14 (0.06) & 0&11 (0.07)
& 0&59 (0.08) & 0&58 (0.11)
& 0&61 (0.08) & 0&57 (0.13)\\

$2\beta$ & $2\sigma^{2}$ & $\rho$
& 0&13 (0.07) & 0&04 (0.10)$^{\dagger}$ 
& 0&58 (0.09) & 0&53 (0.10)
& 0&60 (0.08) & 0&47 (0.14)$^{\dagger}$ \\

$2\beta$ & $2\sigma^{2}$ & $2\rho$
& 0&14 (0.06) & 0&08 (0.08)$^{\dagger}$ 
& 0&60 (0.10) & 0&57 (0.11)
& 0&61 (0.09) & 0&53 (0.11)$^{\dagger}$ \\
\hline
\end{tabular}
\end{minipage}
\vspace{0.3cm}
{\footnotesize\raggedright
\hspace{1.4em}$\ast$ indicates that the interquartile interval does not include  the true value of the regression coefficient.\par
}
\end{figure}

\begin{figure}[H]
\centering
\includegraphics[width = 5.4in, height = 6in]{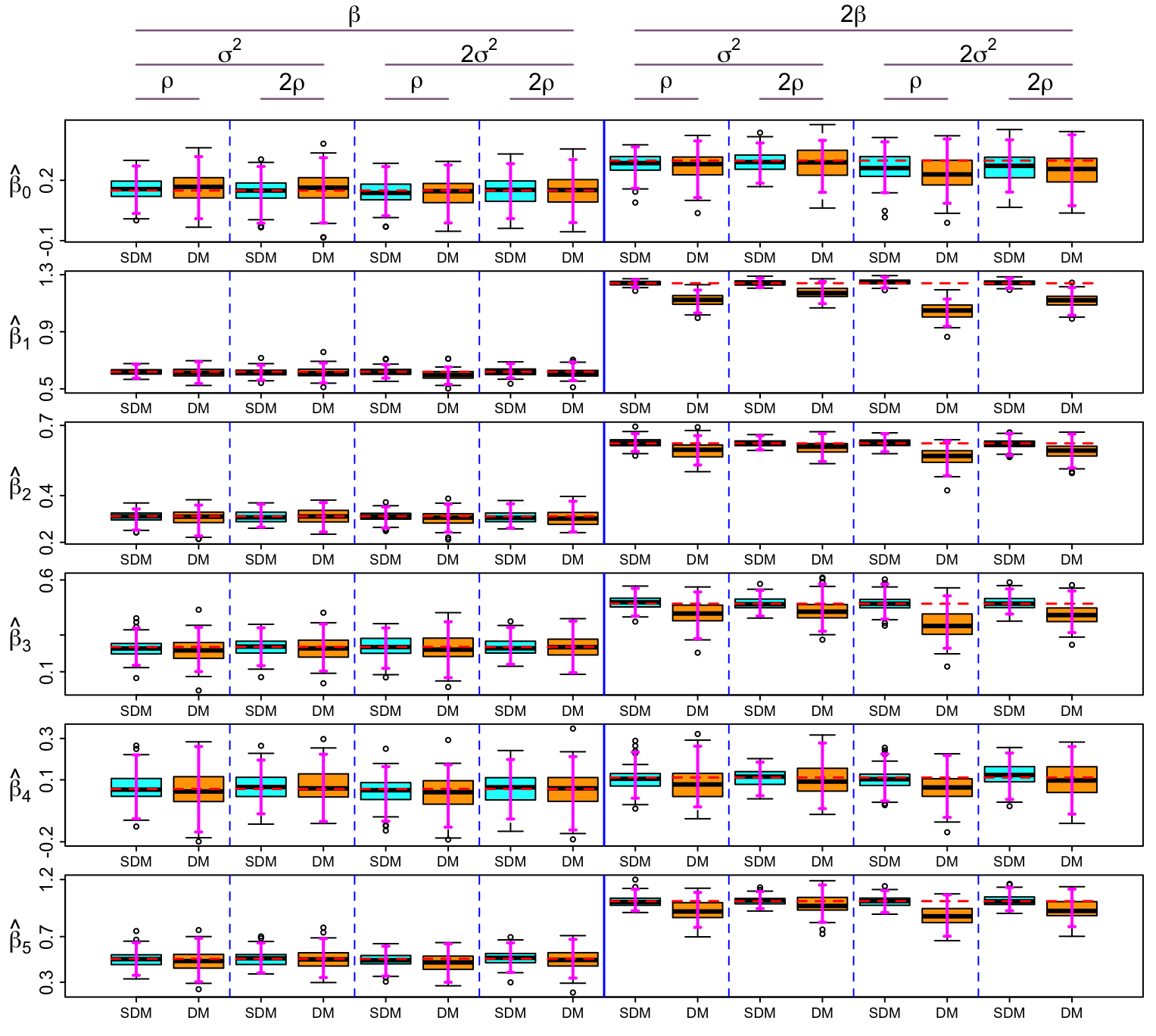}
\caption{Distributions of the estimated regression parameters for taxon 3 ($j = 3$) under the SDM mixed-effects  and DM models across the simulation scenarios. }
\label{fig:Regressionpar3}
\end{figure}

The box plots in Figure \ref{fig:Regressionpar3} and the results in Table \ref{tab:IQRTaxon3} generally show that  the regression parameter estimates for taxon 3 ($j=3$) from the DM model have wider empirical confidence intervals and larger interquartile ranges. The interquartile ranges indicate that the SDM mixed-effects model has a smaller midspread in 97.92~\% of the scenarios compared to the DM model.

\begin{figure}[H]
\centering
\begin{minipage}{5.5in}
\centering
\captionof{table}{Medians and IQRs of the regression parameter estimates for taxon 3 ($j=3$) obtained from the SDM mixed-effects and DM models across the simulation scenarios.  For each model, the table reports the results as median (IQR).}
\label{tab:IQRTaxon3}

\begin{tabular}{p{0.1in}p{0.1in}p{0.1in}|r@{.}lr@{.}l|r@{.}lr@{.}l|r@{.}lr@{.}l}
\multicolumn{3}{c|}{\multirow{2}{*}{\makecell[c]{Scenario}}}
& \multicolumn{4}{c}{$\hat{\beta}_{0}$}
& \multicolumn{4}{c}{$\hat{\beta}_{1}$}
& \multicolumn{4}{c}{$\hat{\beta}_{2}$}\\
\cline{4-15}
\multicolumn{3}{c|}{}
& \multicolumn{2}{c}{SDM} & \multicolumn{2}{c|}{DM}
& \multicolumn{2}{c}{SDM} & \multicolumn{2}{c|}{DM}
& \multicolumn{2}{c}{SDM} & \multicolumn{2}{c}{DM}\\
\hline
$\beta$ & $\sigma^{2}$ & $\rho$
& 0&16 (0.08) & 0&17 (0.10)
& 0&62 (0.03) & 0&61 (0.04)
& 0&31 (0.03) & 0&31 (0.04)\\

$\beta$ & $\sigma^{2}$ & $2\rho$
& 0&15 (0.07) & 0&16 (0.10)
& 0&61 (0.03) & 0&61 (0.05)
& 0&31 (0.04) & 0&31 (0.05)\\

$\beta$ & $2\sigma^{2}$ & $\rho$
& 0&14 (0.08) & 0&15 (0.09)
& 0&62 (0.03) & 0&60 (0.05)
& 0&31 (0.03) & 0&31 (0.04)\\

$\beta$ & $2\sigma^{2}$ & $2\rho$
& 0&15 (0.10) & 0&15 (0.11)
& 0&62 (0.04) & 0&61 (0.04)
& 0&31 (0.04) & 0&30 (0.05)\\

$2\beta$ & $\sigma^{2}$ & $\rho$
& 0&29 (0.07) & 0&28 (0.09)
& 1&24 (0.02) & 1&12 (0.06)$^{\dagger}$ 
& 0&63 (0.03) & 0&60 (0.05)$^{\dagger}$ \\

$2\beta$ & $\sigma^{2}$ & $2\rho$
& 0&29 (0.07) & 0&29 (0.12)
& 1&24 (0.03) & 1&17 (0.06)$^{\dagger}$ 
& 0&62 (0.02) & 0&61 (0.04)$^{\dagger}$ \\

$2\beta$ & $2\sigma^{2}$ & $\rho$
& 0&26 (0.10) & 0&23 (0.12)
& 1&25 (0.03) & 1&05 (0.08)$^{\dagger}$ 
& 0&63 (0.02) & 0&57 (0.05)$^{\dagger}$ \\

$2\beta$ & $2\sigma^{2}$ & $2\rho$
& 0&27 (0.10) & 0&26 (0.12)
& 1&24 (0.02) & 1&12 (0.06)$^{\dagger}$ 
& 0&62 (0.02) & 0&59 (0.04)$^{\dagger}$ \\
\hline
\end{tabular}

\vspace{0.5em}

\begin{tabular}{p{0.1in}p{0.1in}p{0.1in}|r@{.}lr@{.}l|r@{.}lr@{.}l|r@{.}lr@{.}l}
\multicolumn{3}{c|}{\multirow{2}{*}{\makecell[c]{Scenario}}}
& \multicolumn{4}{c}{$\hat{\beta}_{3}$}
& \multicolumn{4}{c}{$\hat{\beta}_{4}$}
& \multicolumn{4}{c}{$\hat{\beta}_{5}$}\\
\cline{4-15}
\multicolumn{3}{c|}{}
& \multicolumn{2}{c}{SDM} & \multicolumn{2}{c|}{DM}
& \multicolumn{2}{c}{SDM} & \multicolumn{2}{c|}{DM}
& \multicolumn{2}{c}{SDM} & \multicolumn{2}{c}{DM}\\
\hline
$\beta$ & $\sigma^{2}$ & $\rho$
& 0&23 (0.06) & 0&22 (0.09)
& 0&05 (0.09) & 0&04 (0.12)
& 0&50 (0.08) & 0&49 (0.12)\\

$\beta$ & $\sigma^{2}$ & $2\rho$
& 0&24 (0.06) & 0&23 (0.09)
& 0&07 (0.09) & 0&06 (0.11)
& 0&51 (0.09) & 0&50 (0.12)\\

$\beta$ & $2\sigma^{2}$ & $\rho$
& 0&23 (0.08) & 0&22 (0.10)
& 0&05 (0.08) & 0&04 (0.11)
& 0&49 (0.07) & 0&47 (0.12)\\

$\beta$ & $2\sigma^{2}$ & $2\rho$
& 0&23 (0.06) & 0&23 (0.09)
& 0&06 (0.11) & 0&06 (0.11)
& 0&51 (0.08) & 0&50 (0.12)\\

$2\beta$ & $\sigma^{2}$ & $\rho$
& 0&48 (0.05) & 0&42 (0.09)$^{\dagger}$ 
& 0&11 (0.06) & 0&08 (0.11)
& 1&00 (0.06) & 0&92 (0.13)$^{\dagger}$ \\

$2\beta$ & $\sigma^{2}$ & $2\rho$
& 0&47 (0.05) & 0&43 (0.07)$^{\dagger}$ 
& 0&12 (0.06) & 0&09 (0.11)
& 1&02 (0.05) & 0&97 (0.11)\\

$2\beta$ & $2\sigma^{2}$ & $\rho$
& 0&47 (0.05) & 0&35 (0.11)$^{\dagger}$ 
& 0&10 (0.05) & 0&06 (0.09)$^{\dagger}$ 
& 1&01 (0.06) & 0&88 (0.12)$^{\dagger}$ \\

$2\beta$ & $2\sigma^{2}$ & $2\rho$
& 0&47 (0.05) & 0&41 (0.07)$^{\dagger}$ 
& 0&12 (0.07) & 0&10 (0.12)
& 1&01 (0.07) & 0&93 (0.12)$^{\dagger}$ \\
\hline
\end{tabular}
\end{minipage}

\vspace{0.3cm}
{\footnotesize\raggedright
\hspace{1.4em}$\ast$ indicates that the interquartile interval does not include  the true value of the regression coefficient.\par
}
\end{figure}

\begin{figure}[H]
\centering
\includegraphics[width = 5.4in, height = 6in]{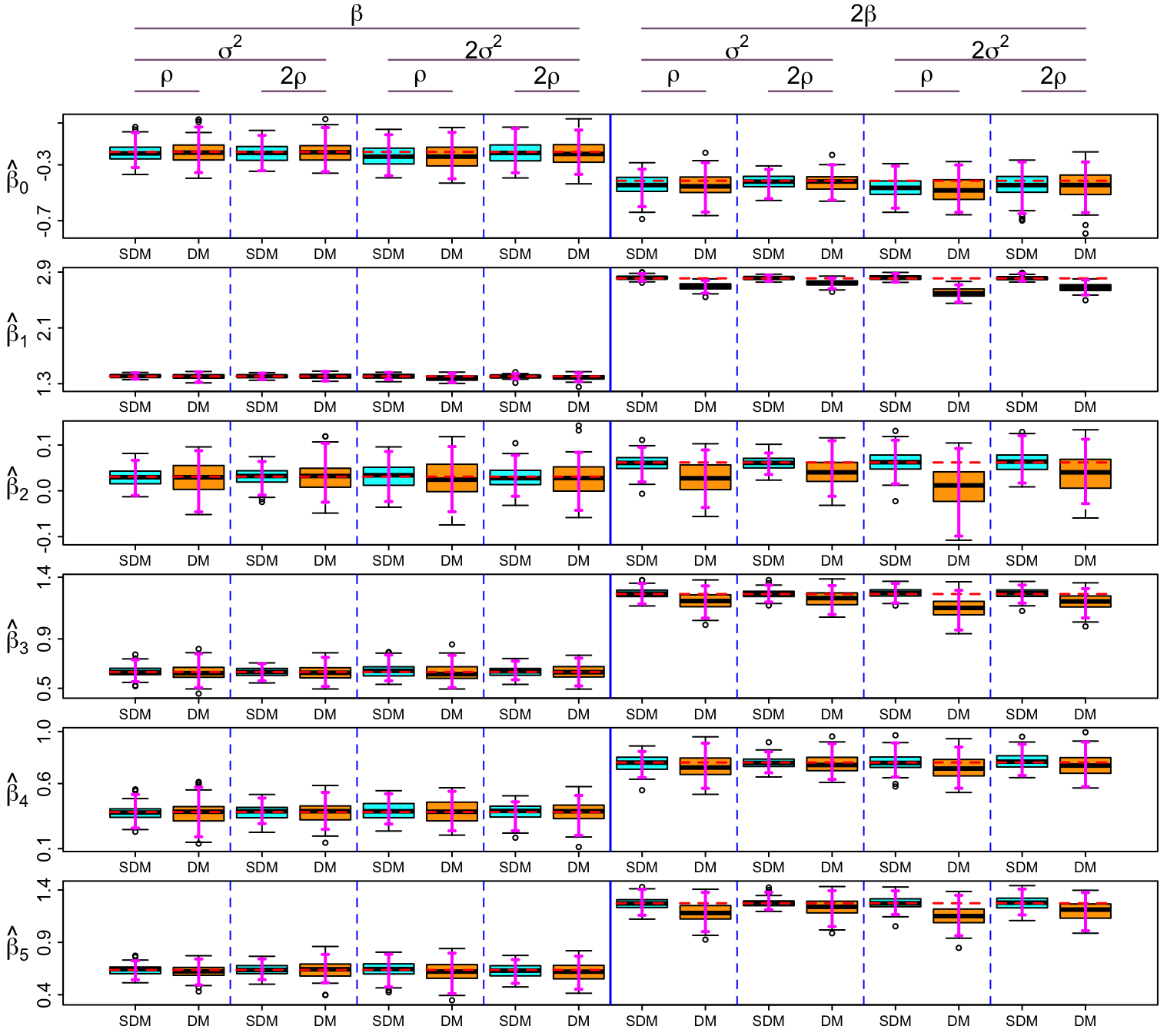}
\caption{Distributions of the estimated regression parameters for taxon 4 ($j = 4$) under the SDM mixed-effects and DM models across the simulation scenarios. }
\label{fig:Regressionpar4}
\end{figure}

Figure \ref{fig:Regressionpar4} and Table \ref{tab:IQRTaxon4}  show box plots  and summary of regression parameter estimates for taxon 4 ($j = 4$) under the SDM mixed-effects and DM models. The interquartile ranges indicate that the SDM mixed-effects  model has a smaller midspread in 100~\% of the scenarios compared to the DM model.

\begin{figure}[H]
\centering
\begin{minipage}{5.5in}
\centering
\captionof{table}{Medians and IQRs of the regression parameter estimates for taxon 4 ($j=4$) obtained from the SDM mixed-effects and DM models across the simulation scenarios.  For each model, the table reports the results as median (IQR).}
\label{tab:IQRTaxon4}

\begin{tabular}{p{0.1in}p{0.1in}p{0.1in}|r@{.}lr@{.}l|r@{.}lr@{.}l|r@{.}lr@{.}l}
\multicolumn{3}{c|}{\multirow{2}{*}{\makecell[c]{Scenario}}}
& \multicolumn{4}{c}{$\hat{\beta}_{0}$}
& \multicolumn{4}{c}{$\hat{\beta}_{1}$}
& \multicolumn{4}{c}{$\hat{\beta}_{2}$}\\
\cline{4-15}
\multicolumn{3}{c|}{}
& \multicolumn{2}{c}{SDM} & \multicolumn{2}{c|}{DM}
& \multicolumn{2}{c}{SDM} & \multicolumn{2}{c|}{DM}
& \multicolumn{2}{c}{SDM} & \multicolumn{2}{c}{DM}\\
\hline
$\beta$ & $\sigma^{2}$ & $\rho$
& -0&22 (0.08) & -0&21 (0.11)
& 1&41 (0.03) & 1&40 (0.05)
& 0&03 (0.03) & 0&03 (0.05)\\

$\beta$ & $\sigma^{2}$ & $2\rho$
& -0&21 (0.10) & -0&21 (0.10)
& 1&41 (0.03) & 1&41 (0.05)
& 0&03 (0.02) & 0&03 (0.04)\\

$\beta$ & $2\sigma^{2}$ & $\rho$
& -0&24 (0.11) & -0&24 (0.13)
& 1&41 (0.05) & 1&38 (0.06)
& 0&03 (0.04) & 0&02 (0.06)\\

$\beta$ & $2\sigma^{2}$ & $2\rho$
& -0&21 (0.11) & -0&22 (0.13)
& 1&41 (0.03) & 1&39 (0.05)
& 0&03 (0.03) & 0&03 (0.05)\\

$2\beta$ & $\sigma^{2}$ & $\rho$
& -0&45 (0.10) & -0&45 (0.11)
& 2&82 (0.03) & 2&70 (0.07)$^{\dagger}$ 
& 0&06 (0.02) & 0&03 (0.05)$^{\dagger}$ \\

$2\beta$ & $\sigma^{2}$ & $2\rho$
& -0&42 (0.07) & -0&42 (0.09)
& 2&82 (0.03) & 2&74 (0.06)$^{\dagger}$ 
& 0&06 (0.02) & 0&04 (0.04)\\

$2\beta$ & $2\sigma^{2}$ & $\rho$
& -0&47 (0.09)$^{\dagger}$ & -0&48 (0.14)
& 2&82 (0.05) & 2&60 (0.10)$^{\dagger}$ 
& 0&06 (0.03) & 0&01 (0.06)$^{\dagger}$ \\

$2\beta$ & $2\sigma^{2}$ & $2\rho$
& -0&45 (0.11) & -0&44 (0.14)
& 2&81 (0.03) & 2&68 (0.08)$^{\dagger}$ 
& 0&06 (0.03) & 0&04 (0.06)\\
\hline
\end{tabular}

\vspace{0.5em}

\begin{tabular}{p{0.1in}p{0.1in}p{0.1in}|r@{.}lr@{.}l|r@{.}lr@{.}l|r@{.}lr@{.}l}
\multicolumn{3}{c|}{\multirow{2}{*}{\makecell[c]{Scenario}}}
& \multicolumn{4}{c}{$\hat{\beta}_{3}$}
& \multicolumn{4}{c}{$\hat{\beta}_{4}$}
& \multicolumn{4}{c}{$\hat{\beta}_{5}$}\\
\cline{4-15}
\multicolumn{3}{c|}{}
& \multicolumn{2}{c}{SDM} & \multicolumn{2}{c|}{DM}
& \multicolumn{2}{c}{SDM} & \multicolumn{2}{c|}{DM}
& \multicolumn{2}{c}{SDM} & \multicolumn{2}{c}{DM}\\
\hline
$\beta$ & $\sigma^{2}$ & $\rho$
& 0&63 (0.05) & 0&62 (0.08)
& 0&38 (0.07) & 0&38 (0.11)
& 0&64 (0.06) & 0&62 (0.07)\\

$\beta$ & $\sigma^{2}$ & $2\rho$
& 0&63 (0.06) & 0&63 (0.08)
& 0&39 (0.08) & 0&39 (0.11)
& 0&64 (0.08) & 0&64 (0.11)\\

$\beta$ & $2\sigma^{2}$ & $\rho$
& 0&64 (0.07) & 0&62 (0.09)
& 0&39 (0.11) & 0&38 (0.14)
& 0&65 (0.09) & 0&62 (0.13)\\

$\beta$ & $2\sigma^{2}$ & $2\rho$
& 0&64 (0.06) & 0&63 (0.08)
& 0&39 (0.08) & 0&39 (0.10)
& 0&63 (0.10) & 0&62 (0.13)\\

$2\beta$ & $\sigma^{2}$ & $\rho$
& 1&27 (0.05) & 1&21 (0.10)$^{\dagger}$ 
& 0&76 (0.09) & 0&72 (0.13)
& 1&27 (0.07) & 1&18 (0.13)$^{\dagger}$ \\

$2\beta$ & $\sigma^{2}$ & $2\rho$
& 1&27 (0.04) & 1&23 (0.10)
& 0&76 (0.06) & 0&74 (0.10)
& 1&28 (0.04) & 1&24 (0.11)\\

$2\beta$ & $2\sigma^{2}$ & $\rho$
& 1&27 (0.05) & 1&15 (0.11)$^{\dagger}$ 
& 0&76 (0.08) & 0&72 (0.13)
& 1&27 (0.08) & 1&15 (0.13)$^{\dagger}$ \\

$2\beta$ & $2\sigma^{2}$ & $2\rho$
& 1&27 (0.05) & 1&20 (0.09)$^{\dagger}$ 
& 0&77 (0.09) & 0&74 (0.12)
& 1&28 (0.09) & 1&21 (0.14)$^{\dagger}$ \\
\hline
\end{tabular}
\end{minipage}

\vspace{0.3cm}
{\footnotesize\raggedright
\hspace{1.4em}$\ast$ indicates that the interquartile interval does not include  the true value of the regression coefficient.\par
}
\end{figure}

\begin{figure}[H]
\centering
\includegraphics[width = 5.4in, height = 6in]{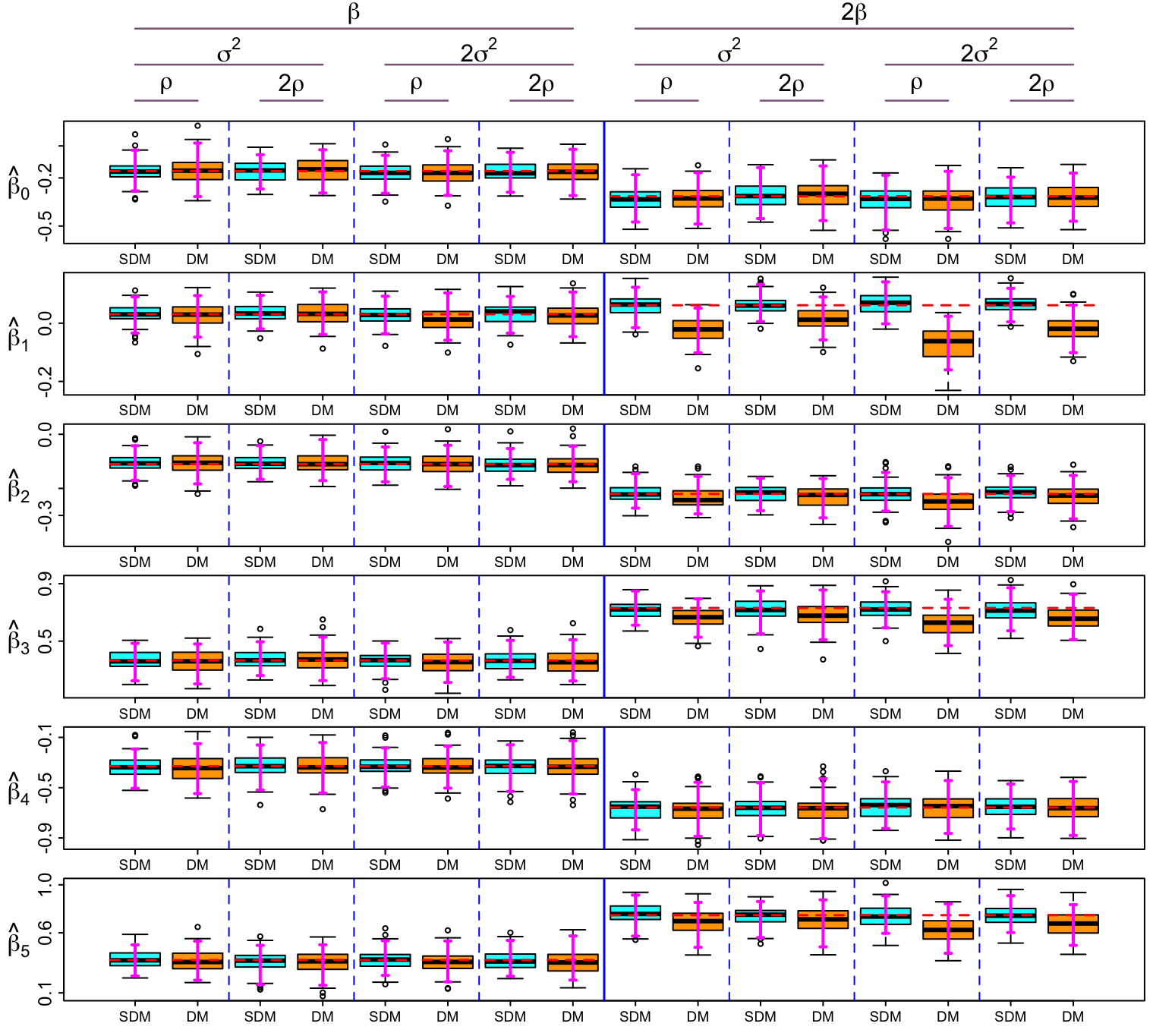}
\caption{Distributions of the estimated regression parameters for taxon 5 ($j = 5$) under the SDM mixed-effects and DM models across the simulation scenarios.}
\label{fig:Regressionpar5}
\end{figure}

The box plots in Figure \ref{fig:Regressionpar5} and the results in Table \ref{tab:IQRTaxon5} generally indicate that  the regression parameter estimates for taxon 5 ($j=5$) from the DM model have wider empirical confidence intervals and larger interquartile ranges. The interquartile ranges indicate that the SDM mixed-effects model has a smaller midspread in 97.92~\% of the scenarios compared to the DM model. 

\begin{figure}[H]
\centering
\begin{minipage}{5.5in}
\centering
\captionof{table}{Medians and IQRs of the regression parameter estimates for taxon 5 ($j=5$) obtained from the SDM mixed-effects and DM models across the simulation scenarios. For each model, the table reports the results as median (IQR).}
\label{tab:IQRTaxon5}

\begin{tabular}{p{0.1in}p{0.1in}p{0.1in}|r@{.}lr@{.}l|r@{.}lr@{.}l|r@{.}lr@{.}l}
\multicolumn{3}{c|}{\multirow{2}{*}{\makecell[c]{Scenario}}}
& \multicolumn{4}{c}{$\hat{\beta}_{0}$}
& \multicolumn{4}{c}{$\hat{\beta}_{1}$}
& \multicolumn{4}{c}{$\hat{\beta}_{2}$}\\
\cline{4-15}
\multicolumn{3}{c|}{}
& \multicolumn{2}{c}{SDM} & \multicolumn{2}{c|}{DM}
& \multicolumn{2}{c}{SDM} & \multicolumn{2}{c|}{DM}
& \multicolumn{2}{c}{SDM} & \multicolumn{2}{c}{DM}\\
\hline
$\beta$ & $\sigma^{2}$ & $\rho$
& -0&16 (0.07) & -0&15 (0.11)
& 0&03 (0.04) & 0&03 (0.06)
& -0&11 (0.04) & -0&11 (0.05)\\

$\beta$ & $\sigma^{2}$ & $2\rho$
& -0&15 (0.10) & -0&15 (0.12)
& 0&03 (0.04) & 0&03 (0.06)
& -0&11 (0.04) & -0&11 (0.05)\\

$\beta$ & $2\sigma^{2}$ & $\rho$
& -0&17 (0.08) & -0&17 (0.10)
& 0&03 (0.04) & 0&01 (0.05)
& -0&11 (0.05) & -0&11 (0.06)\\

$\beta$ & $2\sigma^{2}$ & $2\rho$
& -0&17 (0.08) & -0&16 (0.09)
& 0&04 (0.05) & 0&03 (0.05)
& -0&11 (0.04) & -0&11 (0.05)\\

$2\beta$ & $\sigma^{2}$ & $\rho$
& -0&33 (0.10) & -0&33 (0.10)
& 0&06 (0.05) & -0&02 (0.06)$^{\dagger}$ 
& -0&22 (0.04) & -0&24 (0.05)\\

$2\beta$ & $\sigma^{2}$ & $2\rho$
& -0&31 (0.11) & -0&30 (0.12)
& 0&06 (0.04) & 0&01 (0.05)$^{\dagger}$ 
& -0&22 (0.05) & -0&22 (0.06)\\

$2\beta$ & $2\sigma^{2}$ & $\rho$
& -0&33 (0.10) & -0&33 (0.12)
& 0&07 (0.05) & -0&06 (0.09)$^{\dagger}$ 
& -0&22 (0.05) & -0&25 (0.06)$^{\dagger}$ \\

$2\beta$ & $2\sigma^{2}$ & $2\rho$
& -0&32 (0.12) & -0&32 (0.12)
& 0&07 (0.04) & -0&02 (0.05)$^{\dagger}$ 
& -0&21 (0.04) & -0&23 (0.05)\\
\hline
\end{tabular}

\vspace{0.5em}

\begin{tabular}{p{0.1in}p{0.1in}p{0.1in}|r@{.}lr@{.}l|r@{.}lr@{.}l|r@{.}lr@{.}l}
\multicolumn{3}{c|}{\multirow{2}{*}{\makecell[c]{Scenario}}}
& \multicolumn{4}{c}{$\hat{\beta}_{3}$}
& \multicolumn{4}{c}{$\hat{\beta}_{4}$}
& \multicolumn{4}{c}{$\hat{\beta}_{5}$}\\
\cline{4-15}
\multicolumn{3}{c|}{}
& \multicolumn{2}{c}{SDM} & \multicolumn{2}{c|}{DM}
& \multicolumn{2}{c}{SDM} & \multicolumn{2}{c|}{DM}
& \multicolumn{2}{c}{SDM} & \multicolumn{2}{c}{DM}\\
\hline
$\beta$ & $\sigma^{2}$ & $\rho$
& 0&36 (0.10) & 0&36 (0.12)
& -0&34 (0.11) & -0&34 (0.16)
& 0&37 (0.11) & 0&36 (0.13)\\

$\beta$ & $\sigma^{2}$ & $2\rho$
& 0&37 (0.09) & 0&37 (0.11)
& -0&33 (0.12) & -0&34 (0.12)
& 0&37 (0.10) & 0&36 (0.13)\\

$\beta$ & $2\sigma^{2}$ & $\rho$
& 0&37 (0.07) & 0&35 (0.11)
& -0&33 (0.09) & -0&34 (0.11)
& 0&38 (0.10) & 0&36 (0.10)\\

$\beta$ & $2\sigma^{2}$ & $2\rho$
& 0&36 (0.10) & 0&35 (0.12)
& -0&33 (0.11) & -0&33 (0.12)
& 0&36 (0.11) & 0&35 (0.14)\\

$2\beta$ & $\sigma^{2}$ & $\rho$
& 0&72 (0.08) & 0&67 (0.09)$^{\dagger}$ 
& -0&65 (0.13) & -0&67 (0.12)
& 0&76 (0.11) & 0&70 (0.14)\\

$2\beta$ & $\sigma^{2}$ & $2\rho$
& 0&72 (0.10) & 0&68 (0.11)
& -0&66 (0.11) & -0&66 (0.12)
& 0&75 (0.09) & 0&71 (0.14)\\

$2\beta$ & $2\sigma^{2}$ & $\rho$
& 0&72 (0.09) & 0&63 (0.12)$^{\dagger}$ 
& -0&64 (0.14) & -0&65 (0.15)
& 0&74 (0.13) & 0&62 (0.15)$^{\dagger}$ \\

$2\beta$ & $2\sigma^{2}$ & $2\rho$
& 0&71 (0.10) & 0&66 (0.11)$^{\dagger}$ 
& -0&65 (0.12) & -0&66 (0.14)
& 0&74 (0.12) & 0&68 (0.15)\\
\hline
\end{tabular}
\end{minipage}

\vspace{0.3cm}
{\footnotesize\raggedright
\hspace{1.4em}$\ast$ indicates that the interquartile interval does not include the true value of the  regression coefficient.\par
}
\end{figure}

\begin{figure}[H]
\centering
\includegraphics[width = 5.4in, height = 6in]{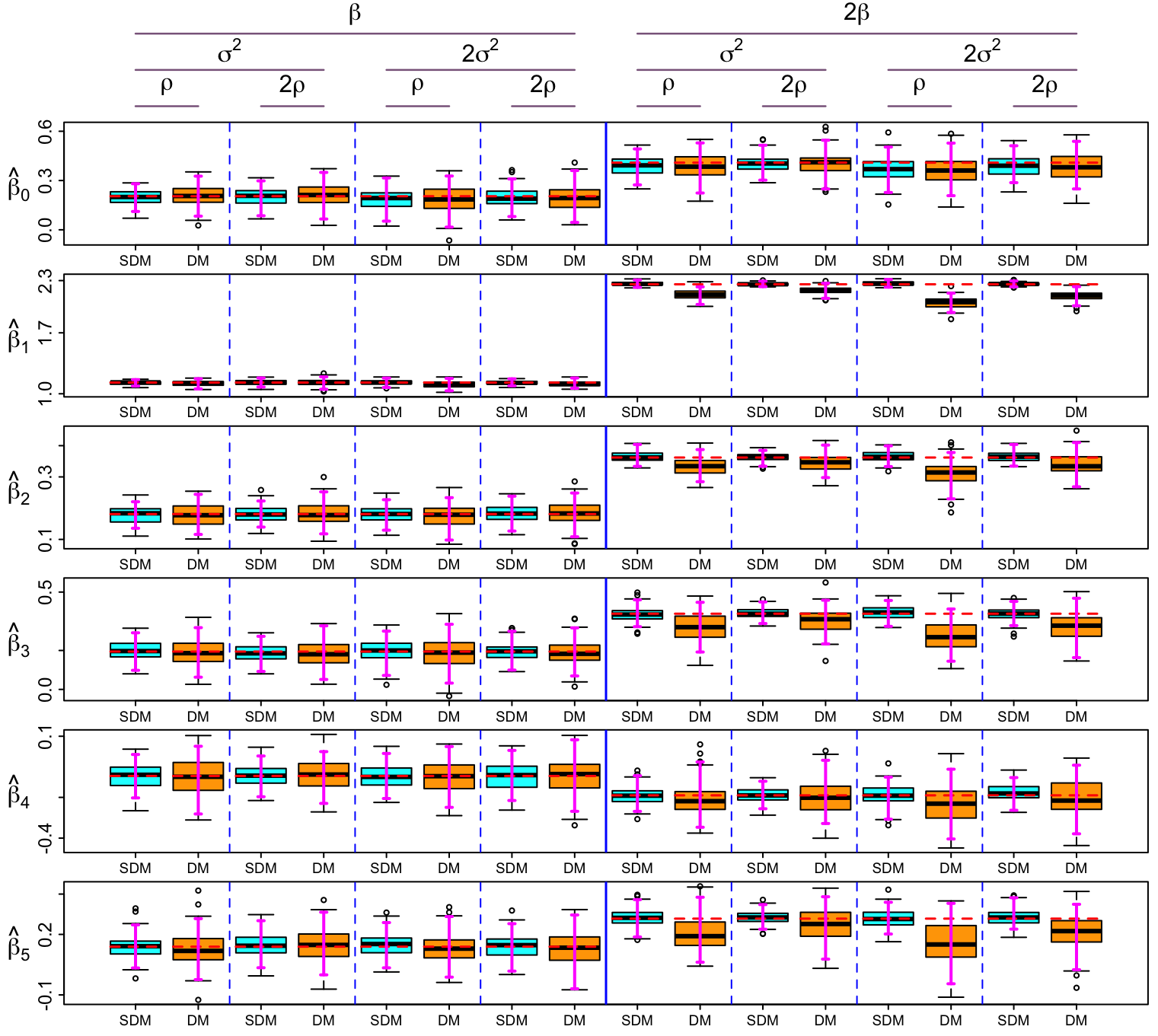}
\caption{Distributions of the estimated regression parameters for taxon 6 $(j = 6)$ under the SDM mixed-effects and DM models  across the simulation scenarios. }
\label{fig:Regressionpar6} 
\end{figure}

Figure~\ref{fig:Regressionpar6} presents the box plots of the estimated regression parameters for taxon 6 ($j = 6$) under the SDM mixed-effects and DM models, while Table~\ref{tab:IQRTaxon6} summarizes the corresponding parameter estimates. The interquartile ranges indicate that the SDM mixed-effects model exhibits a smaller midspread than the DM model in 100\% of the scenarios.

\begin{figure}[H]
\centering
\begin{minipage}{5.5in}
\centering
\captionof{table}{Medians and IQRs of the regression parameter estimates for  taxon 6 ($j=6$)  obtained from the SDM mixed-effects  and DM models across the simulation scenarios. For each model, the table reports the results as median (IQR).}
\label{tab:IQRTaxon6}
\begin{tabular}{p{0.1in}p{0.1in}p{0.1in}|r@{.}lr@{.}l|r@{.}lr@{.}l|r@{.}lr@{.}l}
\multicolumn{3}{c|}{\multirow{2}{*}{\makecell[c]{Scenario}}}
& \multicolumn{4}{c}{$\hat{\beta}_{0}$}
& \multicolumn{4}{c}{$\hat{\beta}_{1}$}
& \multicolumn{4}{c}{$\hat{\beta}_{2}$}\\
\cline{4-15}
\multicolumn{3}{c|}{}
& \multicolumn{2}{c}{SDM} & \multicolumn{2}{c|}{DM}
& \multicolumn{2}{c}{SDM} & \multicolumn{2}{c|}{DM}
& \multicolumn{2}{c}{SDM} & \multicolumn{2}{c}{DM}\\
\hline
$\beta$ & $\sigma^{2}$ & $\rho$
& 0&20 (0.06) & 0&21 (0.08)
& 1&13 (0.03) & 1&12 (0.04)
& 0&18 (0.04) & 0&18 (0.06)\\

$\beta$ & $\sigma^{2}$ & $2\rho$
& 0&21 (0.07) & 0&21 (0.09)
& 1&13 (0.04) & 1&13 (0.05)
& 0&18 (0.04) & 0&18 (0.05)\\

$\beta$ & $2\sigma^{2}$ & $\rho$
& 0&19 (0.08) & 0&19 (0.12)
& 1&13 (0.03) & 1&11 (0.05)
& 0&18 (0.04) & 0&18 (0.05)\\

$\beta$ & $2\sigma^{2}$ & $2\rho$
& 0&19 (0.08) & 0&19 (0.11)
& 1&13 (0.03) & 1&11 (0.04)
& 0&18 (0.04) & 0&18 (0.05)\\

$2\beta$ & $\sigma^{2}$ & $\rho$
& 0&39 (0.08) & 0&38 (0.11)
& 2&26 (0.03) & 2&14 (0.08)$^{\dagger}$ 
& 0&36 (0.02) & 0&33 (0.04)$^{\dagger}$ \\

$2\beta$ & $\sigma^{2}$ & $2\rho$
& 0&40 (0.06) & 0&41 (0.08)
& 2&26 (0.02) & 2&19 (0.05)$^{\dagger}$ 
& 0&37 (0.02) & 0&35 (0.04)\\

$2\beta$ & $2\sigma^{2}$ & $\rho$
& 0&37 (0.09) & 0&36 (0.11)
& 2&26 (0.03) & 2&05 (0.09)$^{\dagger}$ 
& 0&36 (0.02) & 0&31 (0.05)$^{\dagger}$ \\

$2\beta$ & $2\sigma^{2}$ & $2\rho$
& 0&39 (0.09) & 0&38 (0.12)
& 2&26 (0.02) & 2&13 (0.06)$^{\dagger}$ 
& 0&36 (0.02) & 0&33 (0.04)\\
\hline
\end{tabular}

\vspace{0.5em}

\begin{tabular}{p{0.1in}p{0.1in}p{0.1in}|r@{.}lr@{.}l|r@{.}lr@{.}l|r@{.}lr@{.}l}
\multicolumn{3}{c|}{\multirow{2}{*}{\makecell[c]{Scenario}}}
& \multicolumn{4}{c}{$\hat{\beta}_{3}$}
& \multicolumn{4}{c}{$\hat{\beta}_{4}$}
& \multicolumn{4}{c}{$\hat{\beta}_{5}$}\\
\cline{4-15}
\multicolumn{3}{c|}{}
& \multicolumn{2}{c}{SDM} & \multicolumn{2}{c|}{DM}
& \multicolumn{2}{c}{SDM} & \multicolumn{2}{c|}{DM}
& \multicolumn{2}{c}{SDM} & \multicolumn{2}{c}{DM}\\
\hline
$\beta$ & $\sigma^{2}$ & $\rho$
& 0&20 (0.07) & 0&19 (0.09)
& -0&09 (0.09) & -0&10 (0.14)
& 0&14 (0.06) & 0&12 (0.10)\\

$\beta$ & $\sigma^{2}$ & $2\rho$
& 0&19 (0.06) & 0&18 (0.09)
& -0&09 (0.07) & -0&09 (0.11)
& 0&14 (0.08) & 0&15 (0.11)\\

$\beta$ & $2\sigma^{2}$ & $\rho$
& 0&20 (0.07) & 0&19 (0.11)
& -0&10 (0.08) & -0&10 (0.12)
& 0&15 (0.07) & 0&12 (0.09)\\

$\beta$ & $2\sigma^{2}$ & $2\rho$
& 0&20 (0.05) & 0&18 (0.08)
& -0&09 (0.10) & -0&09 (0.12)
& 0&15 (0.08) & 0&13 (0.12)\\

$2\beta$ & $\sigma^{2}$ & $\rho$
& 0&39 (0.04) & 0&32 (0.11)$^{\dagger}$ 
& -0&19 (0.05) & -0&22 (0.09)
& 0&28 (0.05) & 0&19 (0.12)$^{\dagger}$ \\

$2\beta$ & $\sigma^{2}$ & $2\rho$
& 0&39 (0.03) & 0&36 (0.08)
& -0&19 (0.05) & -0&20 (0.11)
& 0&28 (0.04) & 0&25 (0.12)\\

$2\beta$ & $2\sigma^{2}$ & $\rho$
& 0&40 (0.05) & 0&27 (0.11)$^{\dagger}$ 
& -0&19 (0.06) & -0&23 (0.13)
& 0&28 (0.06) & 0&15 (0.16)$^{\dagger}$ \\

$2\beta$ & $2\sigma^{2}$ & $2\rho$
& 0&39 (0.04) & 0&33 (0.09)$^{\dagger}$ 
& -0&18 (0.06) & -0&22 (0.13)
& 0&28 (0.05) & 0&22 (0.11)$^{\dagger}$ \\
\hline
\end{tabular}
\end{minipage}

\vspace{0.3cm}
{\footnotesize\raggedright
\hspace{1.4em}$\ast$ indicates that the interquartile interval does not include the true value of the regression coefficient.\par
}
\end{figure}

The box plots in Figure~\ref{fig:Regressionpar7} show the distributions of the estimated regression parameters for taxon 7 $(j = 7)$ obtained from the SDM mixed-effects and DM models. In general, the box plots in the figure and the results in Table \ref{tab:IQRTaxon7} show that the regression parameter estimates for taxon 7 $(j = 7)$ from the DM model have wider confidence intervals and larger interquartile ranges. The interquartile ranges indicate that the SDM mixed model has a smaller midspread in 100\% of the scenarios compared to the DM model.

\begin{figure}[H]
\centering
\includegraphics[width = 5.4in, height = 6in]{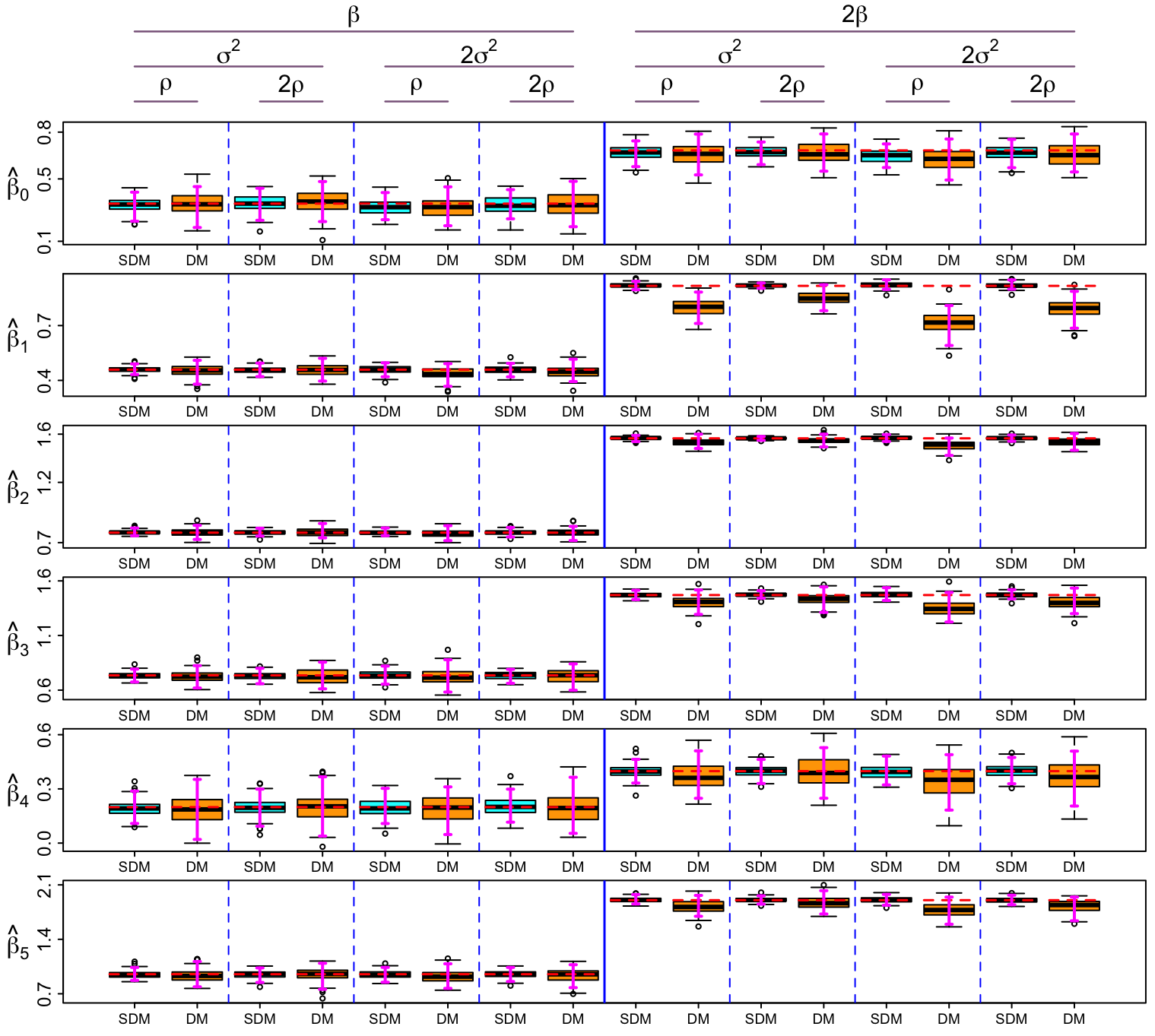}
\caption{Distributions of the estimated regression parameters for taxon 7 $(j = 7)$ under the SDM mixed-effects and DM models across simulation scenarios.}
\label{fig:Regressionpar7}
\end{figure}
\begin{figure}[H]
\centering
\begin{minipage}{5.5in}
\centering
\captionof{table}{Medians and IQRs of the regression parameter estimates for taxon 7 ($j=7$)  obtained from the SDM mixed-effects and DM models across the simulation scenarios.  For each model, the table reports the results as median (IQR).}
\label{tab:IQRTaxon7}
\begin{tabular}{p{0.1in}p{0.1in}p{0.1in}|r@{.}lr@{.}l|r@{.}lr@{.}l|r@{.}lr@{.}l}
\multicolumn{3}{c|}{\multirow{2}{*}{\makecell[c]{Scenario}}}
& \multicolumn{4}{c}{$\hat{\beta}_{0}$}
& \multicolumn{4}{c}{$\hat{\beta}_{1}$}
& \multicolumn{4}{c}{$\hat{\beta}_{2}$}\\
\cline{4-15}
\multicolumn{3}{c|}{}
& \multicolumn{2}{c}{SDM} & \multicolumn{2}{c|}{DM}
& \multicolumn{2}{c}{SDM} & \multicolumn{2}{c|}{DM}
& \multicolumn{2}{c}{SDM} & \multicolumn{2}{c}{DM}\\
\hline
$\beta$ & $\sigma^{2}$ & $\rho$
& 0&34 (0.06) & 0&34 (0.10)
& 0&46 (0.02) & 0&45 (0.04)
& 0&78 (0.02) & 0&78 (0.04)\\

$\beta$ & $\sigma^{2}$ & $2\rho$
& 0&34 (0.07) & 0&36 (0.10)
& 0&46 (0.02) & 0&46 (0.05)
& 0&78 (0.02) & 0&79 (0.05)\\

$\beta$ & $2\sigma^{2}$ & $\rho$
& 0&32 (0.07) & 0&32 (0.09)
& 0&46 (0.03) & 0&44 (0.04)
& 0&78 (0.02) & 0&78 (0.04)\\

$\beta$ & $2\sigma^{2}$ & $2\rho$
& 0&33 (0.08) & 0&33 (0.12)
& 0&46 (0.03) & 0&45 (0.04)
& 0&78 (0.02) & 0&78 (0.04)\\

$2\beta$ & $\sigma^{2}$ & $\rho$
& 0&67 (0.06) & 0&66 (0.10)
& 0&92 (0.01) & 0&80 (0.07)$^{\dagger}$ 
& 1&57 (0.01) & 1&53 (0.04)$^{\dagger}$ \\

$2\beta$ & $\sigma^{2}$ & $2\rho$
& 0&67 (0.05) & 0&66 (0.10)
& 0&92 (0.01) & 0&85 (0.05)$^{\dagger}$ 
& 1&57 (0.01) & 1&55 (0.03)$^{\dagger}$ \\

$2\beta$ & $2\sigma^{2}$ & $\rho$
& 0&65 (0.07)$^{\dagger}$ & 0&63 (0.10)$^{\dagger}$ 
& 0&92 (0.02) & 0&72 (0.08)$^{\dagger}$ 
& 1&57 (0.02) & 1&51 (0.05)$^{\dagger}$ \\

$2\beta$ & $2\sigma^{2}$ & $2\rho$
& 0&67 (0.06) & 0&65 (0.12)
& 0&92 (0.02) & 0&80 (0.06)$^{\dagger}$ 
& 1&57 (0.02) & 1&54 (0.05)$^{\dagger}$ \\
\hline
\end{tabular}

\vspace{0.5em}

\begin{tabular}{p{0.1in}p{0.1in}p{0.1in}|r@{.}lr@{.}l|r@{.}lr@{.}l|r@{.}lr@{.}l}
\multicolumn{3}{c|}{\multirow{2}{*}{\makecell[c]{Scenario}}}
& \multicolumn{4}{c}{$\hat{\beta}_{3}$}
& \multicolumn{4}{c}{$\hat{\beta}_{4}$}
& \multicolumn{4}{c}{$\hat{\beta}_{5}$}\\
\cline{4-15}
\multicolumn{3}{c|}{}
& \multicolumn{2}{c}{SDM} & \multicolumn{2}{c|}{DM}
& \multicolumn{2}{c}{SDM} & \multicolumn{2}{c|}{DM}
& \multicolumn{2}{c}{SDM} & \multicolumn{2}{c}{DM}\\
\hline
$\beta$ & $\sigma^{2}$ & $\rho$
& 0&73 (0.04) & 0&72 (0.07)
& 0&19 (0.05) & 0&19 (0.11)
& 0&95 (0.06) & 0&93 (0.10)\\

$\beta$ & $\sigma^{2}$ & $2\rho$
& 0&73 (0.04) & 0&72 (0.12)
& 0&20 (0.05) & 0&20 (0.10)
& 0&95 (0.06) & 0&96 (0.10)\\

$\beta$ & $2\sigma^{2}$ & $\rho$
& 0&73 (0.06) & 0&72 (0.09)
& 0&19 (0.07) & 0&20 (0.12)
& 0&95 (0.07) & 0&92 (0.11)\\

$\beta$ & $2\sigma^{2}$ & $2\rho$
& 0&74 (0.06) & 0&74 (0.10)
& 0&20 (0.07) & 0&19 (0.12)
& 0&96 (0.06) & 0&95 (0.12)\\

$2\beta$ & $\sigma^{2}$ & $\rho$
& 1&47 (0.03) & 1&41 (0.07)$^{\dagger}$ 
& 0&40 (0.04) & 0&36 (0.11)
& 1&91 (0.04) & 1&82 (0.12)$^{\dagger}$ \\

$2\beta$ & $\sigma^{2}$ & $2\rho$
& 1&47 (0.02) & 1&44 (0.06)$^{\dagger}$ 
& 0&40 (0.04) & 0&39 (0.13)
& 1&91 (0.03) & 1&87 (0.11)\\

$2\beta$ & $2\sigma^{2}$ & $\rho$
& 1&47 (0.04) & 1&34 (0.10)$^{\dagger}$ 
& 0&39 (0.05) & 0&35 (0.13)
& 1&90 (0.05) & 1&78 (0.13)$^{\dagger}$ \\

$2\beta$ & $2\sigma^{2}$ & $2\rho$
& 1&47 (0.03) & 1&40 (0.08)$^{\dagger}$ 
& 0&40 (0.05) & 0&37 (0.12)
& 1&90 (0.04) & 1&84 (0.11)$^{\dagger}$ \\
\hline
\end{tabular}
\end{minipage}

\vspace{0.3cm}
{\footnotesize\raggedright
\hspace{1.4em}$\ast$ indicates that the interquartile interval does not  include the true value of the regression coefficient.\par
}
\end{figure}

We have also investigated whether the proposed model is sensitive to sample size. To this end, we conducted a simulation study using sample sizes of 300, 500, 700, and 900.  \\

\begin{figure}[H]
\centering
\includegraphics[width = 5in, height = 6in]{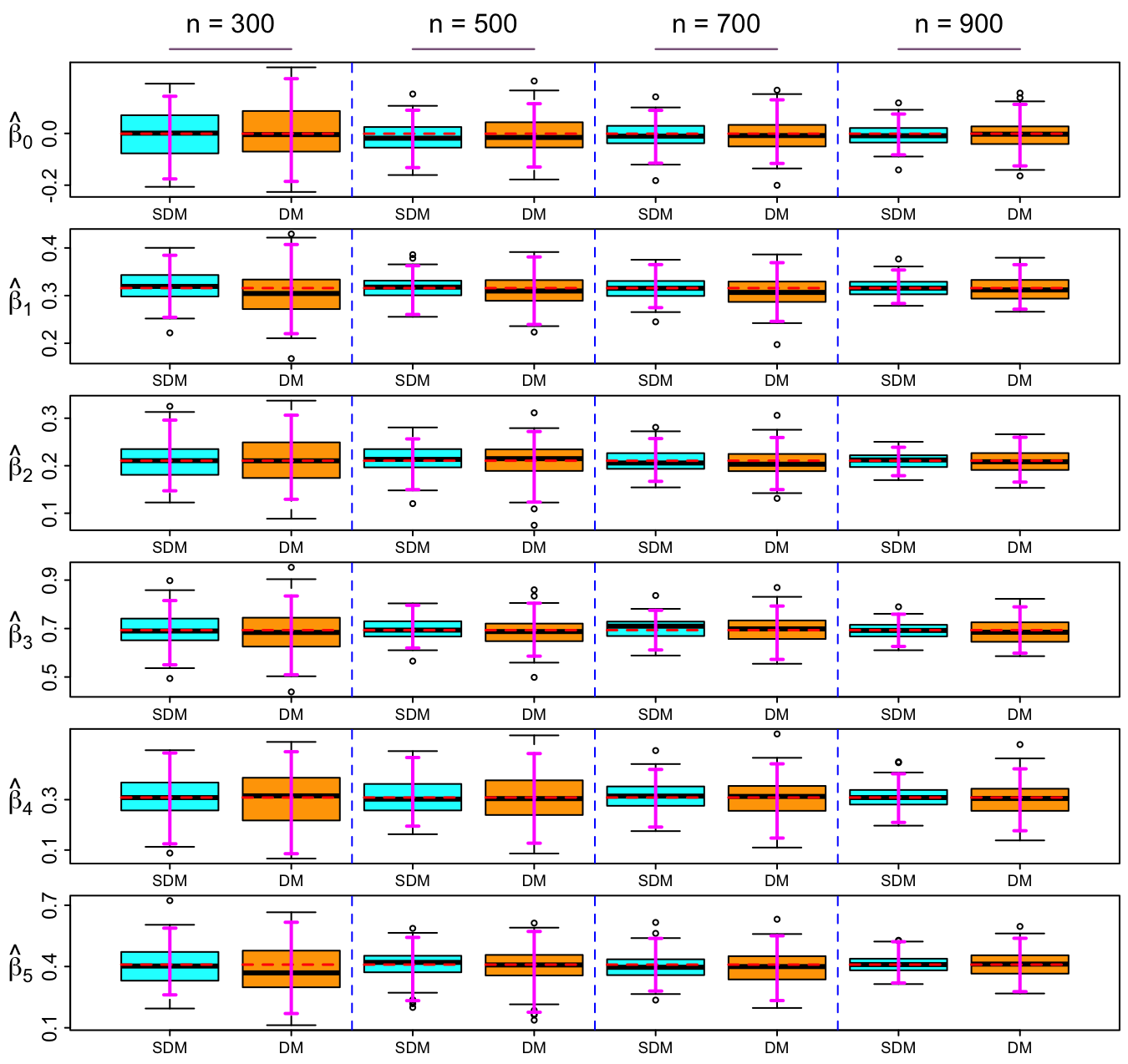}
\caption{Distributions of regression parameter estimates  for taxon 1 $(j = 1)$  under the SDM mixed-effects and DM models across four sample size simulation scenarios.}
\label{fig:RegressionparSamp1}
\end{figure}

Each box plot in Figure~\ref{fig:RegressionparSamp1}  shows the distribution of regression parameter estimates for taxon 1 $(j = 1)$ obtained from the SDM mixed-effects and DM models under the four sample size simulation scenarios.  Each box plot displays the distribution of the regression parameter estimates  across 100 simulated datasets. The first row block corresponds to the intercept term across the sample size simulation scenarios, while the remaining row blocks correspond to the other regression parameters. The columns, separated by dashed lines, represent four sample size simulation scenarios. Table~\ref{tab:IQRTaxonsampn1} displays the medians and IQRs of the estimated regression parameters  of both the SDM mixed model and the DM model for taxon 1 $(j = 1)$ across four the sample size simulation scenarios.

\begin{figure}[H]
\centering
\begin{minipage}{5.5in}
\centering
\captionof{table}{Medians and IQRs of the regression parameter estimates for taxon 1 $(j=1)$ obtained from the SDM mixed-effects and DM models under the sample size simulation scenarios. For each model, the table reports the results as median (IQR).}
\label{tab:IQRTaxonsampn1}

\begin{tabular}{c|cc|cc|cc}
\multirow{2}{*}{n}
& \multicolumn{2}{c}{$\hat{\beta}_0$}
& \multicolumn{2}{c}{$\hat{\beta}_1$}
& \multicolumn{2}{c}{$\hat{\beta}_2$} \\
\cline{2-7}
& SDM & DM & SDM & DM & SDM & DM \\
\hline
300 & 0.00 (0.15) & -0.00 (0.16) & 0.32 (0.04) & 0.30 (0.06) & 0.21 (0.05) & 0.21 (0.07) \\
500 & -0.02 (0.08) & -0.02 (0.10) & 0.32 (0.03) & 0.31 (0.04) & 0.21 (0.04) & 0.21 (0.04) \\
700 & -0.01 (0.07) & -0.01 (0.08) & 0.32 (0.03) & 0.31 (0.04) & 0.21 (0.03) & 0.20 (0.04) \\
900 & -0.01 (0.06) & -0.00 (0.07) & 0.32 (0.03) & 0.31 (0.04) & 0.21 (0.02) & 0.21 (0.04) \\
\hline
\end{tabular}

\vspace{0.5em}

\begin{tabular}{c|cc|cc|cc}
\multirow{2}{*}{n}
& \multicolumn{2}{c}{$\hat{\beta}_3$}
& \multicolumn{2}{c}{$\hat{\beta}_4$}
& \multicolumn{2}{c}{$\hat{\beta}_5$} \\
\cline{2-7}
& SDM & DM & SDM & DM & SDM & DM \\
\hline
300 & 0.69 (0.09) & 0.68 (0.12) & 0.31 (0.11) & 0.31 (0.16) & 0.40 (0.14) & 0.37 (0.18) \\
500 & 0.69 (0.06) & 0.69 (0.07) & 0.30 (0.10) & 0.30 (0.14) & 0.42 (0.08) & 0.41 (0.10) \\
700 & 0.71 (0.06) & 0.70 (0.08) & 0.31 (0.08) & 0.31 (0.10) & 0.40 (0.08) & 0.40 (0.11) \\
900 & 0.69 (0.05) & 0.68 (0.08) & 0.31 (0.06) & 0.30 (0.09) & 0.41 (0.06) & 0.41 (0.09) \\
\hline
\end{tabular}
\end{minipage}

\vspace{0.3cm}
{\footnotesize\raggedright
\hspace{3.5em}$\ast$ indicates that the interquartile interval does not include the true value of the regression coefficient.\par
}
\end{figure}

\begin{figure}[H]
\centering
\includegraphics[width = 5in, height = 6in]{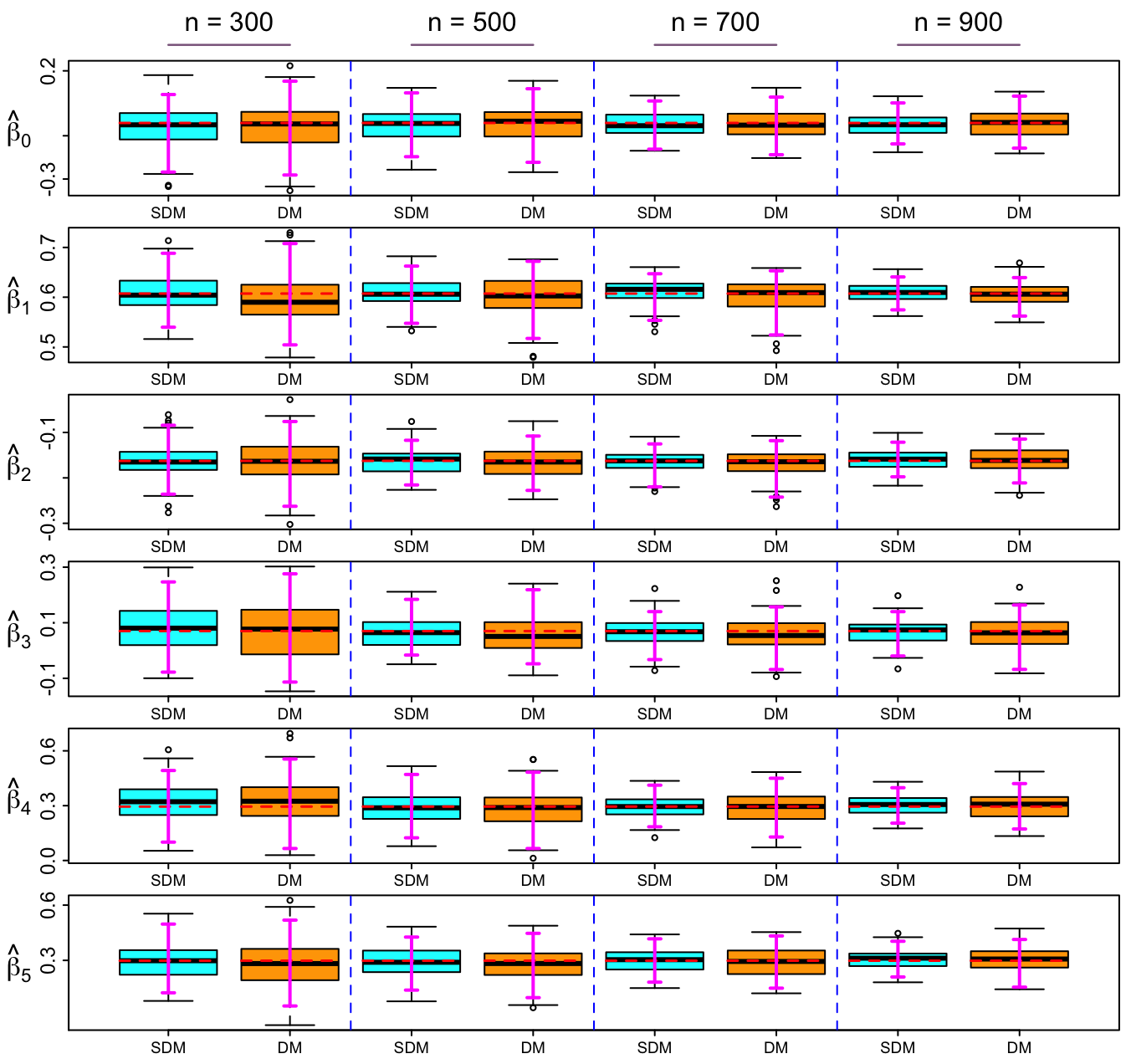}
\caption{Distributions of regression parameter estimates for taxon 2 $(j = 2)$  under the SDM mixed-effect and DM models  across the sample size simulation scenarios. }
\label{fig:RegressionparSamp2}
\end{figure}

Figure~\ref{fig:RegressionparSamp2} presents the distributions of the regression parameter estimates for taxon 2 ($j = 2$) obtained from the SDM mixed-effects and DM models across the sample size simulation scenarios. Table~\ref{tab:IQRTaxonsampn2} presents the medians and IQRs of the regression parameter estimates for taxon 2 $(j = 2)$, comparing the SDM mixed-effects and DM models across the sample size simulation scenarios.

\begin{figure}[H]
\centering
\begin{minipage}{5.5in}
\centering
\captionof{table}{Medians and IQRs of the regression parameter estimates for taxon 2 $(j=2)$ under the SDM mixed-effects and DM models across the sample size simulation scenarios. For each model, the table reports the results as median (IQR).}
\label{tab:IQRTaxonsampn2}

\begin{tabular}{c|cc|cc|cc}
\multirow{2}{*}{n}
& \multicolumn{2}{c}{$\hat{\beta}_0$}
& \multicolumn{2}{c}{$\hat{\beta}_1$}
& \multicolumn{2}{c}{$\hat{\beta}_2$} \\
\cline{2-7}
& SDM & DM & SDM & DM & SDM & DM \\
\hline
300 & -0.05 (0.12) & -0.05 (0.14) & 0.60 (0.05) & 0.59 (0.06) & -0.17 (0.04) & -0.16 (0.06) \\
500 & -0.04 (0.10) & -0.03 (0.11) & 0.61 (0.04) & 0.60 (0.05) & -0.16 (0.04) & -0.17 (0.05) \\
700 & -0.05 (0.08) & -0.05 (0.09) & 0.62 (0.03) & 0.61 (0.04) & -0.16 (0.03) & -0.16 (0.04) \\
900 & -0.05 (0.07) & -0.04 (0.10) & 0.61 (0.03) & 0.61 (0.03) & -0.16 (0.03) & -0.16 (0.04) \\
\hline
\end{tabular}

\vspace{0.5em}

\begin{tabular}{c|cc|cc|cc}
\multirow{2}{*}{n}
& \multicolumn{2}{c}{$\hat{\beta}_3$}
& \multicolumn{2}{c}{$\hat{\beta}_4$}
& \multicolumn{2}{c}{$\hat{\beta}_5$} \\
\cline{2-7}
& SDM & DM & SDM & DM & SDM & DM \\
\hline
300 & 0.08 (0.12) & 0.08 (0.16) & 0.32 (0.14) & 0.32 (0.15) & 0.30 (0.13) & 0.28 (0.17) \\
500 & 0.06 (0.08) & 0.05 (0.09) & 0.29 (0.12) & 0.29 (0.13) & 0.29 (0.12) & 0.28 (0.12) \\
700 & 0.07 (0.06) & 0.05 (0.08) & 0.30 (0.08) & 0.30 (0.12) & 0.30 (0.09) & 0.29 (0.13) \\
900 & 0.07 (0.06) & 0.06 (0.08) & 0.31 (0.08) & 0.31 (0.11) & 0.31 (0.07) & 0.31 (0.09) \\
\hline
\end{tabular}
\end{minipage}

\vspace{0.3cm}
{\footnotesize\raggedright
\hspace{3.5em}$\ast$ indicates  that the interquartile interval does not include the true value of the regression coefficient.\par
}
\end{figure}

\begin{figure}[H]
\centering
\includegraphics[width = 5in, height = 6in]{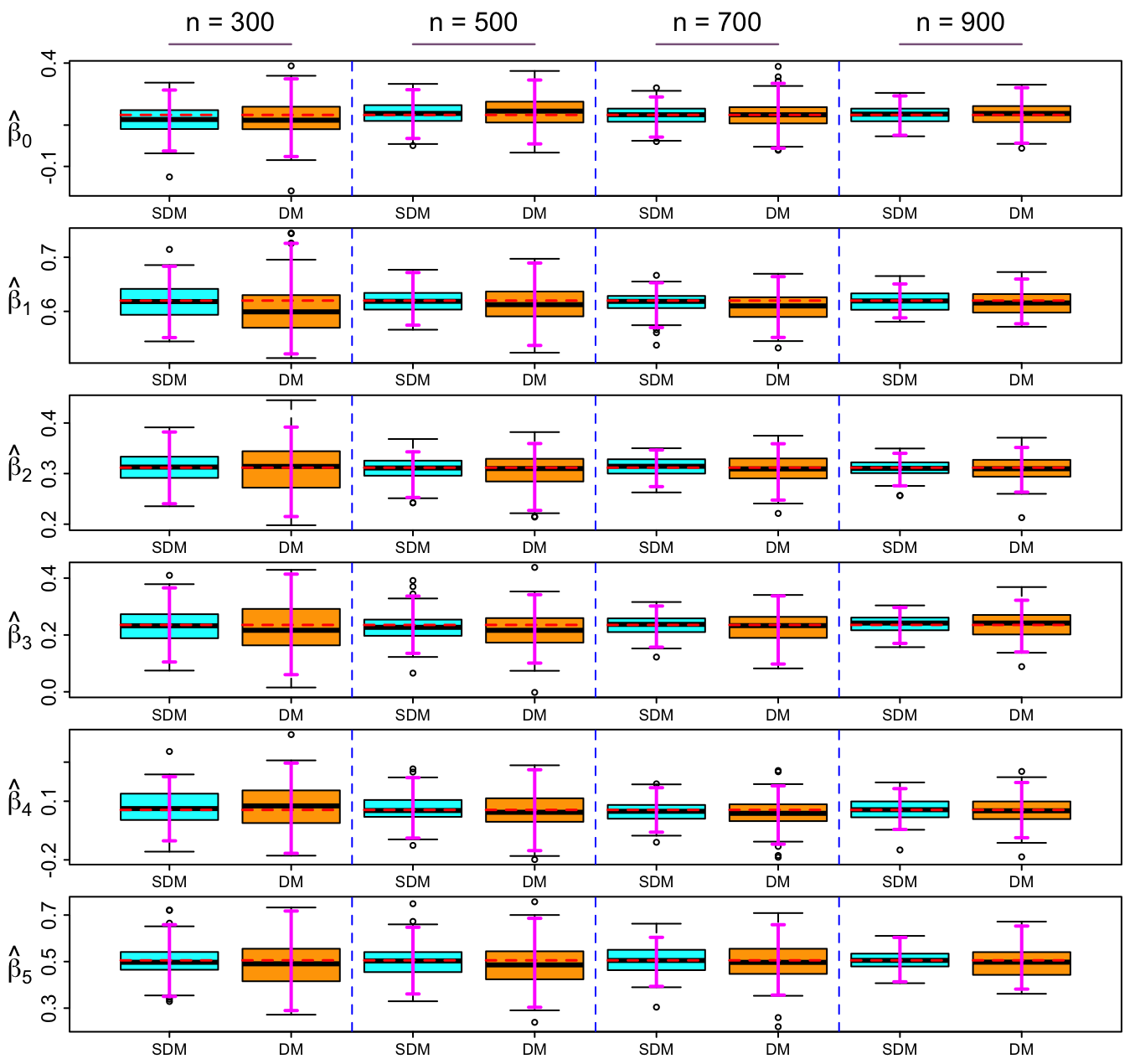}
\caption{Distributions of the regression parameter estimates for taxon 3 $(j = 3)$ under the SDM mixed-effects and DM models  across the sample size simulation scenarios. }
\label{fig:RegressionparSamp3}
\end{figure}

Figure~\ref{fig:RegressionparSamp3} illustrates the distributions of the regression parameter estimates for taxon 3 $(j = 3)$ under the SDM mixed-effects  and DM models across the sample size simulation scenarios. Table~\ref{tab:IQRTaxonsampn3} shows the medians and IQRs of the regression parameter estimates for taxon 3 $(j = 3)$, comparing results from the SDM mixed-effects and DM models across the sample size simulation scenarios.

\begin{figure}[H]
\centering
\begin{minipage}{5.5in}
\centering
\captionof{table}{Medians and IQRs of the regression parameter estimates for taxon 3 $(j=3)$ under the SDM mixed-effects and DM models across the sample size simulation scenarios. For each model, the table reports the results as median (IQR).}
\label{tab:IQRTaxonsampn3}

\begin{tabular}{c|cc|cc|cc}
\multirow{2}{*}{n}
& \multicolumn{2}{c}{$\hat{\beta}_0$}
& \multicolumn{2}{c}{$\hat{\beta}_1$}
& \multicolumn{2}{c}{$\hat{\beta}_2$} \\
\cline{2-7}
& SDM & DM & SDM & DM & SDM & DM \\
\hline
300 & 0.13 (0.09) & 0.12 (0.11) & 0.62 (0.05) & 0.60 (0.06) & 0.31 (0.04) & 0.31 (0.07) \\
500 & 0.16 (0.08) & 0.17 (0.10) & 0.62 (0.03) & 0.61 (0.04) & 0.31 (0.03) & 0.31 (0.04) \\
700 & 0.15 (0.06) & 0.15 (0.08) & 0.62 (0.02) & 0.61 (0.04) & 0.31 (0.03) & 0.31 (0.04) \\
900 & 0.15 (0.06) & 0.16 (0.08) & 0.62 (0.03) & 0.62 (0.03) & 0.31 (0.02) & 0.31 (0.03) \\
\hline
\end{tabular}

\vspace{0.5em}

\begin{tabular}{c|cc|cc|cc}
\multirow{2}{*}{n}
& \multicolumn{2}{c}{$\hat{\beta}_3$}
& \multicolumn{2}{c}{$\hat{\beta}_4$}
& \multicolumn{2}{c}{$\hat{\beta}_5$} \\
\cline{2-7}
& SDM & DM & SDM & DM & SDM & DM \\
\hline
300 & 0.23 (0.08) & 0.22 (0.13) & 0.06 (0.13) & 0.08 (0.17) & 0.50 (0.08) & 0.49 (0.14) \\
500 & 0.23 (0.06) & 0.22 (0.09) & 0.05 (0.09) & 0.04 (0.12) & 0.50 (0.08) & 0.49 (0.12) \\
700 & 0.24 (0.05) & 0.23 (0.07) & 0.05 (0.07) & 0.04 (0.09) & 0.50 (0.09) & 0.50 (0.11) \\
900 & 0.24 (0.04) & 0.24 (0.07) & 0.06 (0.08) & 0.05 (0.09) & 0.51 (0.05) & 0.50 (0.10) \\
\hline
\end{tabular}
\end{minipage}

\vspace{0.3cm}
{\footnotesize\raggedright
\hspace{3.5em}$\ast$  indicates that the interquartile interval does not include the true value of the regression coefficient.\par
}
\end{figure}

\begin{figure}[H]
\centering
\includegraphics[width = 5in, height = 6in]{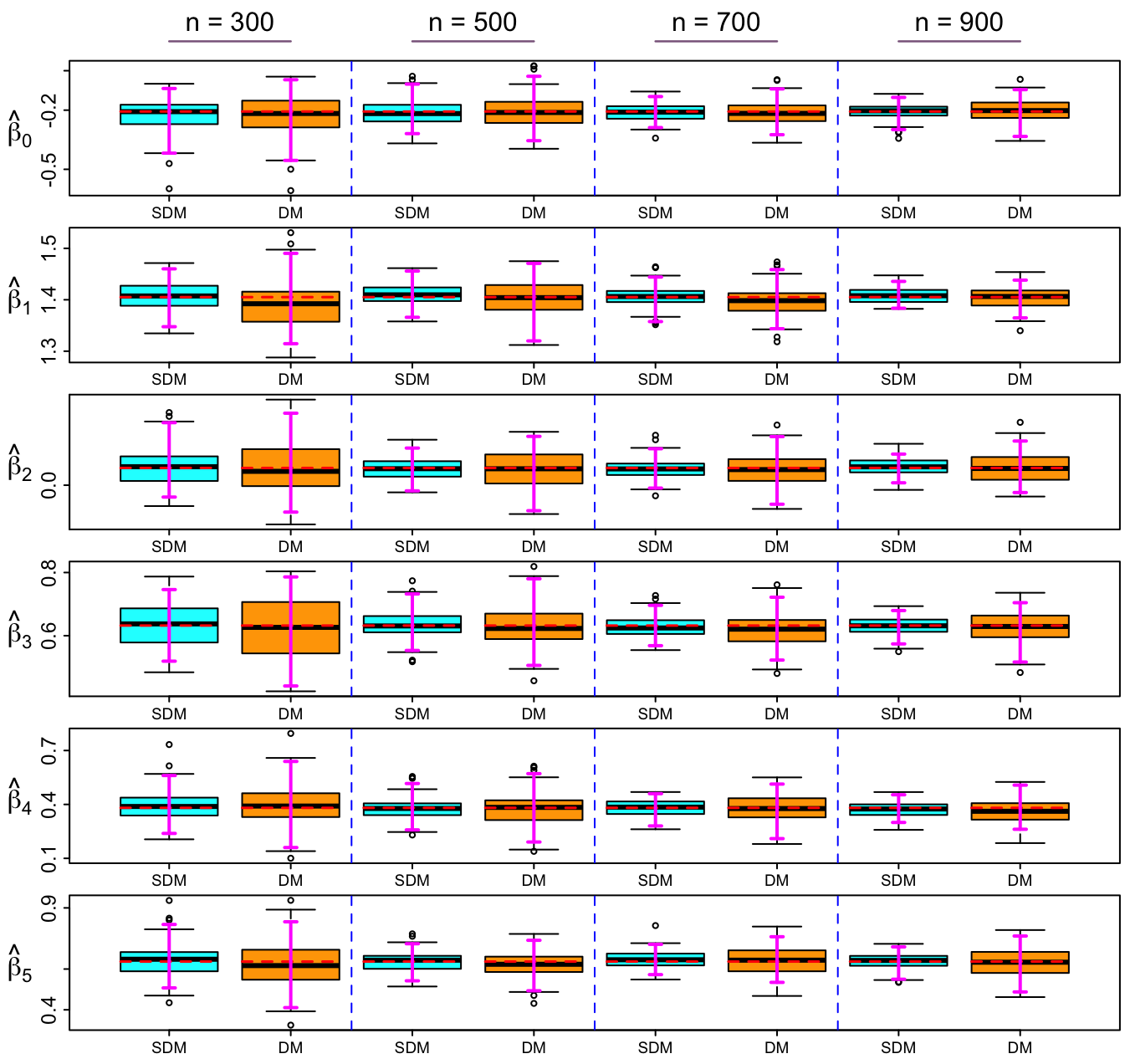}
\caption{Distributions of the regression parameter estimates for taxon 4 $(j = 4)$  obtained from the SDM mixed-effects and DM models across the sample size simulation scenarios. }
\label{fig:RegressionparSamp4}
\end{figure}

Figure~\ref{fig:RegressionparSamp4} displays the distributions of the regression parameter estimates for taxon 4 $(j = 4)$ under the SDM mixed-effects and DM models across the sample size simulation scenarios. Table~\ref{tab:IQRTaxonsampn4}  presents the medians and IQRs of the regression parameter estimates for taxon 4 $(j = 4)$, comparing the SDM mixed-effects and DM models  across the sample size simulation scenarios.

\begin{figure}[H]
\centering
\begin{minipage}{5.5in}
\centering
\captionof{table}{Medians and IQRs of the regression parameter estimates for taxon 4 $(j=4)$ under the SDM mixed-effects and DM models across the sample sizes simulation scenarios. For each model, the table reports the results as median (IQR).}
\label{tab:IQRTaxonsampn4}

\begin{tabular}{c|cc|cc|cc}
\multirow{2}{*}{n}
& \multicolumn{2}{c}{$\hat{\beta}_0$}
& \multicolumn{2}{c}{$\hat{\beta}_1$}
& \multicolumn{2}{c}{$\hat{\beta}_2$} \\
\cline{2-7}
& SDM & DM & SDM & DM & SDM & DM \\
\hline
300 & -0.21 (0.10) & -0.22 (0.13) & 1.41 (0.04) & 1.39 (0.06) & 0.03 (0.04) & 0.02 (0.07) \\
500 & -0.22 (0.08) & -0.21 (0.11) & 1.41 (0.03) & 1.40 (0.05) & 0.03 (0.03) & 0.03 (0.05) \\
700 & -0.21 (0.06) & -0.22 (0.08) & 1.41 (0.02) & 1.40 (0.03) & 0.03 (0.02) & 0.03 (0.04) \\
900 & -0.20 (0.04) & -0.20 (0.08) & 1.41 (0.02) & 1.41 (0.03) & 0.03 (0.02) & 0.03 (0.04) \\
\hline
\end{tabular}

\vspace{0.5em}

\begin{tabular}{c|cc|cc|cc}
\multirow{2}{*}{n}
& \multicolumn{2}{c}{$\hat{\beta}_3$}
& \multicolumn{2}{c}{$\hat{\beta}_4$}
& \multicolumn{2}{c}{$\hat{\beta}_5$} \\
\cline{2-7}
& SDM & DM & SDM & DM & SDM & DM \\
\hline
300 & 0.64 (0.11) & 0.63 (0.16) & 0.39 (0.10) & 0.39 (0.13) & 0.65 (0.09) & 0.62 (0.15) \\
500 & 0.63 (0.05) & 0.62 (0.08) & 0.38 (0.07) & 0.38 (0.11) & 0.64 (0.06) & 0.62 (0.07) \\
700 & 0.62 (0.04) & 0.62 (0.07) & 0.38 (0.07) & 0.38 (0.10) & 0.65 (0.06) & 0.64 (0.10) \\
900 & 0.63 (0.04) & 0.63 (0.07) & 0.37 (0.06) & 0.36 (0.09) & 0.64 (0.05) & 0.63 (0.10) \\
\hline
\end{tabular}
\end{minipage}

\vspace{0.3cm}
{\footnotesize\raggedright
\hspace{3.5em}$\ast$ indicates that the interquartile interval does not include the true value of the regression coefficient.\par
}
\end{figure}

\begin{figure}[H]
\centering
\includegraphics[width = 5in, height = 6in]{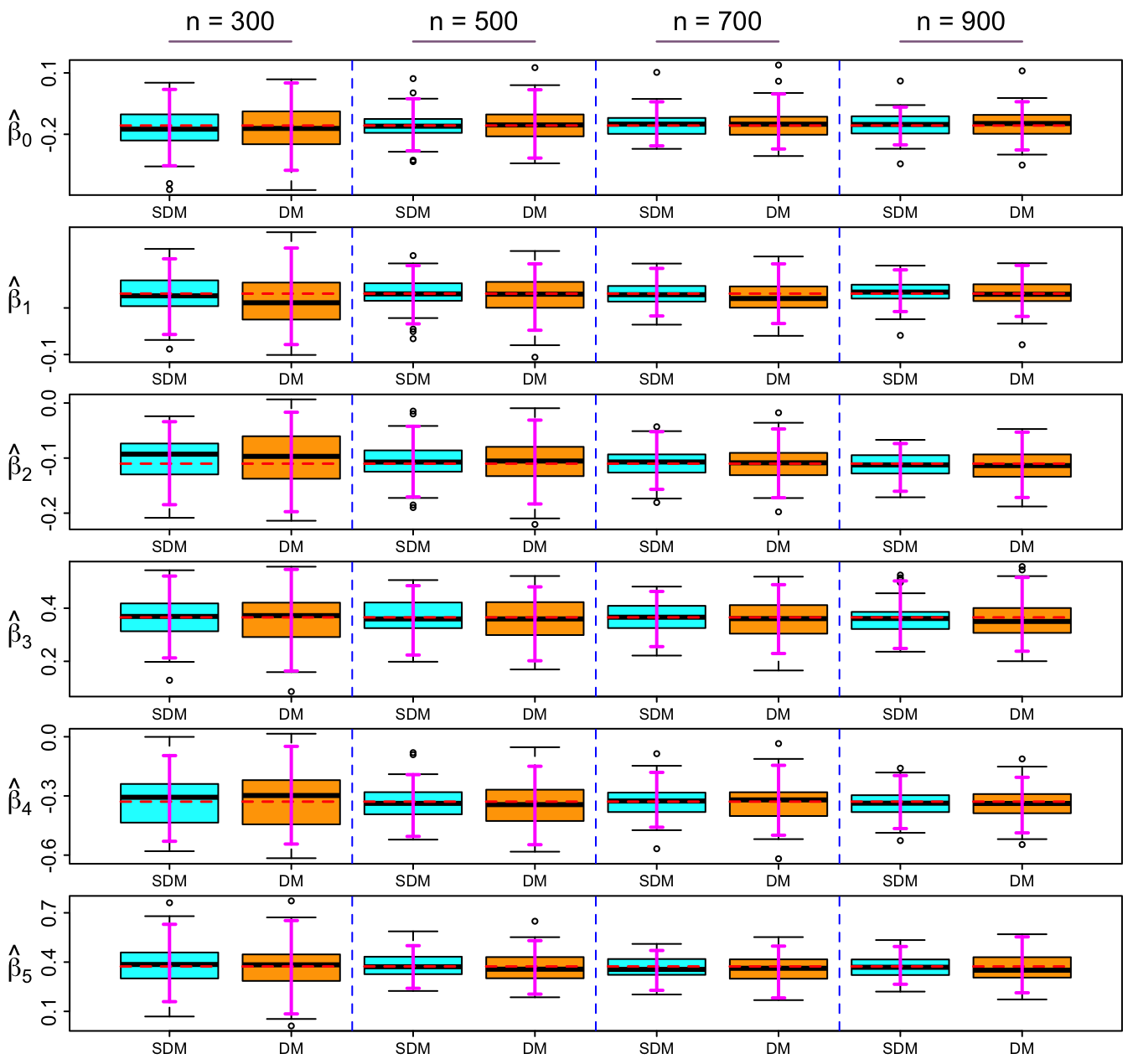}
\caption{Distributions of the regression parameter estimates for taxon 5 $(j = 5)$ under  the SDM mixed-effects and DM models across the sample size simulation scenarios. }
\label{fig:RegressionparSamp5}
\end{figure}

Figure~\ref{fig:RegressionparSamp5} shows the distributions of the regression parameter estimates for taxon 5 $(j = 5)$ obtained from the SDM mixed-effects and DM models across the sample size simulation scenarios. Table~\ref{tab:IQRTaxonsampn5}  shows the medians and IQRs of the regression parameter estimates for taxon 5 $(j \nobreak= \nobreak 5)$, comparing the SDM mixed-effects and DM models across the sample size simulation scenarios.

\begin{figure}[H]
\centering
\begin{minipage}{5.5in}
\centering
\captionof{table}{Medians and IQRs of the regression parameter estimates for taxon 5 $(j = 5)$ obtained from the SDM mixed-effects and DM models across the sample size simulation scenarios. For each model, the table reports the results as median (IQR).}
\label{tab:IQRTaxonsampn5}

\begin{tabular}{c|cc|cc|cc}
\multirow{2}{*}{n}
& \multicolumn{2}{c}{$\hat{\beta}_0$}
& \multicolumn{2}{c}{$\hat{\beta}_1$}
& \multicolumn{2}{c}{$\hat{\beta}_2$} \\
\cline{2-7}
& SDM & DM & SDM & DM & SDM & DM \\
\hline
300 & -0.17 (0.13) & -0.17 (0.16) & 0.03 (0.06) & 0.01 (0.08) & -0.09 (0.06) & -0.10 (0.08) \\
500 & -0.16 (0.07) & -0.15 (0.11) & 0.03 (0.04) & 0.03 (0.06) & -0.11 (0.04) & -0.11 (0.05) \\
700 & -0.15 (0.08) & -0.15 (0.09) & 0.03 (0.03) & 0.02 (0.05) & -0.11 (0.03) & -0.11 (0.04) \\
900 & -0.15 (0.08) & -0.15 (0.09) & 0.03 (0.03) & 0.03 (0.03) & -0.11 (0.03) & -0.11 (0.04) \\
\hline
\end{tabular}

\vspace{0.5em}

\begin{tabular}{c|cc|cc|cc}
\multirow{2}{*}{n}
& \multicolumn{2}{c}{$\hat{\beta}_3$}
& \multicolumn{2}{c}{$\hat{\beta}_4$}
& \multicolumn{2}{c}{$\hat{\beta}_5$} \\
\cline{2-7}
& SDM & DM & SDM & DM & SDM & DM \\
\hline
300 & 0.37 (0.10) & 0.37 (0.13) & -0.31 (0.19) & -0.30 (0.22) & 0.39 (0.16) & 0.38 (0.16) \\
500 & 0.36 (0.10) & 0.36 (0.12) & -0.34 (0.11) & -0.34 (0.16) & 0.37 (0.10) & 0.36 (0.13) \\
700 & 0.37 (0.08) & 0.36 (0.11) & -0.33 (0.10) & -0.32 (0.12) & 0.36 (0.10) & 0.36 (0.12) \\
900 & 0.36 (0.06) & 0.35 (0.09) & -0.34 (0.08) & -0.34 (0.10) & 0.37 (0.09) & 0.35 (0.12) \\
\hline
\end{tabular}
\end{minipage}

\vspace{0.3cm}
{\footnotesize\raggedright
\hspace{3.5em}$\ast$  indicates that the interquartile interval does not include the true value of the regression coefficient.\par
}
\end{figure}

\begin{figure}[H]
\centering
\includegraphics[width = 5in, height = 6in]{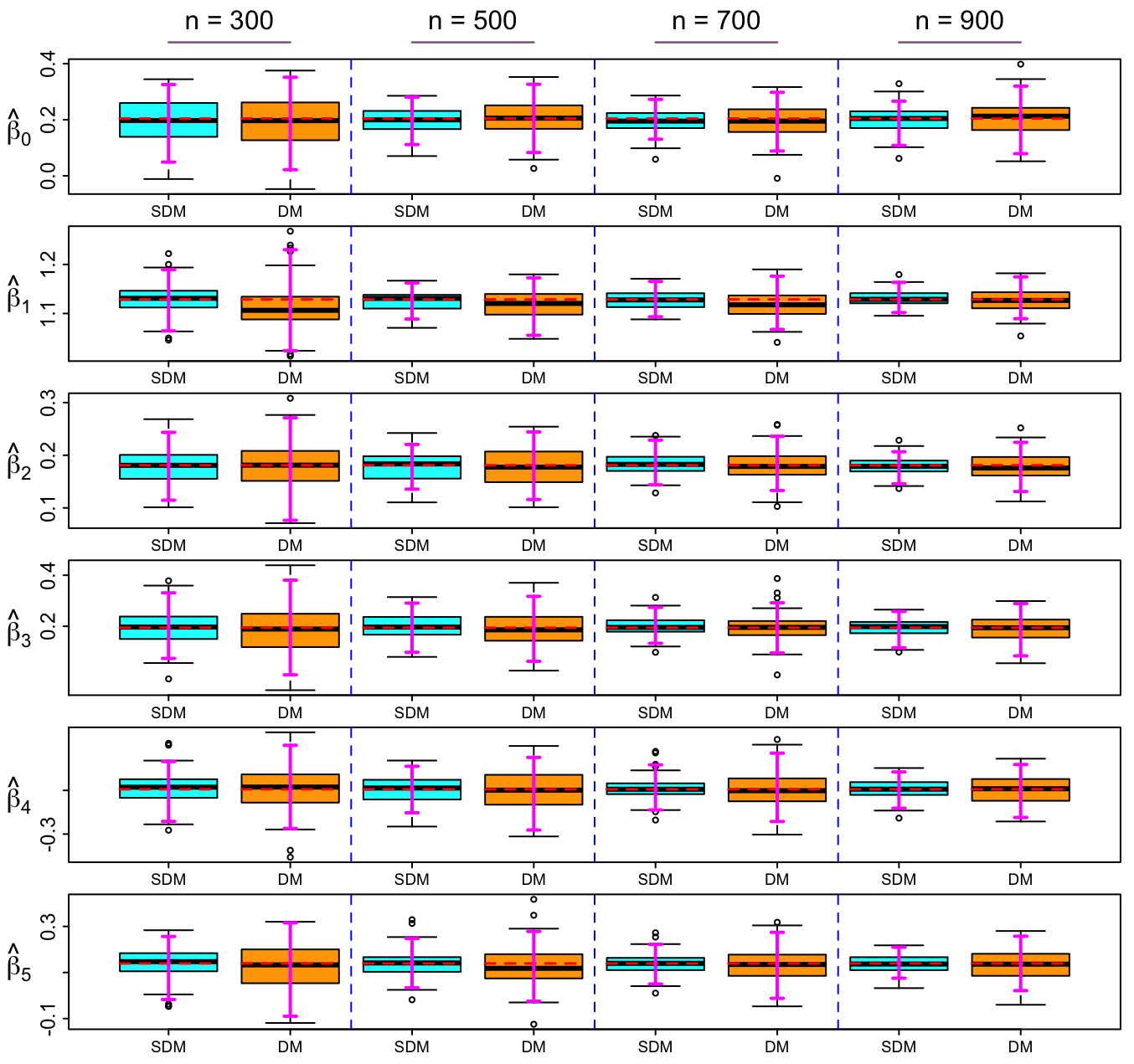}
\caption{Distributions of the regression parameter estimates for taxon 6 $(j = 6)$ under the SDM mixed-effects and DM models  across  the sample size simulation scenarios. }
\label{fig:RegressionparSamp6}
\end{figure}

Figure~\ref{fig:RegressionparSamp6} presents the distributions of the regression parameter estimates for taxon 6 $(j = 6)$ under the SDM mixed-effects and DM models across the sample size simulation scenarios. Table~\ref{tab:IQRTaxonsampn6} presents the medians and IQRs of the regression parameter estimates for taxon 6 $(j=6)$, comparing the SDM mixed-effects and DM models across the sample size simulation scenarios. 

\begin{figure}[H]
\centering
\begin{minipage}{5.5in}
\centering
\captionof{table}{Median and IQRs of the regression parameter estimates for taxon 6 $(j = 6)$ obtained from  the SDM mixed-effect and DM models over the sample size simulation scenarios.  For each model, the table reports the results as median (IQR).}
\label{tab:IQRTaxonsampn6}
\begin{tabular}{c|cc|cc|cc}
\multirow{2}{*}{n}
& \multicolumn{2}{c}{$\hat{\beta}_0$}
& \multicolumn{2}{c}{$\hat{\beta}_1$}
& \multicolumn{2}{c}{$\hat{\beta}_2$} \\
\cline{2-7}
& SDM & DM & SDM & DM & SDM & DM \\
\hline
300 & 0.20 (0.12) & 0.20 (0.13) & 1.13 (0.03) & 1.11 (0.05) & 0.18 (0.04) & 0.18 (0.06) \\
500 & 0.20 (0.06) & 0.21 (0.08) & 1.13 (0.03) & 1.12 (0.04) & 0.18 (0.04) & 0.18 (0.06) \\
700 & 0.20 (0.05) & 0.20 (0.08) & 1.13 (0.03) & 1.12 (0.04) & 0.18 (0.03) & 0.18 (0.03) \\
900 & 0.20 (0.06) & 0.21 (0.08) & 1.13 (0.02) & 1.13 (0.03) & 0.18 (0.02) & 0.18 (0.04) \\
\hline
\end{tabular}

\vspace{0.5em}

\begin{tabular}{c|cc|cc|cc}
\multirow{2}{*}{n}
& \multicolumn{2}{c}{$\hat{\beta}_3$}
& \multicolumn{2}{c}{$\hat{\beta}_4$}
& \multicolumn{2}{c}{$\hat{\beta}_5$} \\
\cline{2-7}
& SDM & DM & SDM & DM & SDM & DM \\
\hline
300 & 0.20 (0.09) & 0.19 (0.13) & -0.09 (0.08) & -0.08 (0.13) & 0.15 (0.08) & 0.13 (0.15) \\
500 & 0.20 (0.07) & 0.19 (0.09) & -0.09 (0.09) & -0.10 (0.14) & 0.14 (0.06) & 0.12 (0.10) \\
700 & 0.20 (0.04) & 0.20 (0.05) & -0.09 (0.05) & -0.10 (0.10) & 0.14 (0.05) & 0.13 (0.09) \\
900 & 0.20 (0.04) & 0.19 (0.07) & -0.09 (0.06) & -0.09 (0.10) & 0.14 (0.06) & 0.14 (0.10) \\
\hline
\end{tabular}
\end{minipage}

\vspace{0.3cm}
{\footnotesize\raggedright
\hspace{3.5em}$\ast$ indicates that the interquartile interval does not include the true value of the regression coefficient.\par
}
\end{figure}

\begin{figure}[H]
\centering
\includegraphics[width = 5in, height = 6in]{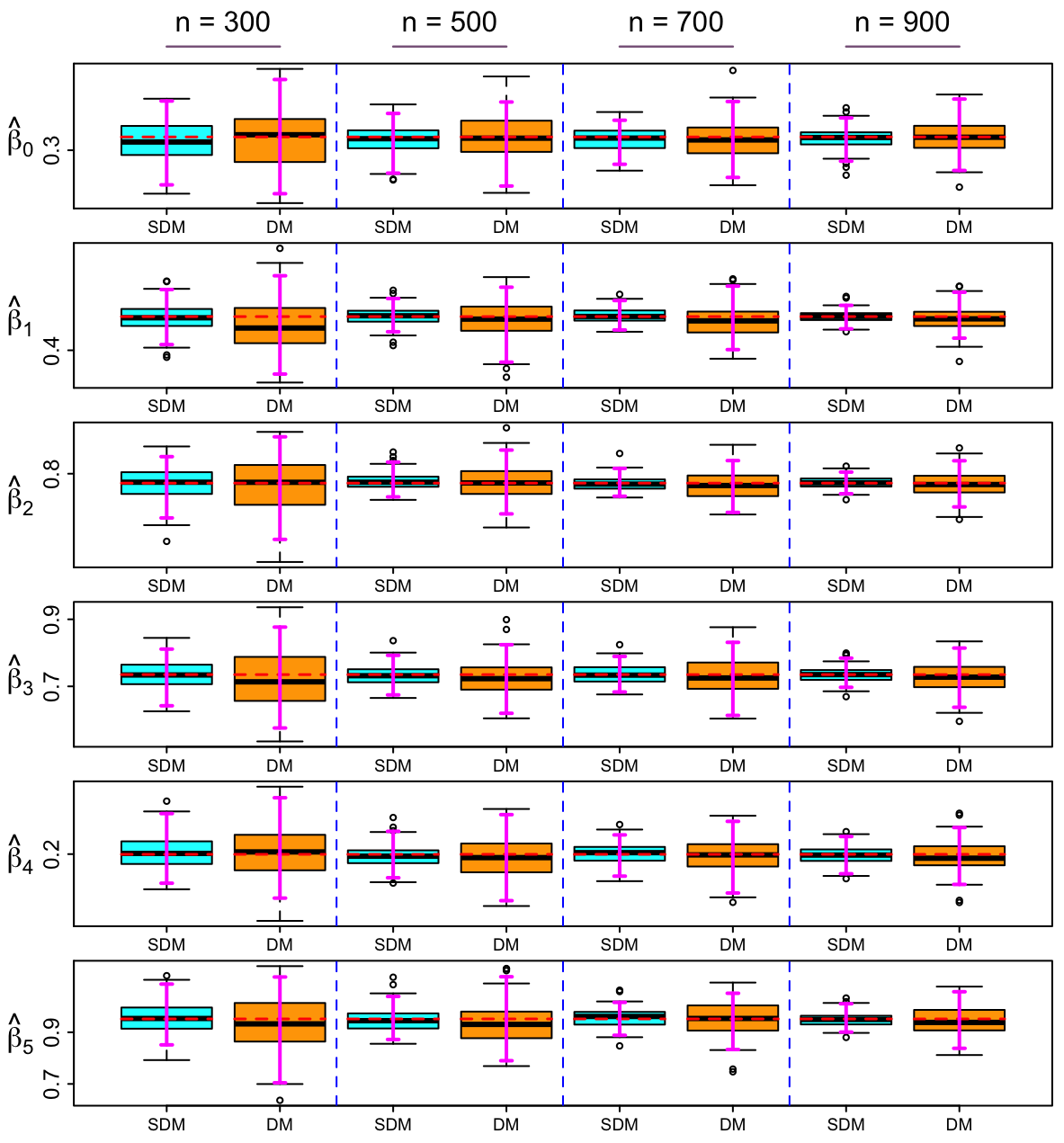}
\caption{Distributions of the regression parameter estimates for taxon 7 $(j = 7)$ under  the SDM mixed-effects and DM models across the sample size simulation scenarios.}
\label{fig:SampleSize7}
\end{figure}

Figure~\ref{fig:SampleSize7} shows the distributions of the parameter estimates for taxon 7 $(j = 7)$ across the four sample size scenarios for the SDM mixed model and the DM model. In general, Tables~\ref{tab:IQRTaxonsampn1} to \ref{tab:IQRTaxonsampn7} and Figures~\ref{fig:RegressionparSamp1} to \ref{fig:SampleSize7} suggest that the regression parameter estimates from the SDM mixed-effects model yield narrower empirical 95\% confidence intervals and show lower midspread variation than those from the DM model.

\begin{figure}[H]
\centering
\begin{minipage}{5.5in}
\centering
\captionof{table}{Medians and IQRs of the regression parameter estimates for taxon 7 $(j = 7)$, comparing the performance of the SDM mixed-effects and DM models across the sample size simulation scenarios. For each model, the table reports the results as median (IQR).}
\label{tab:IQRTaxonsampn7}
\begin{tabular}{c|cc|cc|cc}
\multirow{2}{*}{n}
& \multicolumn{2}{c}{$\hat{\beta}_0$}
& \multicolumn{2}{c}{$\hat{\beta}_1$}
& \multicolumn{2}{c}{$\hat{\beta}_2$} \\
\cline{2-7}
& SDM & DM & SDM & DM & SDM & DM \\
\hline
300 & 0.33 (0.09) & 0.35 (0.13) & 0.46 (0.03) & 0.44 (0.06) & 0.78 (0.04) & 0.78 (0.07) \\
500 & 0.34 (0.06) & 0.34 (0.10) & 0.46 (0.02) & 0.45 (0.04) & 0.78 (0.02) & 0.78 (0.04) \\
700 & 0.34 (0.05) & 0.33 (0.08) & 0.46 (0.02) & 0.45 (0.04) & 0.78 (0.02) & 0.78 (0.04) \\
900 & 0.34 (0.04) & 0.34 (0.07) & 0.46 (0.01) & 0.46 (0.02) & 0.78 (0.02) & 0.78 (0.03) \\
\hline
\end{tabular}

\vspace{0.5em}

\begin{tabular}{c|cc|cc|cc}
\multirow{2}{*}{n}
& \multicolumn{2}{c}{$\hat{\beta}_3$}
& \multicolumn{2}{c}{$\hat{\beta}_4$}
& \multicolumn{2}{c}{$\hat{\beta}_5$} \\
\cline{2-7}
& SDM & DM & SDM & DM & SDM & DM \\
\hline
300 & 0.73 (0.06) & 0.71 (0.13) & 0.20 (0.09) & 0.21 (0.14) & 0.95 (0.08) & 0.93 (0.15) \\
500 & 0.73 (0.04) & 0.72 (0.07) & 0.19 (0.05) & 0.19 (0.11) & 0.95 (0.06) & 0.93 (0.10) \\
700 & 0.73 (0.04) & 0.73 (0.08) & 0.21 (0.05) & 0.20 (0.08) & 0.96 (0.05) & 0.95 (0.10) \\
900 & 0.74 (0.03) & 0.73 (0.06) & 0.20 (0.04) & 0.18 (0.07) & 0.95 (0.03) & 0.94 (0.08) \\
\hline
\end{tabular}

\end{minipage}

\vspace{0.3cm}
{\footnotesize\raggedright
\hspace{3.5em}$\ast$ indicates that the interquartile interval does not include the true value of the regression coefficient.\par
}
\end{figure}

Figure \ref{fig:Pseudocountcorr} plots, by taxon, the mean estimated pseudocounts from the 100 replications of simulation scenario ($2\pmb{\boldsymbol\beta}$, $\boldsymbol\sigma^{2}$, $2\boldsymbol\rho$)  against their corresponding true simulated values. The estimated pseudocounts were closely aligned  with the true pseudocounts, as the points in each plot tended to cluster around the line of equality (Pearson correlation:  $r \geq 0.998$).  
\begin{figure}[H]
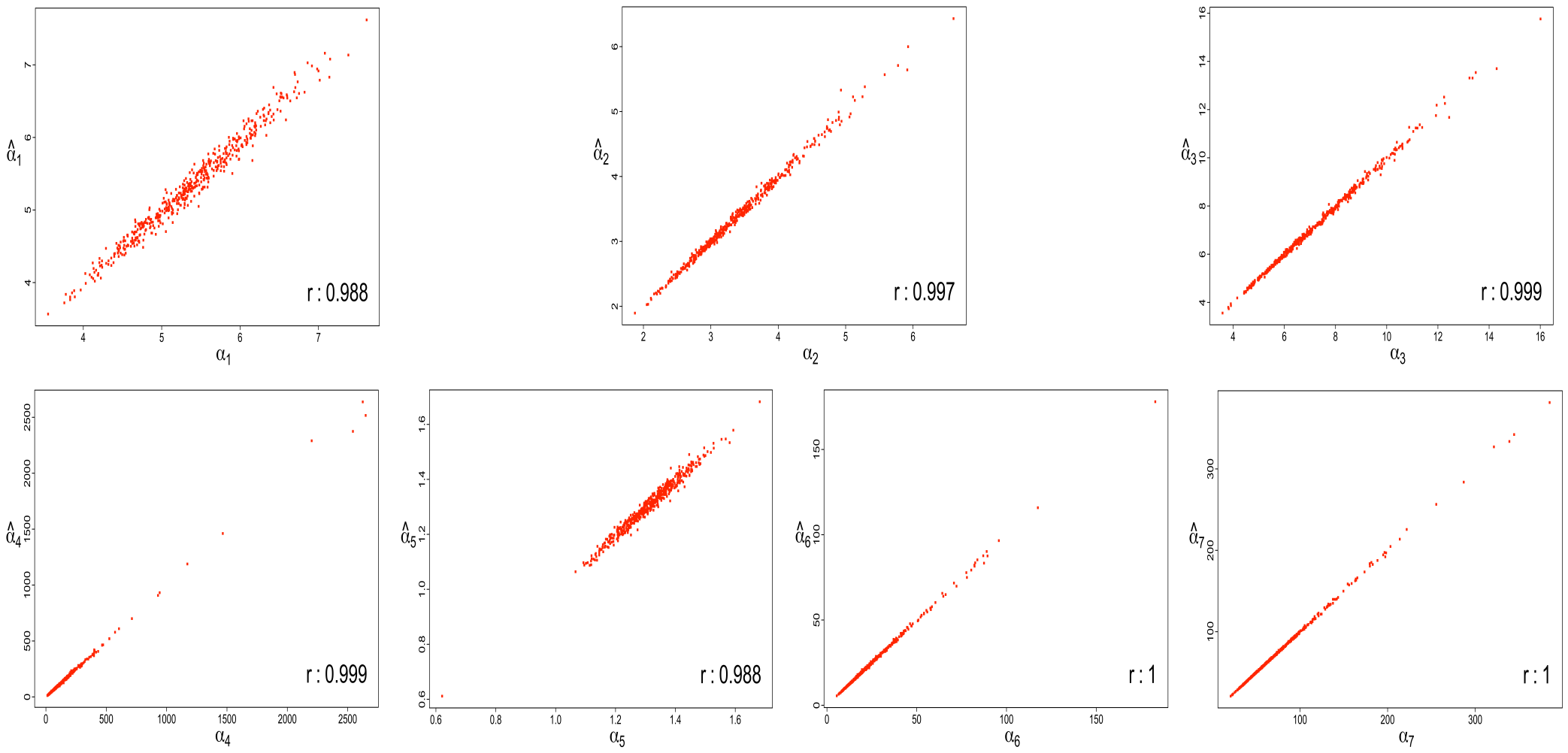

\centering
\begin{minipage}[t]{5.4in}
\includegraphics[width=1.3in, height=1.25in]{FigureS1.pdf}\hfill
\includegraphics[width=1.3in, height=1.25in]{FigureS2.pdf}\hfill
\includegraphics[width=1.3in, height=1.25in]{FigureS3.pdf}
\vspace{0.5em}
\end{minipage}
\begin{minipage}[t]{5.4in}
\includegraphics[width=1.3in, height=1.25in]{FigureS4.pdf}\hfill
\includegraphics[width=1.3in, height=1.25in]{FigureS5.pdf}\hfill
\includegraphics[width=1.3in, height=1.25in]{FigureS6.pdf}\hfill
\includegraphics[width=1.3in, height=1.25in]{FigureS7.pdf}
\end{minipage}
\captionof{figure}{Scatter plots of mean estimated pseudocount against mean true pseudocount across 100 simulation replications, by taxon, under the simulation scenario ($2\pmb{\boldsymbol\beta}$, $\boldsymbol\sigma^{2}$, $2\boldsymbol\rho$).  The Pearson correlation coefficient is shown in the lower-right corner of each panel.}
\label{fig:Pseudocountcorr}
\end{figure}

\begin{figure}[H]
\centering
\begin{subfigure}[t]{2.7in}
\centering
\includegraphics[width=2.5in, height=1.25in]{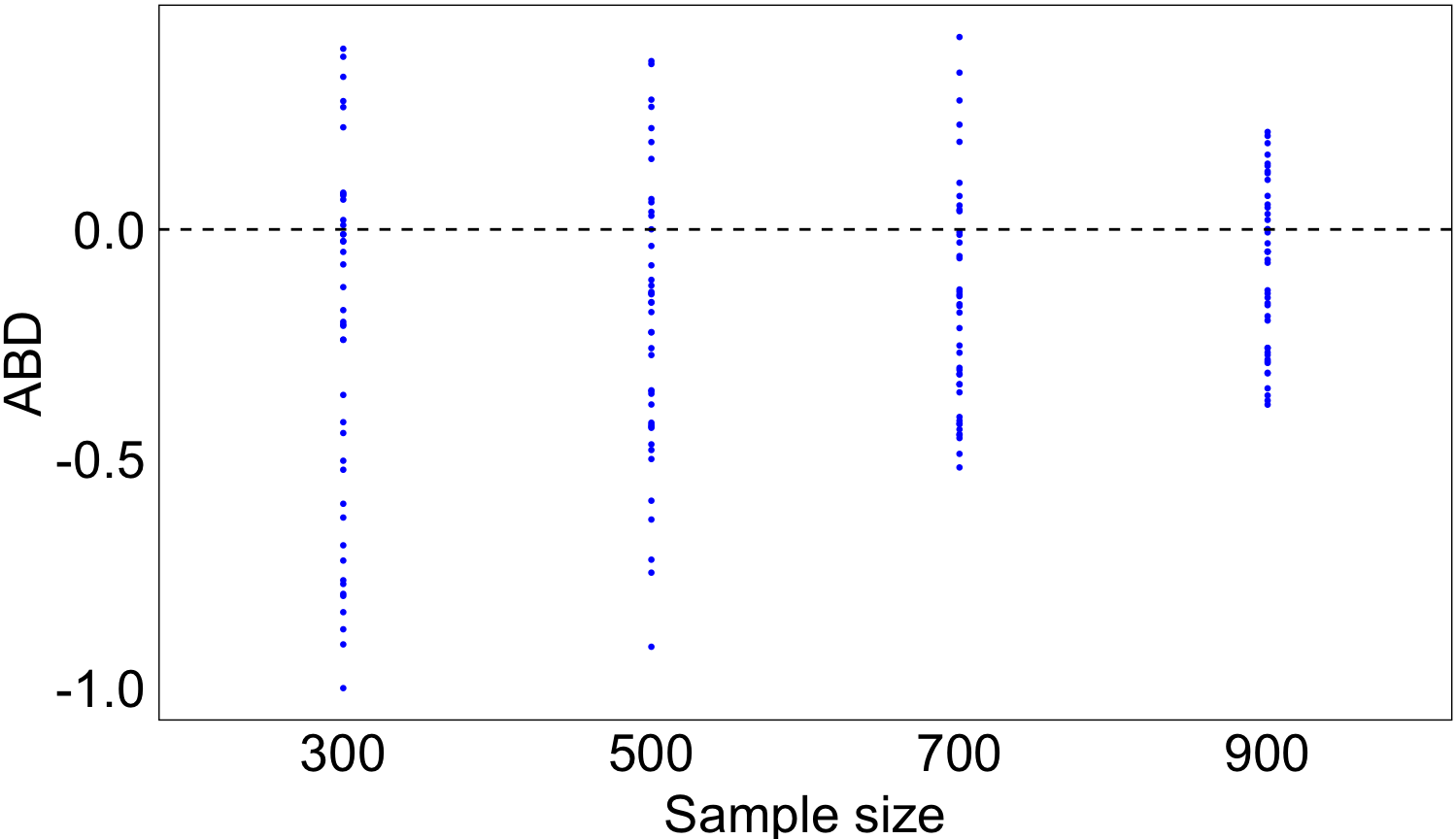}
\caption{}
\label{fig:AbsBiasPropMinusAbsBiasBaselineModelSam}
\end{subfigure}\hfill
\begin{subfigure}[t]{2.7in}
\centering
\includegraphics[width=2.5in, height=1.25in]{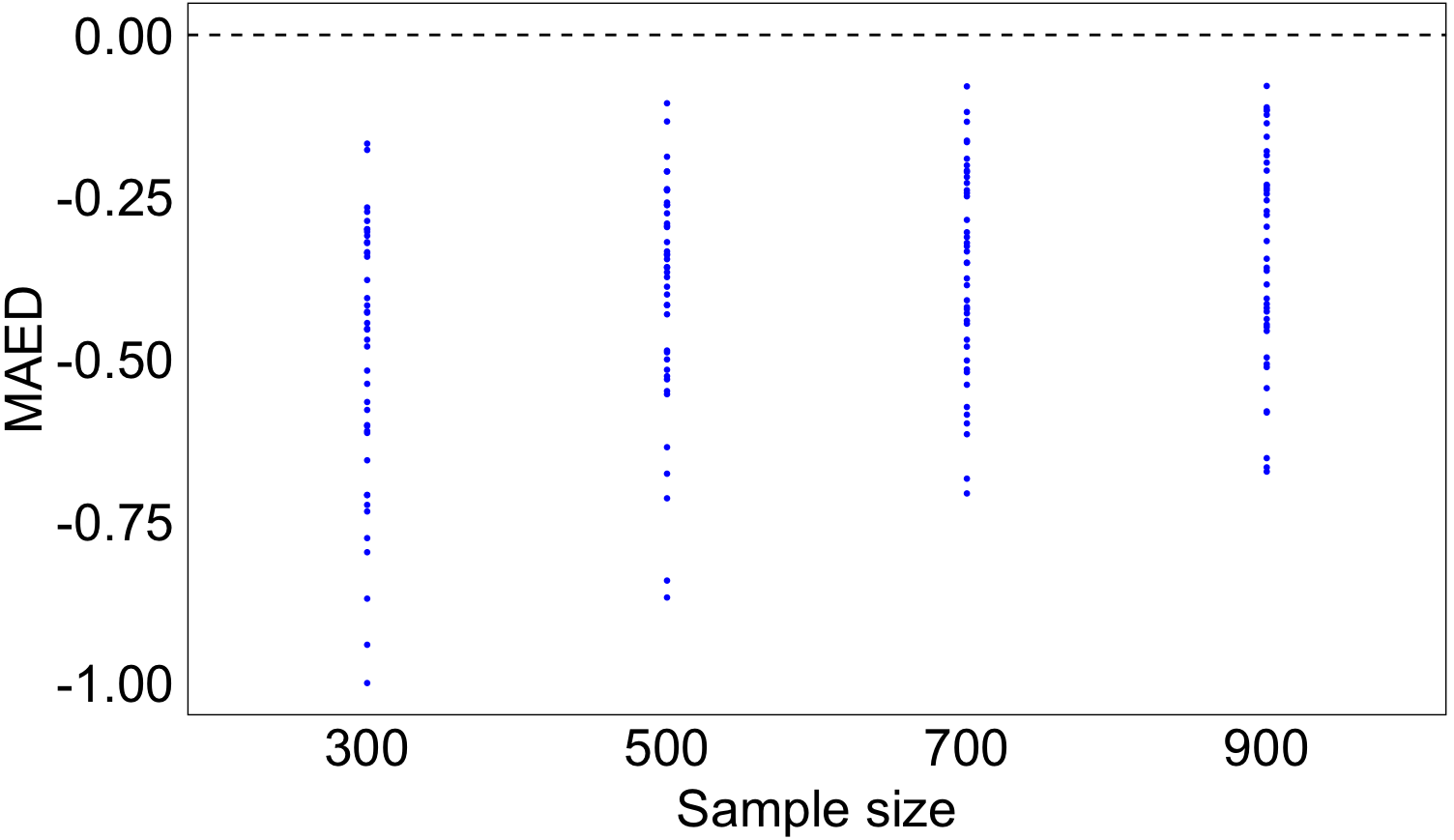}
\caption{}
\label{fig:MAEPropMinusMAEBaseSampn}
\end{subfigure}
\vspace{0.5em}
\begin{subfigure}[t]{2.7in}
\centering
\includegraphics[width=2.5in, height=1.25in]{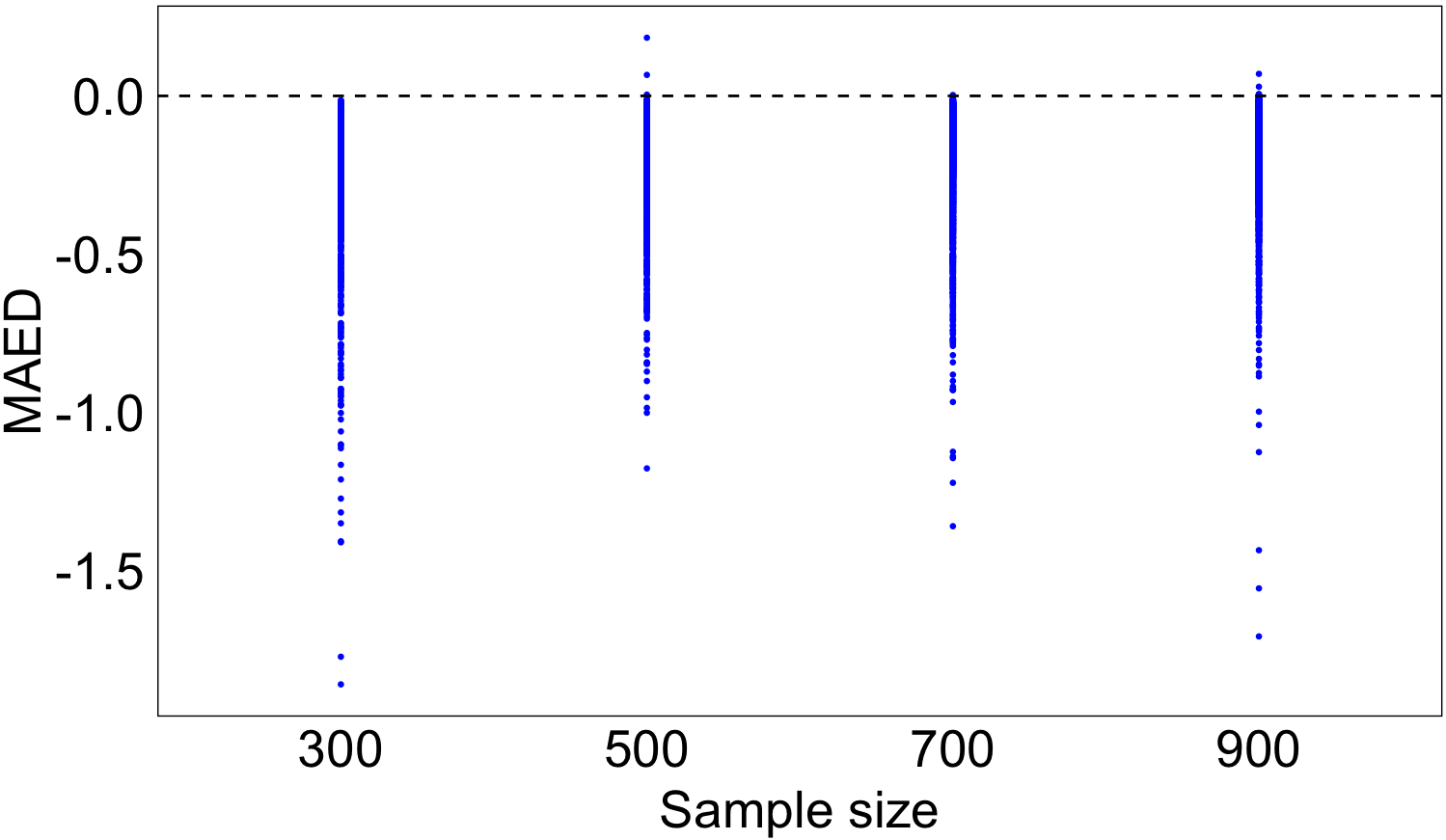}
\caption{}
\label{fig:PseudocountSampn}
\end{subfigure}\hfill
\begin{subfigure}[t]{2.7in}
\centering
\includegraphics[width=2.5in, height=1.25in]{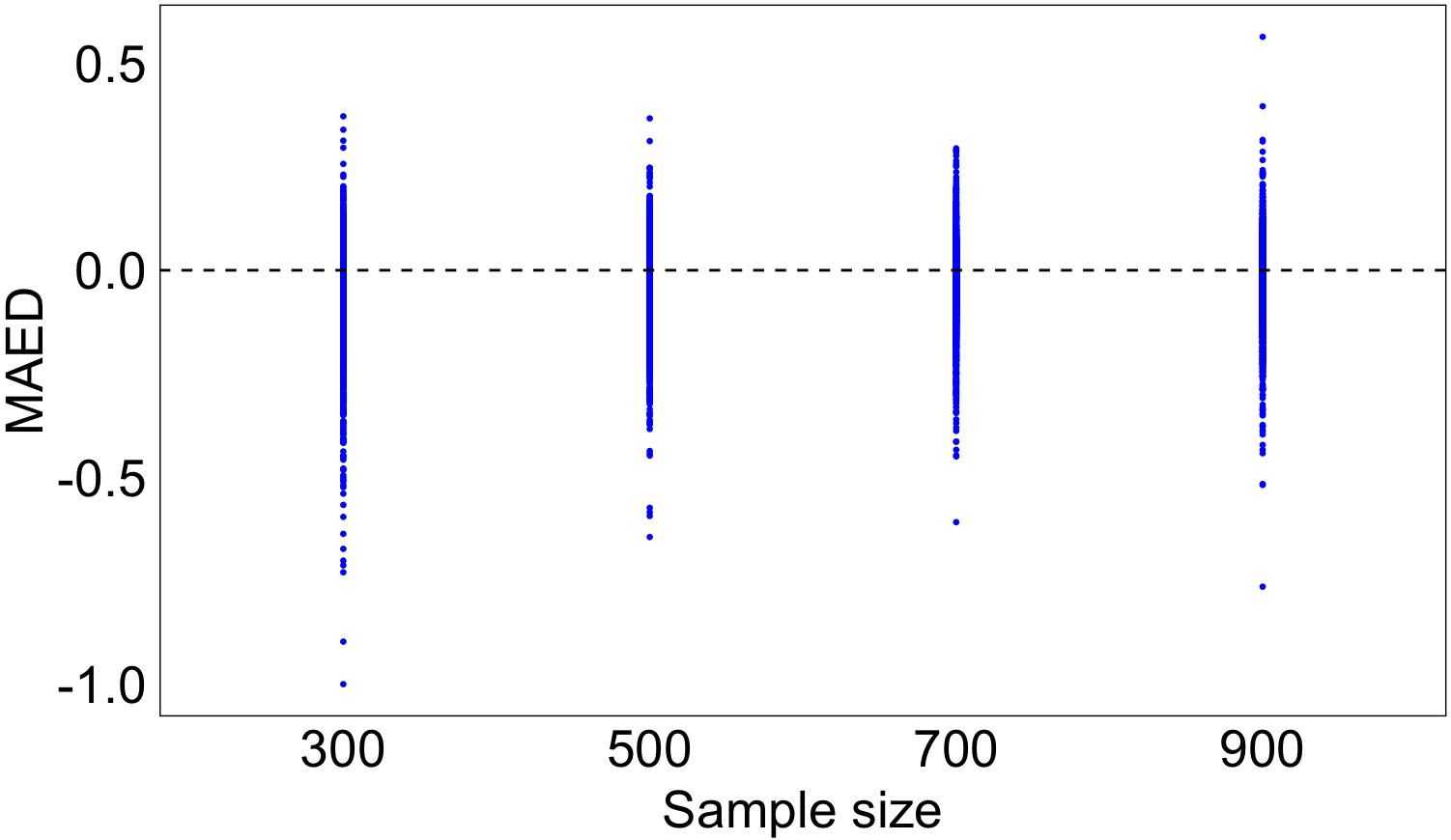}
\caption{}
\label{fig:CountSampn}
\end{subfigure}
\caption{ABDs between the regression parameter estimates obtained from the SDM mixed-effects and DM models across the seven taxa (\subref{fig:AbsBiasPropMinusAbsBiasBaselineModelSam}), and MAEDs for the regression parameters, pseudocounts, and taxon counts (\subref{fig:MAEPropMinusMAEBaseSampn}, \subref{fig:PseudocountSampn}, and \subref{fig:CountSampn}). The horizontal line represents the zero-difference reference, the x-axis represents the four simulation scenarios, and the y-axis shows the corresponding evaluation metrics.
}
\label{fig:MainEvaluationSDMDMSAMP}
\end{figure}

We also assessed the bias of the regression parameter estimates obtained from the SDM mixed-effects and DM models across the four sample size simulation scenarios.  Overall, the simulation results presented in Figure~\ref{fig:MainEvaluationSDMDMSAMP}(\subref{fig:AbsBiasPropMinusAbsBiasBaselineModelSam}) indicate that the regression parameter estimates obtained from the SDM mixed-effects model show smaller biases than those obtained from the DM model.  Figure~\ref{fig:MainEvaluationSDMDMSAMP}(\subref{fig:MAEPropMinusMAEBaseSampn}) illustrates the distributions of the MAEDs, representing the differences between the absolute regression parameter estimation errors of the SDM mixed-effects and DM models for the seven taxa across the sample size simulation scenarios. The performance of the proposed algorithm can also be evaluated in terms of estimating the pseudocount. Figure~\ref{fig:MainEvaluationSDMDMSAMP}(\subref{fig:PseudocountSampn}) presents the MAED  between the pseudocount estimates from the SDM mixed-effects and DM models, and the true pseudocounts.  Figure~\ref{fig:MainEvaluationSDMDMSAMP}(\subref{fig:CountSampn}) presents the MAED between the estimated counts from the SDM mixed model and the DM model, relative to the true counts. Overall, the SDM mixed model achieved a smaller MAED  than the DM model.

\section{Application to honeybee gut microbiome data}\label{supp:RealDataAnalysis}

We summarized the honeybee gut microbiota data at the family taxonomic level, focusing on the core taxa.  Table~\ref{tab:CombinedCountsPercentagesUpdated2Dec} presents the total taxon counts (Count), their corresponding percentages (Count (\%)), the number of nonzero observations (Nonzero observations), and the number of nonzero percentages (Nonzero percentages (\%)) for each observed taxon at the family taxonomic level.
\begin{figure}[H]
\centering
\captionof{table}{Total taxon counts, their corresponding percentages, the number of nonzero observations, as well as the number of nonzero percentages for each observed taxon at the family taxonomic level.}
\label{tab:CombinedCountsPercentagesUpdated2Dec}
\begin{tabular}{lcccc}
Family & Total count & Total count (\%) & Nonzero observation & Nonzero observation (\%) \\
\hline
Lactobacillaceae & 2463626 & 36.60 & 286 & 100 \\
Orbaceae & 1825568 & 27.12 & 286 & 100\\
Bifidobacteriaceae & 804745 & 11.96  & 281 & 98.25 \\
Neisseriaceae & 741405 & 11.01  & 281 & 98.25  \\
Bartonellaceae & 563917 & 8.38 & 238 & 83.22\\
Acetobacteraceae & 262859 & 3.91 & 265 & 92.66 \\
Enterobacteriaceae & 54773 & 0.81 & 129 & 45.10 \\
Pseudomonadaceae & 3722 & 0.06  & 23 &  8.04 \\
Spiroplasmataceae & 2884 & 0.04  & 9 & 3.15\\
Lachnospiraceae & 2663 & 0.04  & 34 & 11.89 \\
Flavobacteriaceae & 2173 & 0.03 & 19 & 6.64\\
Leuconostocaceae & 1213 & 0.02  & 20 & 6.99 \\
Moraxellaceae & 688 & 0.01  & 9 &3.15 \\
Halomonadaceae & 343 & 0.01  & 31 & 10.84\\
Pseudoalteromonadaceae & 173 & 0.00  & 16 & 5.59 \\
Corynebacteriaceae & 148 & 0.00 & 1 & 0.35\\
Sphingomonadaceae & 87 & 0.00 & 9 & 3.15\\
Rhizobiaceae & 76 & 0.00 & 4 & 1.40  \\
Bradyrhizobiaceae & 48 & 0.00  & 6 & 2.10\\
Rhodobacteraceae & 36 & 0.00 & 2 & 0.70\\
Microbacteriaceae & 27 & 0.00 & 2 & 0.70\\
Coxiellaceae & 12 & 0.00  & 3 & 1.05\\
Bacillaceae & 10 & 0.00  & 2 & 0.70\\
Methylobacteriaceae & 10 & 0.00  & 4 & 1.40\\
Caulobacteraceae & 7 & 0.00  & 3 & 1.05\\
Cytophagaceae & 7 & 0.00  & 2 & 0.70 \\
Micrococcaceae & 7 & 0.00  & 1 & 0.35\\
Blastocatellaceae & 6 & 0.00 & 2 & 0.70\\
\end{tabular}
\end{figure}

\Cref{supp:ResultRelaData5km} and \Cref{supp:ResultRelaData10km} present the results of the SDM mixed-effects model applied to the honeybee gut microbiome data. \Cref{supp:ResultRelaData5km} reports the results for the 5~km buffer zone, whereas  \Cref{supp:ResultRelaData10km}  reports the results for the 10~km buffer zone. 

\begin{figure}[H]
\centering
\begin{minipage}{5.5in}
\captionof{table}{Parameter estimates and confidence intervals (95\%) from the SDM mixed-effects model, based on  covariates observed within a 5~km buffer zone.  Int = Intercept.}
\label{supp:ResultRelaData5km}
\centering
\scriptsize
\centering
\begin{tabular}{l|
r@{.}l@{\ }@{\ }r@{.}l@{,\ }r@{.}l@{\quad}
r@{.}l@{\ }@{\ }r@{.}l@{,\ }r@{.}l@{\quad}
r@{.}l@{\ }@{\ }r@{.}l@{,\ }r@{.}l@{\quad}
r@{.}l@{\ }@{\ }r@{.}l@{,\ }r@{.}l@{\ }}
& \multicolumn{6}{c}{Lactobacillaceae}
& \multicolumn{6}{c}{Orbaceae}
& \multicolumn{6}{c}{Bifidobacteriaceae}
& \multicolumn{6}{c}{Neisseriaceae} \\
\hline
Int
& 0&01 & (-0&27 & 0&29)
& -0&18 & (-0&47 & 0&10)
& -1&85 & (-2&33 & -1&37)$^{*}$
& -0&90 & (-1&31 & -0&50)$^{*}$ \\

BLF
& 0&11 & (-0&84 & 1&07)
& -1&23 & (-2&24 & -0&22)$^{*}$
& -3&38 & (-4&98 & -1&73)$^{*}$
& -2&43 & (-3&96 & -0&90)$^{*}$ \\

AL
& -10&10 & (-15&59 & -4&68)$^{*}$
& 3&61 & (-0&87 & 8&10)
& 7&08 & (-0&02 & 13&89)
& 5&47 & (-0&98 & 11&90) \\

IG
& 0&32 & (-0&21 & 0&85)
& 0&13 & (-0&41 & 0&68)
& 1&57 & (0&72 & 2&41)$^{*}$
& 0&75 & (-0&02 & 1&52) \\

NG
& 1&16 & (0&82 & 1&50)$^{*}$
& 0&75 & (0&41 & 1&09)$^{*}$
& 2&13 & (1&58 & 2&69)$^{*}$
& 0&58 & (0&09 & 1&07)$^{*}$ \\

U
& 2&12 & (0&47 & 3&75)$^{*}$
& 1&72 & (0&05 & 3&39)$^{*}$
& 3&22 & (0&72 & 5&73)$^{*}$
& -0&41 & (-2&85 & 2&04) \\

S
& -25&72 & (-45&24 & -6&17)$^{*}$
& -13&00 & (-33&17 & 7&15)
& 1&92 & (-24&75 & 28&62)
& 28&00 & (1&35 & 54&59)$^{*}$ \\

CW
& 10&23 & (-5&75 & 26&09)
& 3&49 & (-12&23 & 19&21)
& 7&85 & (-8&92 & 24&61)
& 1&38 & (-15&33 & 18&09) \\

CG
& 10&61 & (-36&19 & 57&31)
& 2&29 & (-46&68 & 51&28)
& 9&79 & (-45&01 & 64&57)
& 9&48 & (-44&95 & 63&91) \\

AG
& 8&93 & (-0&09 & 18&03)
& 4&90 & (-4&41 & 14&21)
& 17&17 & (7&13 & 27&19)$^{*}$
& 9&43 & (-1&08 & 19&91) \\

FMS
& -19&00 & (-72&03 & 34&43)
& -2&67 & (-55&26 & 49&91)
& -1&63 & (-57&56 & 54&34)
& 1&77 & (-53&99 & 57&51) \\

H
& 0&77 & (0&22 & 1&31)$^{*}$
& -0&24 & (-0&82 & 0&35)
& 1&46 & (0&57 & 2&36)$^{*}$
& -1&40 & (-2&33 & -0&48)$^{*}$ \\

HG
& 0&59 & (-0&00 & 1&19)
& 1&59 & (0&97 & 2&22)$^{*}$
& 2&04 & (1&07 & 3&00)$^{*}$
& 2&08 & (1&16 & 3&00)$^{*}$ \\
\end{tabular}

\vspace{1em}

\centering
\begin{tabular}{l|
r@{.}l@{\ }@{\ }r@{.}l@{,\ }r@{.}l@{\quad}
r@{.}l@{\ }@{\ }r@{.}l@{,\ }r@{.}l@{\ }}

& \multicolumn{6}{c}{Bartonellaceae}
& \multicolumn{6}{c}{Acetobacteraceae} \\
\hline
Int
& -1&39 & (-2&58 & -0&18)$^{*}$
& -1&94 & (-2&54 & -1&34)$^{*}$ \\

BLF
& -4&29 & (-8&14 & -0&44)$^{*}$
& -2&97 & (-5&14 & -0&80)$^{*}$ \\

AL
& 6&57 & (-22&07 & 34&30)
& 7&41 & (-1&29 & 16&11) \\

IG
& -1&22 & (-3&18 & 0&72)
& 1&12 & (0&03 & 2&22)$^{*}$ \\

NG
& 0&92 & (-0&70 & 2&50)
& 0&91 & (0&20 & 1&62)$^{*}$ \\

U
& 3&27 & (-2&50 & 9&09)
& 3&43 & (0&09 & 6&75)$^{*}$ \\

S
& 13&51 & (-31&82 & 58&80)
& 15&49 & (-17&95 & 48&93) \\

CW
& -5&80 & (-25&48 & 13&94)
& 3&30 & (-13&96 & 20&56) \\

CG
& -2&41 & (-62&71 & 57&89)
& 4&90 & (-53&14 & 62&94) \\

AG
& -7&98 & (-26&22 & 10&23)
& 1&45 & (-11&97 & 14&87) \\

FMS
& 7&01 & (-51&59 & 65&60)
& -3&23 & (-60&51 & 54&05) \\

H
& -0&37 & (-2&34 & 1&59)
& 1&05 & (-0&14 & 2&24) \\

HG
& 0&29 & (-1&87 & 2&43)
& 1&18 & (-0&12 & 2&48) \\
\hline
\end{tabular}
\end{minipage}

\vspace{0.2cm}
{\footnotesize\raggedright
\hspace{11em}$\ast$ indicates a significant association with the taxon.\par
}
\end{figure}

\begin{figure}[H]
\centering
\begin{minipage}{5.5in}
\captionof{table}{Parameter estimates and confidence intervals (95\%) from the SDM mixed-effects model, based on  covariates observed within a 10~km buffer zone. Int = Intercept.}
\label{supp:ResultRelaData10km}
\centering
\scriptsize
\begin{tabular}{l|
r@{.}l@{\ }@{\ }r@{.}l@{,\ }r@{.}l@{\quad}
r@{.}l@{\ }@{\ }r@{.}l@{,\ }r@{.}l@{\quad}
r@{.}l@{\ }@{\ }r@{.}l@{,\ }r@{.}l@{\quad}
r@{.}l@{\ }@{\ }r@{.}l@{,\ }r@{.}l@{\ }}

& \multicolumn{6}{c}{Lactobacillaceae}
& \multicolumn{6}{c}{Orbaceae}
& \multicolumn{6}{c}{Bifidobacteriaceae}
& \multicolumn{6}{c}{Neisseriaceae} \\\hline
Int
& 0&55 & (0&22 & 0&89)$^{*}$
& 0&33 & (-0&01 & 0&68)
& -1&22 & (-1&77 & -0&68)$^{*}$
& -0&25 & (-0&73 & 0&23) \\

BLF
& 2&90 & (1&29 & 4&51)$^{*}$
& -1&72 & (-3&57 & 0&13)
& -5&53 & (-8&26 & -2&79)$^{*}$
& -5&97 & (-8&86 & -3&07)$^{*}$ \\

AL
& -22&95 & (-37&49 & -8&13)$^{*}$
& -12&15 & (-28&12 & 3&92)
& 0&62 & (-20&17 & 21&40)
& 0&51 & (-20&94 & 21&94) \\

IG
& -0&18 & (-0&84 & 0&47)
& -0&17 & (-0&85 & 0&51)
& 1&31 & (0&22 & 2&36)$^{*}$
& 0&02 & (-0&92 & 0&95) \\

NG
& 0&91 & (0&50 & 1&32)$^{*}$
& 0&50 & (0&07 & 0&93)$^{*}$
& 2&04 & (1&39 & 2&69)$^{*}$
& 0&32 & (-0&29 & 0&92) \\

U
& 4&76 & (2&43 & 7&09)$^{*}$
& 6&57 & (4&01 & 9&12)$^{*}$
& 6&62 & (2&97 & 10&30)$^{*}$
& 6&23 & (2&45 & 10&02)$^{*}$ \\

S
& -32&97 & (-68&89 & 3&15)
& -3&42 & (-41&27 & 34&44)
& -18&07 & (-62&14 & 26&10)
& 13&73 & (-30&52 & 57&90) \\

CW
& 7&54 & (-3&49 & 18&58)
& 17&98 & (6&17 & 29&79)$^{*}$
& -3&82 & (-19&08 & 11&48)
& 6&68 & (-8&25 & 21&63) \\

CG
& 20&52 & (-5&68 & 46&69)
& -33&74 & (-67&89 & 0&41)
& -35&96 & (-78&59 & 6&65)
& -51&29 & (-96&31 & -6&27)$^{*}$ \\

AG
& -8&20 & (-19&77 & 3&34)
& 24&20 & (14&59 & 33&79)$^{*}$
& 4&85 & (-10&99 & 20&73)
& 26&26 & (13&04 & 39&47)$^{*}$ \\

FMS
& -17&60 & (-40&11 & 4&87)
& -24&45 & (-48&65 & -0&23)$^{*}$
& 0&00 & (-29&31 & 29&25)
& -10&55 & (-39&82 & 18&75) \\

H
& 10&81 & (-0&14 & 21&76)
& -15&21 & (-26&11 & -4&32)$^{*}$
& 27&44 & (11&10 & 43&68)$^{*}$
& -3&13 & (-18&44 & 12&10) \\

HG
& 8&50 & (7&16 & 9&83)$^{*}$
& 4&91 & (3&42 & 6&40)$^{*}$
& 8&49 & (6&12 & 10&85)$^{*}$
& 1&29 & (-0&96 & 3&54) \\

B
& -5&62 & (-6&73 & -4&51)$^{*}$
& -2&83 & (-4&08 & -1&58)$^{*}$
& -3&39 & (-5&27 & -1&52)$^{*}$
& -1&00 & (-2&92 & 0&92) \\
\end{tabular}

\vspace{1em}

\centering
\scriptsize
\begin{tabular}{l|
r@{.}l@{\ }@{\ }r@{.}l@{,\ }r@{.}l@{\quad}
r@{.}l@{\ }@{\ }r@{.}l@{,\ }r@{.}l@{\ }}

& \multicolumn{6}{c}{Bartonellaceae}
& \multicolumn{6}{c}{Acetobacteraceae} \\\hline
Int
& -2&18 & (-3&77 & -0&55)$^{*}$
& -1&98 & (-2&67 & -1&30)$^{*}$ \\

BLF
& -6&20 & (-12&47 & -0&04)$^{*}$
& -9&07 & (-12&97 & -5&18)$^{*}$ \\

AL
& -2&51 & (-50&71 & 45&23)
& 9&95 & (-17&82 & 37&62) \\

IG
& 0&13 & (-2&67 & 2&81)
& 0&97 & (-0&38 & 2&32) \\

NG
& 2&26 & (0&24 & 4&28)$^{*}$
& 1&67 & (0&84 & 2&52)$^{*}$ \\

U
& 4&46 & (-2&99 & 12&01)
& 5&56 & (0&33 & 10&79)$^{*}$ \\

S
& 27&18 & (-27&99 & 81&93)
& -9&69 & (-58&61 & 39&22) \\

CW
& -27&19 & (-49&73 & -4&31)$^{*}$
& -5&49 & (-24&47 & 13&49) \\

CG
& -18&37 & (-72&57 & 35&85)
& -0&16 & (-49&72 & 49&40) \\

AG
& -3&19 & (-31&79 & 25&06)
& -7&06 & (-30&19 & 16&09) \\

FMS
& 44&14 & (0&39 & 86&57)$^{*}$
& 2&31 & (-31&95 & 36&56) \\

H
& 24&34 & (-3&65 & 52&32)
& 17&50 & (-6&34 & 41&32) \\

HG
& 5&69 & (0&80 & 10&58)$^{*}$
& 2&86 & (-0&35 & 6&08) \\

B
& -1&63 & (-5&66 & 2&39)
& 1&07 & (-1&52 & 3&67) \\\hline
\end{tabular}
\end{minipage}

\vspace{0.2cm}
{\footnotesize\raggedright
\hspace{11em}$\ast$ indicates a significant association with the taxon.\par
}
\end{figure}

We present the results of applying the DM model to the honeybee gut microbiome data for the 0.5~km, 1.5~km, 5~km, and 10~km buffer zones in \Cref{supp:ResultRelaDataDM05km}, \Cref{supp:ResultRelaDataDM15km}, \Cref{supp:ResultRelaDataDM5km} and \Cref{supp:ResultRelaDataDM10km}

\begin{figure}[H]
\centering
\begin{minipage}{5.5in}
\captionof{table}{Parameter estimates from the DM  model, based on environmental covariates  within 0.5~km buffer zone. Int = Intercept.}
\label{supp:ResultRelaDataDM05km}
\centering
\begin{tabular}{l|
r@{.}l@{\quad}
r@{.}l@{\quad}
r@{.}l@{\quad}
r@{.}l@{\quad}
r@{.}l@{\quad}
r@{.}l@{\quad}
r@{.}l}
& \multicolumn{2}{c}{Int}
& \multicolumn{2}{c}{BLF}
& \multicolumn{2}{c}{AL}
& \multicolumn{2}{c}{IG}
& \multicolumn{2}{c}{NG}
& \multicolumn{2}{c}{U}
& \multicolumn{2}{c}{S} \\
\hline
Lactobacillaceae
& 3&07 & -1&31 & -3&12 & -1&70 & -2&81 & -3&37 & -2&29 \\

Orbaceae
& 1&24 & 0&00 & -0&98 & -0&52 & -1&89 & -1&28 & -0&69 \\

Bifidobacteriaceae
& -1&64 & 0&89 & 0&81 & 2&11 & 0&70 & 0&52 & 1&49 \\

Neisseriaceae
& 1&24 & -1&73 & -1&36 & -1&37 & -3&59 & -2&23 & -1&42 \\

Bartonellaceae
& -4&60 & 2&98 & 2&89 & 3&37 & 0&69 & 2&90 & 3&54 \\

Acetobacteraceae
& -2&40 & 0&70 & 1&33 & 1&28 & 1&06 & 1&14 & 1&57 \\
\end{tabular}
\end{minipage}
\end{figure}

\begin{figure}[H]
\centering
\begin{minipage}{5.5in}
\captionof{table}
{Parameter estimates from the DM  model, based on environmental covariates  within 1.5~km buffer zone.  Int = Intercept.}
\label{supp:ResultRelaDataDM15km}
\centering
\begin{tabular}{l|
r@{.}l@{\quad}
r@{.}l@{\quad}
r@{.}l@{\quad}
r@{.}l@{\quad}
r@{.}l@{\quad}
r@{.}l@{\quad}
r@{.}l@{\quad}
r@{.}l}

& \multicolumn{2}{c}{Int}
& \multicolumn{2}{c}{BLF}
& \multicolumn{2}{c}{AL}
& \multicolumn{2}{c}{IG}
& \multicolumn{2}{c}{NG}
& \multicolumn{2}{c}{U}
& \multicolumn{2}{c}{S}
& \multicolumn{2}{c}{CW} \\
\hline

Lactobacillaceae
& 0&74 & 3&29 & -18&78 & -0&69 & 0&54 & -0&95 & 0&27 & -0&63 \\

Orbaceae
& 0&69 & 1&36 & -4&21 & -0&76 & -0&07 & 0&15 & -0&09 & -0&50 \\

Bifidobacteriaceae
& -1&18 & 1&17 & 1&49 & -0&30 & 1&64 & 2&63 & 0&91 & 0&64 \\

Neisseriaceae
& 0&45 & -0&42 & -3&43 & -0&77 & -0&70 & -0&82 & -1&30 & -0&83 \\

Bartonellaceae
& -2&55 & 0&73 & -3&88 & 0&60 & 1&42 & 0&06 & 0&87 & 1&53 \\

Acetobacteraceae
& -1&26 & -0&03 & 0&69 & 0&32 & -0&04 & -0&21 & 0&12 & 0&43 \\

\end{tabular}

\end{minipage}
\end{figure}

\begin{figure}[H]
\centering
\begin{minipage}{5.5in}
\captionof{table}{Parameter estimates from the DM  model, based on environmental covariates  within 5~km buffer zone.  Int = Intercept.}
\label{supp:ResultRelaDataDM5km}
\centering
\begin{tabular}{l|
r@{.}l@{\quad}
r@{.}l@{\quad}
r@{.}l@{\quad}
r@{.}l@{\quad}
r@{.}l@{\quad}
r@{.}l@{\quad}
r@{.}l@{\quad}
r@{.}l@{\quad}
r@{.}l@{\quad}
r@{.}l}
& \multicolumn{2}{c}{Int}
& \multicolumn{2}{c}{BLF}
& \multicolumn{2}{c}{AL}
& \multicolumn{2}{c}{IG}
& \multicolumn{2}{c}{NG}
& \multicolumn{2}{c}{U}
& \multicolumn{2}{c}{S}
& \multicolumn{2}{c}{CW}
& \multicolumn{2}{c}{CG}
& \multicolumn{2}{c}{AG} \\
\hline
Lactobacillaceae
& -0&61 & -0&26 & -8&47 & 0&82 & 1&80 & -2&10 & -48&74 & 230&18 & 457&91 & -87&21 \\
Orbaceae
& -0&56 & -1&60 & 5&96 & 0&16 & 1&26 & -0&10 & -26&63 & 123&62 & 362&74 & -39&94 \\
Bifidobacteriaceae
& -2&45 & -2&99 & 11&08 & 1&91 & 2&69 & 2&41 & 0&59 & 88&62 & 530&76 & -4&00 \\
Neisseriaceae
& -1&19 & -1&72 & 7&63 & 0&63 & 0&88 & -1&41 & 56&89 & 45&03 & 478&83 & 3&95 \\
Bartonellaceae
& -1&85 & -4&17 & 18&29 & -0&26 & 1&20 & 3&85 & 41&04 & -254&40 & -33&21 & 136&93 \\
Acetobacteraceae
& -2&15 & -2&74 & 9&02 & 1&22 & 1&11 & 1&67 & 31&74 & 88&32 & 263&69 & -35&70 \\
\end{tabular}

\begin{tabular}{l|
r@{.}l@{\quad}
r@{.}l@{\quad}
r@{.}l}
& \multicolumn{2}{c}{FMS}
& \multicolumn{2}{c}{H}
& \multicolumn{2}{c}{HG} \\
\hline
Lactobacillaceae
& -737&32 & 0&16 & 3&05 \\
Orbaceae
& -388&46 & -0&54 & 3&06 \\
Bifidobacteriaceae
& -253&49 & 1&48 & 3&38 \\
Neisseriaceae
& -131&12 & -1&74 & 2&89 \\
Bartonellaceae
& 851&09 & 0&26 & 0&46 \\
Acetobacteraceae
& -280&09 & 0&78 & 2&04 \\
\end{tabular}
\end{minipage}
\end{figure}

\begin{figure}[H]
\centering
\begin{minipage}{5.5in}
\captionof{table}{Parameter estimates from the DM  model, based on environmental covariates  within 10~km buffer zone.  Int = Intercept.}
\label{supp:ResultRelaDataDM10km}
\centering
\begin{tabular}{l|
r@{.}l@{\quad}
r@{.}l@{\quad}
r@{.}l@{\quad}
r@{.}l@{\quad}
r@{.}l@{\quad}
r@{.}l@{\quad}
r@{.}l@{\quad}
r@{.}l@{\quad}
r@{.}l@{\quad}
r@{.}l}
& \multicolumn{2}{c}{Int}
& \multicolumn{2}{c}{BLF}
& \multicolumn{2}{c}{AL}
& \multicolumn{2}{c}{IG}
& \multicolumn{2}{c}{NG}
& \multicolumn{2}{c}{U}
& \multicolumn{2}{c}{S}
& \multicolumn{2}{c}{CW}
& \multicolumn{2}{c}{CG}
& \multicolumn{2}{c}{AG} \\
\hline
Lactobacillaceae
& 0&86 & 2&95 & -35&50 & -0&14 & 0&98 & 7&31 & -160&48 & 1&18 & -32&01 & 27&05 \\
Orbaceae
& 0&90 & 0&74 & -35&60 & -0&35 & 0&04 & 10&05 & -23&34 & 47&52 & -165&01 & 53&02 \\
Bifidobacteriaceae
& -0&64 & -6&11 & -14&36 & 1&50 & 1&82 & 8&26 & -219&75 & -41&67 & -186&61 & 42&25 \\
Neisseriaceae
& 0&35 & -3&82 & -10&21 & -0&09 & -0&34 & 9&64 & 45&06 & 35&83 & -246&72 & 43&60 \\
Bartonellaceae
& -1&66 & -3&51 & -22&02 & 1&39 & 1&77 & -1&67 & -139&34 & -111&45 & -191&45 & 0&32 \\
Acetobacteraceae
& -1&83 & -10&12 & 11&03 & 1&13 & 1&84 & 6&38 & -163&22 & -42&05 & -36&99 & 15&88 \\
\end{tabular}

\begin{tabular}{l|
r@{.}l@{\quad}
r@{.}l@{\quad}
r@{.}l@{\quad}
r@{.}l}
& \multicolumn{2}{c}{FMS}
& \multicolumn{2}{c}{H}
& \multicolumn{2}{c}{HG}
& \multicolumn{2}{c}{B} \\
\hline
Lactobacillaceae
& 19&69 & 8&25 & 12&55 & -8&55 \\
Orbaceae
& -58&93 & -43&51 & 8&50 & -6&54 \\
Bifidobacteriaceae
& 97&82 & 47&32 & 12&75 & -6&90 \\
Neisseriaceae
& -55&58 & -25&32 & 4&04 & -4&37 \\
Bartonellaceae
& 199&82 & 95&97 & 9&16 & -4&98 \\
Acetobacteraceae
& 90&23 & 36&14 & 4&96 & -0&24 \\
\end{tabular}

\end{minipage}
\end{figure}

\end{document}